\documentclass{article}

\usepackage{microtype}
\usepackage{graphicx}
\usepackage{subcaption}
\usepackage{booktabs}
\usepackage{hyperref}

\usepackage[preprint]{icml2026}
\usepackage{stfloats}
\usepackage{amsmath}
\usepackage{amssymb}
\usepackage{mathtools}
\usepackage{enumitem}
\usepackage{placeins}

\usepackage{amsthm}
\usepackage{algorithm}
\usepackage{algorithmic}
\usepackage[breakable]{tcolorbox}
\usepackage{fvextra}
\newtcolorbox[auto counter, number within=section]{promptbox}[2][]{breakable, colback=white, colframe=black!35, boxrule=0.4pt, arc=1pt, left=3pt, right=3pt, top=2pt, bottom=2pt, toptitle=1pt, bottomtitle=1pt, colbacktitle=black!6, coltitle=black, fonttitle=\small, title={Prompt~\thetcbcounter: #2}, #1}

\theoremstyle{plain}
\newtheorem{theorem}{Theorem}

\newtheorem{lemma}{Lemma}[section]
\newtheorem{property}{Property}
\newtheorem{corollary}{Corollary}
\theoremstyle{definition}

\newtheorem{assumption}{Assumption}
\theoremstyle{remark}
\newtheorem{remark}{Remark}
\renewcommand{\algorithmicrequire}{\textbf{Input:}}
\renewcommand{\algorithmicif}{\textbf{If}}
\renewcommand{\algorithmicelse}{\textbf{Else}}
\renewcommand{\algorithmicelsif}{\textbf{Else if}}
\renewcommand{\algorithmicendif}{\textbf{End if}}
\renewcommand{\algorithmicwhile}{\textbf{While}}
\renewcommand{\algorithmicendwhile}{\textbf{End while}}
\renewcommand{\algorithmicfor}{\textbf{For}}
\renewcommand{\algorithmicforall}{\textbf{For all}}
\renewcommand{\algorithmicendfor}{\textbf{End for}}
\theoremstyle{plain}
\newtheorem{theoremA}[theorem]{Theorem}
\newtheorem{lemmaA}[lemma]{Lemma}
\newtheorem{propertyA}[property]{Property}
\newtheorem{corollaryA}[corollary]{Corollary}
\theoremstyle{definition}
\newtheorem{assumptionA}[assumption]{Assumption}
\theoremstyle{remark}
\newtheorem{remarkA}[remark]{Remark}

\DeclareMathOperator{\logit}{logit}
\newcommand{\calD}{\mathcal{D}}   %
\newcommand{\calC}{\mathcal{C}}   %
\newcommand{\calK}{\mathcal{K}}   %
\newcommand{\calA}{\mathcal{A}}   %
\newcommand{\calO}{\mathcal{O}}   %
\newcommand{\calH}{\mathcal{H}}   %
\newcommand{\calY}{\mathcal{Y}}   %
\newcommand{\calR}{\mathcal{R}}   %
\newcommand{\pibar}{\bar{\pi}}    %
\newcommand{\gbar}{\bar{g}}       %
\newcommand{\LR}{\mathrm{LR}}     %
\newcommand{\E}{\mathbb{E}}       %
\newcommand{\R}{\mathbb{R}}       %
\newcommand{\BC}{\mathrm{BC}}     %
\newcommand{\ueps}{\underline{\varepsilon}}   %
\newcommand{\vA}{\mathbf{A}}                 %
\newcommand{\vV}{\mathbf{V}}                 %
\newcommand{\vv}{\mathbf{v}}                 %
\newcommand{\ve}{\mathbf{e}}                 %
\newcommand{\vkappa}{\boldsymbol{\kappa}}    %
\newcommand{\vomega}{\boldsymbol{\omega}}    %
\newcommand{\vgamma}{\boldsymbol{\gamma}}    %
\newcommand{\vTheta}{\boldsymbol{\Theta}}    %

\graphicspath{{Figures/}{Figures/MuSiQue/}{Figures/ProloNg/}}

\icmltitlerunning{Attributing Abstention in Decentralized Heterogeneous Multi-Agent Systems}

\begin{document}

\twocolumn[
  \icmltitle{Can't Be Done or Can't Do? Attributing Abstention\texorpdfstring{\\}{ }in Decentralized Heterogeneous Multi-Agent Systems}

  \icmlsetsymbol{equal}{*}

  \begin{icmlauthorlist}
    \icmlauthor{Guojun Zhu}{equal,ucas,nus}
    \icmlauthor{Zhi Zhang}{equal,ucla}
    \icmlauthor{Xinyou Chen}{equal,thu}
    \icmlauthor{Doudou Zhou}{nus}
  \end{icmlauthorlist}
  \begin{center}
    \vskip -0.08in
    \textbf{Project page:} \href{https://whoa-mas.github.io/}{\texttt{https://whoa-mas.github.io}}
    \vskip -0.08in
  \end{center}

  \icmlaffiliation{ucas}{School of Mathematical Sciences, University of Chinese Academy of Sciences}
  \icmlaffiliation{nus}{Department of Statistics and Data Science, National University of Singapore}
  \icmlaffiliation{thu}{Department of Statistics and Data Science, Tsinghua University}
  \icmlaffiliation{ucla}{Department of Statistics and Data Science, University of California, Los Angeles}

  \icmlcorrespondingauthor{Doudou Zhou}{ddzhou@nus.edu.sg}

  \icmlkeywords{Multi-Agent Systems, Abstention, Latent Variable Models, Large Language Models}

  \vskip 0.12in
]

\begin{NoHyper}\printAffiliationsAndNotice{\icmlEqualContribution}\end{NoHyper}

\begin{abstract}
When an agent in multi-agent systems (MAS) abstains, other agents must judge whether the task cannot be done or the agent cannot do it. Blaming the task wrongly gives up an answerable task, and blaming the agent wrongly keeps the MAS asking until someone fabricates an answer. Existing MAS trust self-reported causes, which mostly blame the task, or count abstentions, so they cannot reduce one error without raising the other. In a heterogeneous MAS, however, who abstained reveals the cause, because agents differ in how often they abstain on answerable tasks. 
We propose \textbf{WHOA} (WHO Abstained), which profiles each agent on a few labeled tasks with a latent-class model of abstentions and answers. In deployment, each agent computes the posterior that a task is unanswerable from the profiles of the agents who abstained, and decides whether to deliver an answer, abstain or keep asking.
We also give theoretical guarantees that using who abstained beats counting abstentions. On MuSiQue, WHOA lowers both errors and outperforms eight baselines in error rate, accuracy and paired accuracy, and it also leads on ProloNg, a benchmark of long deductions. Code and data are available at \href{https://github.com/zgj19stat/whoa}{github.com/zgj19stat/whoa}.
\end{abstract}

\section{Introduction}
\label{sec:intro}

Agents are now deployed to complete entire tasks for users.
An agent has two parts: a large language model (LLM) that reasons and the surrounding software, called a harness. 
Yet not all tasks can be completed: some lack key information or rest on false premises, and others exceed the agent's ability. In either case, the agent should abstain, that is, stop without delivering an answer~\citep{wen2025,luo2026,liux2026}.
In practice, however, agents often fail to abstain, and both parts are to blame. LLMs hallucinate plausible facts, and reasoning fine-tuning even lowers abstention performance by 24\% on average~\citep{kirichenko2025}. Meanwhile, most harnesses retry on failure and push agents to keep trying rather than stop~\citep{xie2026}.
Furthermore, a useful abstention should also state its cause. Following \citet{wen2025}, \emph{task-driven abstention} (``can't be done'') occurs when the task is unanswerable, whereas \emph{model-driven abstention} (``can't do'') occurs when an answerable task exceeds the agent's ability.
Yet agents are also poor at \emph{attribution}, so their self-reported causes are unreliable. On ConfuseBench and UA-Bench, LLMs mostly blame the task~\citep{liuj2025,ren2026}.
A single agent thus struggles both to stop when it should and to explain why it stopped.

\begin{figure}[!b]
\centering
\includegraphics[width=0.92\linewidth]{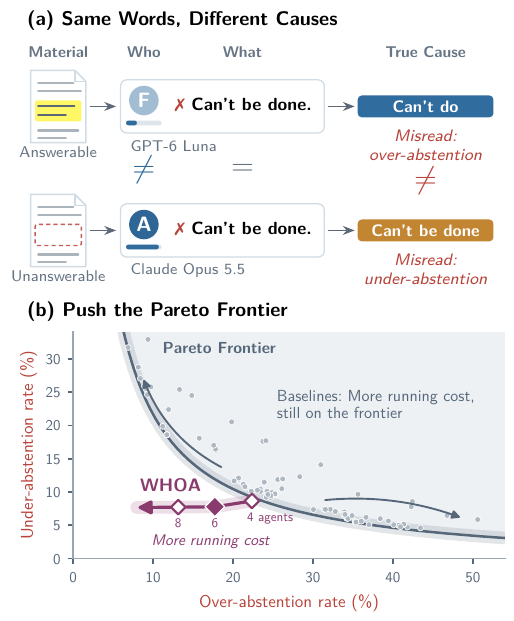}
\caption{Motivation of WHOA on MuSiQue-Audited. (a) Two records from a task pair. (b) Grey dots are the 116 baseline settings, which use the same six agents as WHOA at the filled diamond.}
\label{fig:motivation}
\end{figure}

A natural idea is to combine multiple agents into multi-agent systems (MAS), in which agents review one another's answers, vote or debate before delivering an answer or abstaining~\citep{feng2024,karge2026,madhusudhan2026,wang2026}.
Most existing MAS, however, leave the final decision to a single role, such as the Verifier in MM-AQA~\citep{madhusudhan2026} or the orchestrator in EARS~\citep{xie2026}.
Once the deciding role misreads an abstention, no other agent can correct it. 
We therefore consider decentralized MAS~\citep{zhan2026,zhu2026,shah2026}, which leave the final decision to a MAS-wide rule instead of a single role. 
Each agent posts its stance, either an answer or an abstention with a self-reported cause, as a record on a shared board, and the rule aggregates all records.
An abstention thus remains on the board, and later agents must judge whether the MAS should abstain or ask another agent.
As Figure~\ref{fig:motivation}(a) shows, misreading this record causes two opposite errors. Mistaking model-driven for task-driven abstention leads to \emph{over-abstention}, in which the MAS gives up an answerable task. The reverse leads to \emph{under-abstention}, in which the MAS keeps asking until an agent fabricates an answer to an unanswerable task.

Existing MAS handle an agent's abstention in two main ways: trusting self-reported causes~\citep{xie2026}, or asking more agents and aggregating stances via voting, Reasoner--Verifier checks or debate~\citep{madhusudhan2026,wang2026}.
Both approaches can only trade off the two errors along a Pareto frontier. In MM-AQA, no setting exceeds 65\% accuracy on both answerable and unanswerable tasks at once~\citep{madhusudhan2026}, and in our experiments, existing methods merely slide along this frontier even at higher running cost (Figure~\ref{fig:motivation}(b)).
Neither approach considers who abstained: self-reported causes are unreliable, and aggregation counts abstentions as interchangeable votes.
Moreover, prior work often uses homogeneous MAS~\citep{madhusudhan2026,du2024}, in which who abstained carries no extra information, so the Pareto frontier is unavoidable (Property~\ref{prop:id}). 
We therefore turn to heterogeneous MAS, which commonly mix stronger, more expensive LLMs with weaker, cheaper ones to balance performance and cost~\citep{ye2025}.

In heterogeneous MAS, however, who abstained is itself a clue.
Suppose agents~A and~B abstain equally often on unanswerable tasks, whereas on answerable tasks A rarely abstains and B often does.
A ``can't be done'' record from~A is then stronger evidence that the task is unanswerable than the same record from~B.
Figure~\ref{fig:motivation}(a) shows a MuSiQue-Audited task pair that asks ``What language was used by the author of \textit{Train to Pakistan}?''
On the answerable version, almost all other agents answer ``English'', but GPT-6 Luna overlooks a supporting passage and reports its own blind spot as a flaw in the task: ``Doesn't look like anything to Luna.''\footnote{Adapted from ``Doesn't look like anything to me,'' which the AI agents say in the TV series \textit{Westworld}.}
On the unanswerable version, with that passage removed, Claude Opus 5.5 posts the same ``can't be done'' record, and this time the task truly cannot be answered.
The same words have different causes, and here the answer to ``Can't be done or can't do?'' lies in who abstained.
Inferring hidden truth from reporters of unequal reliability is a classic statistical problem~\citep{dawid1979}.
Item response theory (IRT)~\citep{rasch1960,lord1980} and latent-truth inference in crowdsourcing address closely related settings and have recently been used to model LLM ability~\citep{maiapolo2024,song2025} and aggregate LLM judgments~\citep{sun2025}.

Who should use this clue?
The simplest idea is to show the LLM abstention records signed with the names of their agents, but in our exploratory experiments, LLMs barely use signatures without harness guidance (Appendix~\ref{app:explore}).
Using ``who abstained'' therefore belongs in the harness.
We show the LLM only anonymous records and give the harness two responsibilities: to infer whether each abstention is more likely task-driven or model-driven and to pick the next task and query for an idle agent.
Both require knowing how often each agent abstains on answerable and unanswerable tasks, so we formulate a probabilistic model for the stances on the shared board, in which each task has a latent class of answerability and a difficulty, and each agent has a profile of ability, caution, susceptibility and hallucination tendency.
Self-reported causes enter as noisy labels, and the profiles are estimated before deployment on a small set of profiling tasks.
With these profiles, the Attributor in the harness computes the posterior probability that a task is unanswerable, weighting each abstention by the profile of the agent who posted it rather than assuming which agent is more trustworthy (Remark~\ref{rem:who}).
The Router uses the same profiles to pick the task and query with the largest expected gain for an idle agent.
We call this method {\bf WHOA} (WHO Abstained).

Our contributions are fourfold.
First, we formulate abstention attribution in MAS and show that misreading the cause of an abstention drives the trade-off along the Pareto frontier.
Second, we propose WHOA, a two-stage method that models abstentions and answers through each agent's profile.
Third, we prove that the risk of misreading abstentions falls no faster than $n^{-1/2}$ in the MAS size $n$ for rules that only count abstentions, but can fall exponentially for rules that use ``who abstained'' (Theorems~\ref{thm:rate} and~\ref{thm:count}).
Finally, we audit and release MuSiQue-Audited, on which WHOA with six LLMs outperforms all eight baselines in error rate, accuracy and paired accuracy. Its error rate is 12.75\% against 15.16\% for the best baseline and keeps falling as running cost grows. On ProloNg, WHOA with five LLMs also outperforms every baseline, with an error rate of 10.98\% against 14.48\%.

\enlargethispage{\baselineskip}
\section{Related Work}
\label{sec:related}

\noindent{\bf Abstention of a single agent.} Abstention was first studied for a single LLM, which should decline to answer when a question is flawed or beyond its ability \citep{wen2025,kirichenko2025}, and has recently been extended to agents \citep{luo2026,liux2026} and to benchmarks that ask a model to explain why it abstains \citep{liuj2025,ren2026}. They evaluate an agent's own abstention, whereas WHOA asks how other agents should read it.

\noindent{\bf Abstention in MAS.} Several MAS already use multiple LLMs to decide whether to abstain, from multi-LLM collaboration \citep{feng2024} and Reasoner--Verifier pipelines \citep{madhusudhan2026} to conformal aggregation after debate \citep{wang2026} and voting among agents that abstain when unsure \citep{karge2026}. Others decide whether to collaborate at all \citep{wei2026} or let sub-agents report their reasons to an orchestrator \citep{xie2026}. In these MAS, a fixed role makes the final call or abstentions count as interchangeable votes, and none of them reads an abstention against the profile of the agent who posted it.

\noindent{\bf Decentralized MAS and conformity.} Decentralized MAS coordinate through a shared board instead of a central orchestrator \citep{zhan2026,zhu2026,shah2026,mieczkowski2026}. LLM agents in a MAS also conform to their peers: they compromise between experts and non-experts, defer to reviewers who approved a wrong answer, and cascade after early answers \citep{pappu2026,shehata2026,hashemi2026}, while withheld dissent locks a discussion into a wrong initial majority \citep{mansuri2026}. WHOA shows that abstention records spread in the same way (Appendix~\ref{app:explore}) and models this through the susceptibility of each agent.

\noindent{\bf Ability modeling and latent-truth inference.} Heterogeneous MAS built on different LLMs can outperform homogeneous ones \citep{ye2025}, and IRT measures the differences among LLMs for evaluation with few examples \citep{maiapolo2024} or for routing queries \citep{song2025}. In crowdsourcing, \citet{dawid1979} give each item a latent class and each annotator its own error rates. Weighting annotators, or LLM judges \citep{sun2025}, by reliability then has an exponentially small error \citep{berend2015,gao2016}. WHOA takes answerability as the latent class and adds task difficulty, the effect of earlier records and self-reported causes, so each abstention informs both the task and its agent.

\section{WHOA}
\label{sec:method}
\begin{figure*}[t]
\centering
\includegraphics[width=\linewidth]{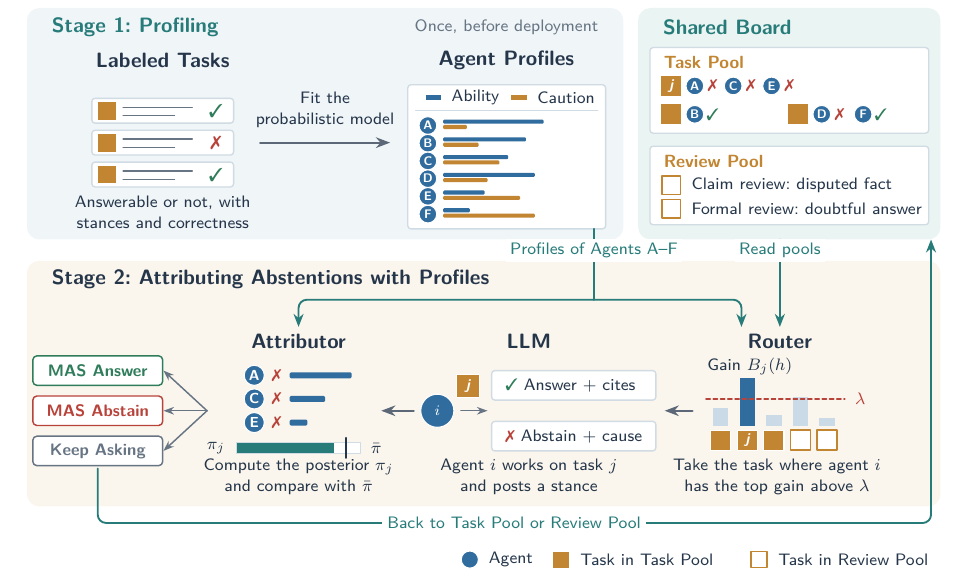}
\caption{Overview of WHOA. Stage 1 fits the probabilistic model of WHOA to the stances, self-reported causes and answer correctness on profiling tasks, once before deployment. The bars illustrate the ability $\theta_i$ and caution $\tau_i$ of agents A–F. Stage 2 shows one round of agent $i$, and every agent runs the same round on the shared board, with no central orchestrator.}
\label{fig:pipeline}
\end{figure*}

To use ``who abstained'', WHOA characterizes each agent by a numerical profile of ability, caution in abstaining, susceptibility to earlier records and hallucination tendency, namely how often it still answers unanswerable tasks, since the names of the LLMs alone do not show how the agents differ.
The profiles and the system-level parameters shared across the MAS must be learned from labeled data, so WHOA has two stages (Figure~\ref{fig:pipeline}).
Stage~1 estimates these parameters on a small set of labeled tasks, called profiling tasks, following \citet{wang2026} and \citet{karge2026}.
Without profiling tasks, an online variant of WHOA estimates these parameters during deployment from feedback on the decisions of the MAS (Appendix~\ref{app:online}).
In deployment, Stage~2 uses these profiles to attribute each abstention, pick the next task for an idle agent and decide on each task whether the MAS abstains, delivers an answer or keeps asking.

\subsection{Stage 1: Profiling}
\label{sec:setup}
Let $\calC$ denote the set of profiling tasks, each with known labels.
On each task, every agent reads the same material in separate sessions and states a stance, either answering with quotes from the material or abstaining with a self-reported cause (``can't be done'' or ``can't do'').
The counts of anonymous records shown to each agent are randomly assigned to separate task difficulty from the effect of these records.
An agent that abstains is prompted for a forced answer, which is scored to separate ability from caution.

Let $Z_j \in \{0, 1\}$ equal $1$ if task $j$ is unanswerable, with $P(Z_j = 1) = \rho$, and let each answerable task ($Z_j = 0$) have difficulty $\beta_j \sim F = N(0, \nu^2)$.
For agent $i$ on task $j$, let $A_{ij}, Y_{ij} \in \{0, 1\}$ indicate abstention ($A_{ij} = 1$) and a correct answer ($Y_{ij} = 1$), and let $\vV_{ij} \in \mathbb{N}^3$ be the displayed counts of the three kinds of anonymous records (``can't be done'', ``can't do'' and ``willing to answer'').
WHOA models abstention on unanswerable and answerable tasks and answer correctness as:
\begin{equation}
    \begin{aligned}
    P(A_{ij}=1 \mid Z_j=1) &= 1 - \varepsilon_i,\\
    P(A_{ij}=1 \mid Z_j=0, \beta_j) &= \sigma(\alpha\beta_j - \theta_i + \tau_i + \vkappa_i^{\top}\vV_{ij}),\\
    P(Y_{ij}=1 \mid Z_j=0, \beta_j) &= \sigma(\theta_i - \beta_j) =: p_{ij},
    \end{aligned}
    \label{eq:model}
\end{equation}
where $\sigma(x) = 1 / (1 + e^{-x})$ and $\alpha > 0$ is the difficulty slope.
Agent $i$'s profile consists of its hallucination tendency $\varepsilon_i$, ability $\theta_i$, caution $\tau_i$ and susceptibility $\vkappa_i \in \R^3$.
The two probabilities given $Z_j=0$ take the ability-minus-difficulty form of IRT~\citep{song2025}.
A larger $\varepsilon_i$ means agent $i$ answers unanswerable tasks more often.
On answerable tasks, higher $\theta_i$ and lower $\tau_i$ reduce abstention, and the three entries of $\vkappa_i$ measure how much one additional displayed record of each kind changes the log-odds of abstaining.
Given abstentions alone, $\theta_i$ and $\tau_i$ enter only through their difference, and answer correctness separates them.

When agent $i$ abstains on task $j$, let $S_{ij} \in \{0, 1\}$ be its self-reported cause, $1$ for ``can't be done'' and $0$ for ``can't do''.
WHOA takes $S_{ij}$ as a noisy label of the true cause:
\begin{equation}
    \begin{aligned}
    P(S_{ij}=1 \mid A_{ij}=1, Z_j=1) &= 1 - \eta_1,\\
    P(S_{ij}=1 \mid A_{ij}=1, Z_j=0) &= \eta_0,
    \end{aligned}
    \label{eq:report}
\end{equation}
where the misreporting rates $\eta_0$ and $\eta_1$ are shared across the MAS.
Let $\calD_j$ denote the records on task $j$, namely its stances and, in Stage~2, the results of the checks in Section~\ref{sec:stage2}, and write $\mu_{ij}(\beta) = P(A_{ij}=1 \mid Z_j=0, \beta_j=\beta)$.
From Eqs.~\eqref{eq:model} and~\eqref{eq:report}, the product over the agents that have stated a stance is the likelihood $L_1(\calD_j)$ when task $j$ is unanswerable and $L_0(\calD_j \mid \beta)$ when it is answerable:
\begin{gather}
    L_1(\calD_j) = \prod_i \big\{(1 - \varepsilon_i)(1 - \eta_1)^{S_{ij}}\eta_1^{1 - S_{ij}}\big\}^{A_{ij}}\varepsilon_i^{1 - A_{ij}}, \label{eq:L1}\\
    \begin{aligned}
    L_0(\calD_j \mid \beta) = \prod_i &\big\{\mu_{ij}(\beta)\eta_0^{S_{ij}}(1 - \eta_0)^{1 - S_{ij}}\big\}^{A_{ij}}\\
    &\times \big\{1 - \mu_{ij}(\beta)\big\}^{1 - A_{ij}}.
    \end{aligned} \label{eq:L0}
\end{gather}
Let $\vTheta$ denote all agent profiles and the system-level parameters $(\alpha, \nu, \eta_0, \eta_1)$.
We estimate $\vTheta$ by maximizing the marginal likelihood on $\calC$:
\begin{equation}
    \hat\vTheta = \arg\max_{\vTheta} \sum_{j \in \calC} [Z_j \log L_1(\calD_j) + (1 - Z_j) \log L_0^{\calY}(\calD_j)],
    \label{eq:mle}
\end{equation}
where $L_0^{\calY}(\calD_j) = \int L_0(\calD_j \mid \beta)\,P(\calY_j \mid \beta)\,dF(\beta)$.
Here $\calY_j$ collects the answer-correctness observations on task $j$, which given $\beta_j$ are independent across agents and of the stances, with $P(\calY_j \mid \beta)$ following from Eq.~\eqref{eq:model} and a correlation $r$ between repeated answers of one agent, estimated together with $\vTheta$ (Appendix~\ref{app:setup}). We set $\rho$ to its maximum likelihood estimate, the share of unanswerable tasks in $\calC$.

Beyond stances, WHOA also uses check results and the quote features of an answer.
For agent $k$'s answer on task $j$, the quote features $\ve_{kj}$ include the share of quotes found in the material, how many distinct paragraphs they cover, whether adjacent reasoning steps share an entity and whether the reasoning relies on outside knowledge.
By cross-fitting on $\calC$, Stage~1 obtains the quote-feature coefficients $(\hat\vomega, \hat\vgamma)$ for adjusting the posterior probability that a task is unanswerable and the answer-correctness probability, the likelihood ratio $\LR_m(o)$ of agent $m$'s check result $o$ and the recalibration coefficients $(\hat\zeta_0, \hat\zeta_1)$ that align this posterior with observed frequencies on $\calC$ (Appendix~\ref{app:setup}).

\subsection{Stage 2: Attributing Abstentions with Profiles}
\label{sec:stage2}

In deployment, each agent runs the same round.
The Router picks a task and a query for an idle agent, its LLM carries out the query, and the Attributor updates the posterior and decides how to proceed.
Both follow fixed, interpretable rules, so no central orchestrator is needed.
Open tasks sit in two pools.
In the task pool, tasks await more stances, and agents see only anonymous earlier records.
Tasks enter the review pool when stances conflict or an answer needs verification before closing, and there agents also see the answers, quotes and reasons to perform one of two checks.
In a claim review, an agent checks whether the material states a disputed fact, and in a formal review, an agent new to the task examines all answers and reasons.

Write $L_0(\calD_j) = \int L_0(\calD_j \mid \beta)\,dF(\beta)$.
By Bayes' rule and Eqs.~\eqref{eq:L1} and~\eqref{eq:L0}, the Attributor computes, from the stances in $\calD_j$, the posterior probability that task $j$ is unanswerable:
\begin{equation}
    \medmuskip=2mu \thickmuskip=2.5mu
    \pi_j = \frac{\rho L_1(\calD_j)}{\rho L_1(\calD_j) + (1 - \rho) L_0(\calD_j)}.
    \label{eq:post}
\end{equation}
Let $\hat p_{kj} = \E[\sigma(\theta_k - \beta_j) \mid \calD_j, Z_j = 0]$ denote agent $k$'s answer-correctness probability.
The Attributor then incorporates the quote features of each answer and the result of each check with the Stage~1 coefficients (Eqs.~\eqref{eq:evidfit} and~\eqref{eq:lrfit} in Appendix~\ref{app:setup}).
The two quantities used for decisions are:
\begin{equation}
    \begin{aligned}
    \logit\check\pi_j &= \hat\zeta_0 + \hat\zeta_1\logit\pi_j + \sum\nolimits_{k \in \calA_j}\hat\vomega^{\top}\ve_{kj}\\
    &\quad + \sum\nolimits_{(m, o) \in \calO_j}\log\LR_m(o),\\
    \logit\check p_{kj} &= \logit\hat p_{kj} + \hat\vgamma^{\top}\ve_{kj},
    \end{aligned}
    \label{eq:update}
\end{equation}
where $\calA_j$ is the set of agents that have answered task $j$ and $\calO_j$ collects the check results on task $j$, each with the agent $m$ that gave it.
The coefficients $(\hat\zeta_0, \hat\zeta_1)$ recalibrate $\pi_j$, and each term of the two sums adds the log-likelihood ratio of one piece of evidence, as Bayes' rule does when the pieces are conditionally independent given $Z_j$.

The posterior $\pi_j$ reflects who abstained.
Consider an agent $i$ that usually abstains on unanswerable tasks (small $\varepsilon_i$).
If $\theta_i - \tau_i$ is large, it rarely abstains on answerable tasks and its abstention sharply raises $\pi_j$, whereas if it also often abstains on answerable tasks, its abstention barely changes $\pi_j$.
Rules that only count abstentions cannot make this distinction.

Let a rule $\phi(\calD_j) \in [0, 1]$ give the probability that the MAS abstains on task $j$, with over-abstention rate $R_A(\phi) = \E[\phi \mid Z_j = 0]$ and under-abstention rate $R_U(\phi) = \E[1 - \phi \mid Z_j = 1]$.
Write $\vA_{\cdot j} = (A_{1j}, \dots, A_{nj})$ for the abstention vector of the $n$ agents on task $j$ and $s(\vA_{\cdot j}) = \sum_i A_{ij}$ for the number of abstentions.
We say that the agents state their stances independently when $\vV_{ij} = 0$ for all $i$, that is, without seeing any earlier records, in which case $\mu_{ij}(\beta) = \sigma(\alpha\beta - \theta_i + \tau_i)$.

\begin{property}\label{prop:id}
Suppose that the agents state their stances independently and only $\vA_{\cdot j}$ is observed.
Let $R^{*}(t) = \inf\{R_U(\phi) : R_A(\phi) \le t\}$, and let $R_S^{*}(t)$ be the same infimum over rules that depend only on $s(\vA_{\cdot j})$.
\begin{enumerate}[label=(\roman*),leftmargin=*,itemsep=1pt,topsep=2pt]
\item If $\theta_i - \tau_i$ and $\varepsilon_i \in (0, 1)$ are the same for all $i$, then $s(\vA_{\cdot j})$ is a sufficient statistic for $Z_j$ and $R_S^{*}(t) = R^{*}(t)$ for all $t \in [0, 1]$. At difficulty $\beta^{*} = (\theta_1 - \tau_1 + \logit(1 - \varepsilon_1)) / \alpha$, an answerable task and an unanswerable task give the same distribution of $\vA_{\cdot j}$.
\item If $\varepsilon_i \in (0, 1)$ is the same for all $i$ and there exist $i \ne k$ with $\theta_i - \tau_i \ne \theta_k - \tau_k$, then $R^{*}(t) < R_S^{*}(t)$ for some $t \in (0, 1)$, and there exists a rule whose $R_A$ and $R_U$ are both strictly lower than those of some rule optimal among rules that depend only on $s(\vA_{\cdot j})$.
\end{enumerate}
\end{property}

In homogeneous MAS, who abstained carries no extra information: no rule can improve on the Pareto frontier of counting abstentions, and answerable tasks of difficulty $\beta^{*}$ are indistinguishable from unanswerable tasks (Property~\ref{prop:id}(i)).
This frontier matches the trade-off observed in MM-AQA~\citep{madhusudhan2026}.
When all agents share the same $\varepsilon_i$ but two differ in $\theta_i - \tau_i$, the number of abstentions is no longer sufficient, and using who abstained can lower both error rates at once (Property~\ref{prop:id}(ii)).

Given $\check\pi_j$ and $\check p_{kj}$, the Router picks a task and a query for an idle agent.
If agent $k$'s answer is delivered, the expected net score is $G_{kj} = (1 - \check\pi_j)\check p_{kj} - c_u \check\pi_j$, where a correct answer scores $1$ and $c_u$ is the cost of answering an unanswerable task.
The candidate answerers $\calK_j$ are the agents that have stated a stance on task $j$, since abstaining agents can be prompted for a forced answer.
Closing task $j$ means that the MAS abstains, which scores $0$, or delivers an answer, and the value of closing it immediately is $\Gamma_j(\calD_j) = \max\{0, \max_{k \in \calK_j} G_{kj}\}$.
A query $h$ on task $j$ asks one agent to state a stance or check a disputed claim.
Using the profile of that agent, the Router predicts the distribution of the result $o_h$ and computes the expected gain:
\begin{equation}
    B_j(h) = \sum_o P(o_h = o \mid \calD_j)\Gamma_j(\calD_j \cup \{o\}) - \Gamma_j(\calD_j).
    \label{eq:invite}
\end{equation}
Only a query whose result can change the closing action has $B_j(h) > 0$.
The Router lets the idle agent take task $j$ only if a query of the idle agent has the largest gain among the queries of all agents on task $j$, and otherwise leaves task $j$ to the agent with that query.
Among such tasks, the idle agent takes the one with the largest gain if this gain exceeds the asking cost $\lambda$, and otherwise takes no task.

The Attributor keeps task $j$ open while it is worth asking and moves to close it otherwise.
With $k^{*} = \arg\max_{k \in \calK_j} G_{kj}$ and thresholds $\pibar$ and $\gbar$, it decides top-down:
\begin{equation}
    \text{Decision} = \begin{cases}
    \text{keep asking}, & \max_h B_j(h) > \lambda,\\
    \text{abstain}, & \check\pi_j \ge \pibar,\\
    \text{deliver $k^{*}$'s answer}, & G_{k^{*}j} \ge \gbar,\\
    \text{run a formal review}, & \text{otherwise}.
    \end{cases}
    \label{eq:decide}
\end{equation}
While the MAS keeps asking or a formal review is pending, task $j$ remains in the task pool or the review pool.
If an answer still cannot be delivered after a formal review, the Attributor withholds it and the MAS abstains.
If $k^{*}$ is chosen for delivery and has abstained, it is prompted for a forced answer, which directly reduces over-abstention.
Algorithm~\ref{alg:whoa} in Appendix~\ref{app:setup} gives the full steps.

\section{Theoretical Guarantees}
\label{sec:theory}

Consider the attribution step of Stage 2: each of $n$ agents states its stance once on a random task $j$ drawn as in Section~\ref{sec:setup}, and a rule $\phi$ decides from $\calD_j$ whether the MAS abstains. The attribution risk is $\calR(\phi)=\rho R_U(\phi)+(1-\rho)R_A(\phi)$, with minimum $\calR_n^{*}=\inf_\phi\calR(\phi)$. We measure how well one stance of agent $i$ separates an unanswerable task from an answerable task of difficulty $\beta$ by the Bhattacharyya distance between its two distributions:
\begin{equation}
    \begin{aligned}
    D_{ij}(\beta)=-\log\Big[&\sqrt{\varepsilon_i\,(1-\mu_{ij}(\beta))}\\
    &+b_\eta\sqrt{(1-\varepsilon_i)\,\mu_{ij}(\beta)}\Big],
    \end{aligned}
    \label{eq:D}
\end{equation}
where $b_\eta=\sqrt{\eta_0(1-\eta_1)}+\sqrt{(1-\eta_0)\eta_1}\in[0,1]$ equals 1 exactly when self-reported causes carry no information ($\eta_0=1-\eta_1$). Let $D_n(\beta)=\frac1n\sum_{i=1}^{n}D_{ij}(\beta)$ be the average distance, and let $D_n^{*}=\inf_{\beta}D_n(\beta)$ be its value at the difficulty where answerable tasks look most like unanswerable ones. We call $D_n^{*}$ the \emph{attribution exponent}, as it governs the exponential rate in Theorem~\ref{thm:rate}.

\begin{assumption}\label{as:bound}
For some constants $\ueps\in(0,1/2]$, $M$, $0<\underline\alpha\le\bar\alpha$ and $0<\underline\nu\le\bar\nu$ independent of $n$, $\varepsilon_i\in[\ueps,1-\ueps]$ and $|\theta_i-\tau_i|\le M$ for all $i$, $\alpha\in[\underline\alpha,\bar\alpha]$ and $\nu\in[\underline\nu,\bar\nu]$.
\end{assumption}

Assumption~\ref{as:bound} only bounds the profiles, as Stage 1 does.

\begin{theorem}\label{thm:rate}
Suppose that Assumption~\ref{as:bound} holds, the agents state their stances independently, and $b_\eta>0$. Then:
\begin{equation}
    \begin{aligned}
    \calR_n^{*}&\ge\frac{\min\{\rho,1-\rho\}}{2}\int e^{-2nD_n(\beta)}\,dF(\beta),\\
    \calR_n^{*}&\le\frac{e\sqrt3}{2\,b_\eta\sqrt{\ueps}}\;n^{3/2}\,e^{-nD_n^{*}}.
    \end{aligned}
    \label{eq:rate}
\end{equation}
\end{theorem}

The two exponents in Theorem~\ref{thm:rate} match up to a factor of 2. \textbf{Whether the attribution risk decays exponentially is thus determined by $D_n^{*}$}, through which the MAS size, the differences among agents and self-reported causes enter.

A counting rule $\phi$ decides from $s(\vA_{\cdot j})$ alone and treats abstentions as interchangeable votes, like majority voting.

\begin{theorem}\label{thm:count}
Suppose that Assumption~\ref{as:bound} holds and the agents state their stances independently. There exist $c_S>0$ and $n_0$, depending only on the constants in Assumption~\ref{as:bound}, such that every counting rule $\phi$ satisfies, for $n\ge n_0$:
\begin{equation}
    \calR(\phi)\ \ge\ c_S\,\min\{\rho,1-\rho\}\,n^{-1/2}.
    \label{eq:count}
\end{equation}
\end{theorem}

Theorem~\ref{thm:count} shows that \textbf{the attribution risk of every counting rule falls no faster than $n^{-1/2}$, however much the agents differ}, far slower than the exponential rate in Theorem~\ref{thm:rate}. The reason is that some $\beta$ gives both classes of tasks the same $\E[s(\vA_{\cdot j})]$, so $s(\vA_{\cdot j})$ cannot separate them there.

\begin{corollary}\label{cor:sep}
Suppose that Assumption~\ref{as:bound} holds, the agents state their stances independently, $b_\eta>0$ and $D_n^{*}\ge D>0$. Let $\calR_{n,S}^{*}$ be the infimum of $\calR$ over counting rules. Then $\calR_{n,S}^{*}/\calR_n^{*}\ge c\,n^{-2}e^{nD}$ for some $c>0$ and all $n\ge n_0$.
\end{corollary}

Corollary~\ref{cor:sep} is our central result: \textbf{in a heterogeneous MAS whose $D_n^{*}$ stays above a positive constant, the risk ratio of counting abstentions to using who abstained grows exponentially with the MAS size}. When self-reported causes carry no information ($b_\eta=1$), as Stage~1 estimates on MuSiQue-Audited, no rule that ignores who abstained can beat counting abstentions (Appendix~\ref{app:proof-list}), so this gap is due to who abstained alone.

\textbf{Further results.} Appendix~\ref{app:proofs} gives all proofs and five more results. First, rules that trust self-reported causes keep both errors above floors set by the first agent asked, however many agents there are (Property~\ref{prop:trust}), as EARS shows in Appendix~\ref{app:setup}. Second, the exponential rate survives the effect of earlier records once the likelihood conditions on them, and ignoring this effect can inflate $\pi_j$, so WHOA models susceptibility (Theorem~\ref{thm:display}). Third, the design of the profiling tasks identifies the profiles, and the extra risk of using $\hat\vTheta$ shrinks at the rate $|\calC|^{-1/2}$ (Theorem~\ref{thm:calib}). Fourth, the Router asks only where a result can change the closing action (Corollary~\ref{cor:voi}). Finally, the most informative agent need not be the most accurate (Remark~\ref{rem:who}).

\section{Experiments}
\label{sec:exp}

\subsection{Setup and Baselines}
\label{sec:exp-setup}

\textbf{Datasets and agents.} MuSiQue-Full \citep{trivedi2022} is a multi-hop question answering dataset, in which a question takes two to four hops, each finding one fact in one supporting passage. Each question has an answerable version, which contains the supporting passages of all hops, and an unanswerable version, which lacks that of at least one hop. Each version is one task, and the two form a pair. Some labels disagree with the passages, so we audit every pair with LLM auditors and replace the 312 mislabeled pairs. The result, MuSiQue-Audited (Appendix~\ref{app:audit}), has 150 profiling and 1,500 evaluation pairs. On it, all methods draw on six agents: Claude Opus 5.5, Claude Sonnet 5.5, Claude Haiku 5.5, GPT-6.1 Sol, GPT-6.1 Terra and GPT-6 Luna.

ProloNg \citep{alnegheimish2026} tests long deductions over Prolog programs of thousands of rules and facts. In each pair, the program proves one query, the answerable task, and lacks one fact to prove the other, the unanswerable task. An answer claims that its query is provable and, in place of quotes, gives one path of the proof, which code grades. We generate 100 profiling and 1,000 evaluation pairs with proofs 16, 18 or 20 rules deep (Appendix~\ref{app:prolong-tasks}) and, to limit the cost, use all agents but Claude Opus 5.5.

\textbf{Metrics.} On answerable tasks, $R_A$ is the over-abstention rate and $C_A$ the correct-delivery rate. On unanswerable tasks, $R_U$ is the under-abstention rate and $C_U$ the correct-abstention rate. The average error rate $\mathrm{Err}=(R_A+R_U)/2$ is the attribution risk of Section~\ref{sec:theory} at $\rho=1/2$, and the average accuracy $\mathrm{Acc}=(C_A+C_U)/2$ also requires delivered answers to be correct. The paired accuracy $\mathrm{PAcc}$ \citep{liux2026} is the share of pairs whose two tasks are both handled correctly. The running cost prices all calls except those of the LLM judge on MuSiQue-Audited, in US dollars per 1,000 tasks (Appendix~\ref{app:setup}). Rate differences are in percentage points (points).

\textbf{Baselines.} Except for MM-AQA and CSC, the eight baselines ask at most $K$ of the agents. Three are common practices: \textbf{First Answer} asks agents in a random order and delivers the first answer \citep{xie2026}, \textbf{All-Approve} delivers it only if all other asked agents approve it \citep{feng2024,madhusudhan2026}, and \textbf{Majority Vote} decides by majority whether to answer or abstain \citep{wang2023,karge2026}. Three are recent MAS with their own rules: \textbf{EARS} \citep{xie2026} trusts self-reported causes, abstaining at the first ``can't be done'' and asking the next agent after a ``can't do'', \textbf{MM-AQA} \citep{madhusudhan2026} lets a Verifier approve the answer of a Reasoner, ask for a revision or abstain, and \textbf{CSC} \citep{wang2026}, used only on MuSiQue-Audited, lets three agents debate and delivers an answer only when a conformal prediction set at a given miscoverage level contains it alone. Two model differences among agents: \textbf{MIRT-Router} asks agents in the order of performance predicted by the IRT module of IRT-Router \citep{song2025}, with a cost setting that also penalizes price, and \textbf{Weighted Vote} weights each stance by the reliability of its agent and abstains when the resulting posterior reaches a threshold. Appendix~\ref{app:setup} gives their full rules and settings. WHOA uses $c_u=1$, $\pibar=0.90$, $\gbar=0$ and, on MuSiQue-Audited, $\lambda=0.02$. Its errors barely change there for $\lambda$ from 0.01 to 0.05, and $\pibar$ and $\gbar$ are nearly optimal on the profiling tasks (Appendix~\ref{app:ablation}). On ProloNg, we use $\lambda=0.01$, which has the lowest $\mathrm{Err}$, and WHOA outperforms every baseline at each $\lambda$ from 0.01 to 0.05 (Appendix~\ref{app:prolong-size}).

\subsection{Results}
\label{sec:exp-results}

\begin{figure*}[t]
\centering
\includegraphics[width=\linewidth]{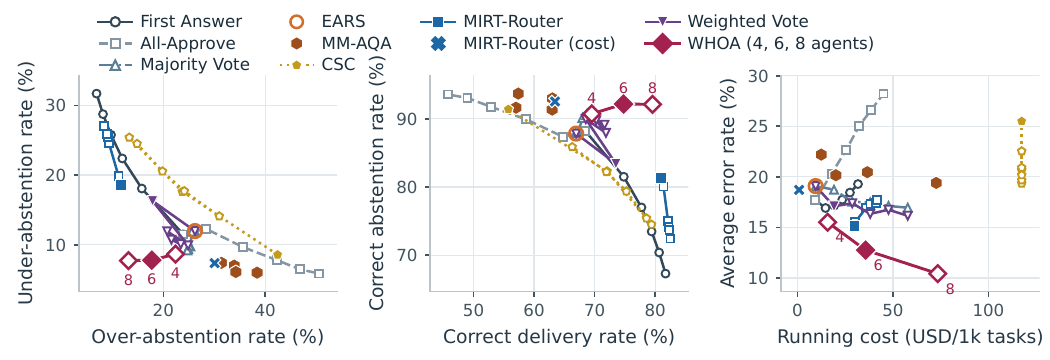}
\caption{Over-abstention and under-abstention rates (left), correct-delivery and correct-abstention rates (middle), and $\mathrm{Err}$ against the running cost (right) on MuSiQue-Audited. Colors group the baselines as in Section~\ref{sec:exp-setup}. Curves vary $K$ from 1 to 6, with Weighted Vote at the threshold 0.5, or the miscoverage level of CSC from 0.05 to 0.50. EARS is drawn at $K=1$, since its six settings nearly coincide, and MM-AQA at its four configurations of Appendix~\ref{app:setup} with the confidence threshold 0. Filled markers are main settings, and diamonds are WHOA with four, six and eight agents (Table~\ref{tab:team}).}
\label{fig:main}
\end{figure*}

\begin{table}[!b]
\caption{Err, Acc and PAcc of each method on MuSiQue-Audited, in \%, with the standard deviation over the five repeats in parentheses. Each baseline uses its setting with the lowest Err. EARS then follows the order of MIRT-Router and gives the same results.}
\label{tab:main}
\setlength{\tabcolsep}{3.2pt}
\begin{center}
\begin{small}
\begin{sc}
\begin{tabular}{@{}lccc@{}}
\toprule
Method & Err & Acc & PAcc \\
\midrule
First Answer & 16.92 (0.54) & 78.16 (0.42) & 59.61 (0.61) \\
All-Approve & 17.69 (0.31) & 78.35 (0.16) & 59.11 (0.30) \\
Majority Vote & 16.95 (0.46) & 79.77 (0.33) & 60.93 (0.69) \\
MM-AQA & 19.40 (0.24) & 77.17 (0.48) & 55.55 (0.93) \\
CSC & 19.35 (0.08) & 76.95 (0.05) & 56.60 (0.16) \\
MIRT-Router & 15.16 (0.17) & 81.17 (0.15) & 64.28 (0.34) \\
EARS & 15.16 (0.17) & 81.17 (0.15) & 64.28 (0.34) \\
Weighted Vote & 15.89 (0.39) & 80.54 (0.41) & 62.76 (0.79) \\
\midrule
WHOA & \textbf{12.75} (0.47) & \textbf{83.47} (0.46) & \textbf{67.95} (0.66) \\
\bottomrule
\end{tabular}
\end{sc}
\end{small}
\end{center}
\vskip -0.1in
\end{table}

On MuSiQue-Audited, WHOA with six agents lies to the lower left of every baseline curve (Figure~\ref{fig:main}), and none of the 116 baseline settings in Figure~\ref{fig:motivation}(b) beats it on both errors. More agents only trade one error for the other in First Answer and All-Approve, which read every abstention the same way. Each extra agent is one more chance to fabricate an answer in First Answer, whose under-abstention rate nearly triples as $K$ grows from 1 to 6, and one more chance to give up an answerable task in All-Approve. WHOA instead takes an abstention as strong evidence that the task cannot be done if its agent rarely abstains on answerable tasks and as weak evidence otherwise, so it lowers both errors at once. The middle panel shows the same pattern, and in the right one, every baseline setting lies above the WHOA curve. WHOA stops asking once a query is not worth the asking cost $\lambda$, so it makes 2.46 calls per task and costs about half of MM-AQA and a third of CSC.

Table~\ref{tab:main} gives each baseline its setting with the lowest $\mathrm{Err}$ on the evaluation tasks, and WHOA still outperforms all of them in every metric, with every paired 95\% interval of $\mathrm{Err}$ and $\mathrm{Acc}$ excluding zero (Table~\ref{tab:paired}). MIRT-Router, EARS and Weighted Vote use differences among agents and beat the other five baselines, yet MIRT-Router ignores whether a task is answerable, and Weighted Vote delivers answers without checking their quotes (Appendix~\ref{app:setup}). WHOA gains most in $\mathrm{PAcc}$, 3.67 points over the best baseline, because the two versions of a pair can receive the same record (Figure~\ref{fig:motivation}(a)), and WHOA tells them apart by who abstained.

\begin{table}[!t]
\caption{WHOA with $n$ agents on MuSiQue-Audited, in \% as in Table~\ref{tab:main}, and its cost in US dollars per 1,000 tasks. Four agents drop the strongest LLM of each provider, Claude Opus 5.5 and GPT-6.1 Sol. Eight add Claude Fable 5.2 and GPT-6.2 Astra.}
\label{tab:team}
\setlength{\tabcolsep}{3.2pt}
\begin{center}
\begin{small}
\begin{sc}
\begin{tabular}{@{}ccccc@{}}
\toprule
$n$ & Err & Acc & PAcc & Cost \\
\midrule
4 & 15.51 (0.13) & 80.13 (0.13) & 61.92 (0.31) & 15.80 \\
6 & 12.75 (0.47) & 83.47 (0.46) & 67.95 (0.66) & 35.76 \\
8 & 10.43 (0.31) & 85.85 (0.33) & 72.51 (0.71) & 73.45 \\
\bottomrule
\end{tabular}
\end{sc}
\end{small}
\end{center}
\vskip -0.1in
\end{table}

More running cost also lowers the $\mathrm{Err}$ of WHOA (Figures~\ref{fig:motivation}(b) and~\ref{fig:main}, Table~\ref{tab:team}). Four agents cost less than half as much as six and still beat six of the eight baselines in $\mathrm{Err}$. Eight agents cost twice as much as six and lower $\mathrm{Err}$ to 10.43\%. Both paired 95\% intervals exclude zero (Appendix~\ref{app:ablation}). Unlike in First Answer, a new agent adds evidence, not a chance to fabricate an answer, so over-abstention falls without more under-abstention.

On MuSiQue-Audited, six personas of one LLM do not replace six LLMs (Appendix~\ref{app:ablation}). $\mathrm{Err}$ rises by 3.72 points with GPT-6.1 Sol, and Claude Opus 5.5 needs 1.7 times the cost for about the same $\mathrm{Err}$. One profile shared by all six hides who abstained and costs 1.16 points in $\mathrm{Err}$ and 2.60 in $\mathrm{PAcc}$, about half and 71\% of the lead over the best baseline.

On both benchmarks, the profiling pairs are 10\% of the evaluation pairs, relatively fewer labeled tasks than \citet{wang2026} and \citet{karge2026} use for calibration. With only 15 pairs on MuSiQue-Audited, WHOA still outperforms every baseline, although Weighted Vote and CSC use all 150 (Appendix~\ref{app:ablation}). The online variant replaces the profiling tasks with feedback on whether each closed task is answerable and also outperforms every baseline (Appendix~\ref{app:online}).

\begin{table}[!t]
\caption{Err, Acc and PAcc of each method on ProloNg, in \%, with the standard deviation over the five repeats in parentheses. Each baseline uses its setting with the lowest Err.}
\label{tab:prolong}
\setlength{\tabcolsep}{3.2pt}
\begin{center}
\begin{small}
\begin{sc}
\begin{tabular}{@{}lccc@{}}
\toprule
Method & Err & Acc & PAcc \\
\midrule
First Answer & 39.12 (1.11) & 58.89 (0.99) & 31.66 (1.11) \\
All-Approve & 37.52 (1.46) & 61.32 (1.24) & 31.88 (2.04) \\
Majority Vote & 28.29 (0.82) & 69.69 (0.74) & 41.72 (1.27) \\
MM-AQA & 14.48 (0.53) & 85.03 (0.52) & 71.50 (0.93) \\
MIRT-Router & 16.58 (0.48) & 78.65 (0.97) & 62.52 (1.65) \\
EARS & 15.98 (0.60) & 79.19 (1.07) & 63.18 (1.81) \\
Weighted Vote & 15.00 (0.53) & 83.76 (0.58) & 70.42 (1.00) \\
\midrule
WHOA & \textbf{10.98} (0.61) & \textbf{88.06} (0.75) & \textbf{78.28} (1.39) \\
\bottomrule
\end{tabular}
\end{sc}
\end{small}
\end{center}
\vskip -0.1in
\end{table}

WHOA also outperforms every baseline on ProloNg (Table~\ref{tab:prolong}), with every paired 95\% interval excluding zero. Its $\mathrm{Err}$ is 3.50 points lower and its $\mathrm{PAcc}$ 6.78 points higher than those of MM-AQA, the best baseline, at less than half the running cost. MIRT-Router delivers every answer of Claude Sonnet 5.5, so it under-abstains on 21.96\% of the unanswerable tasks. The gain again comes from who abstained. Majority Vote counts all abstentions equally, although three of the five agents abstain on most answerable tasks, and over-abstains on 51.04\% of them. Weighted Vote weighs the same abstentions by who posted them and over-abstains on 17.42\%, and WHOA, which also reads each claim review by who abstained, on only 6.08\%. Appendix~\ref{app:prolong} gives the tasks, settings and results by depth, $\lambda$ and number of agents.

\section{Discussion}
\label{sec:discussion}

This paper asks whether a ``can't be done'' record in a decentralized heterogeneous MAS means that the task cannot be done or that its agent cannot do it. The answer lies in who abstained. The Pareto frontier of the baselines is not inherent to abstention but arises when every abstention is read the same way. Heterogeneity, usually valued only for balancing performance and cost, lets a MAS move past this frontier (Property~\ref{prop:id}). Since LLMs barely use signed records (Appendix~\ref{app:explore}), WHOA reads each abstention against the profile of its agent in the harness, without a central orchestrator. It reduces the attribution risk exponentially rather than at the $n^{-1/2}$ rate of counting abstentions, lowers both errors at once and outperforms every baseline on both benchmarks. Its gain over counting can grow exponentially with the MAS size (Corollary~\ref{cor:sep}), and eight agents lower $\mathrm{Err}$ on MuSiQue-Audited to 10.43\% (Table~\ref{tab:team}).

\section*{Impact Statement}
This paper aims to make multi-agent systems built on LLMs abstain more reliably, so that fewer wrong answers reach their users, and we do not foresee societal consequences beyond those of LLM agents in general.

\section*{AI Disclosure Statement}
We used LLMs to audit the labels of MuSiQue (Appendix~\ref{app:audit}), write code, polish the language of the paper and discuss ideas for the theoretical proofs.

\bibliography{reference}
\bibliographystyle{icml2026}

\newpage
\appendix
\numberwithin{equation}{section}
\numberwithin{figure}{section}
\numberwithin{table}{section}
\numberwithin{algorithm}{section}
\onecolumn
\raggedbottom

\textbf{Organization of the appendix.} Appendix~\ref{app:proofs} gives the theoretical results beyond Section~\ref{sec:theory} and proves all results of this paper. Appendix~\ref{app:details} describes MuSiQue-Audited and gives its exploratory experiments, experimental details, ablations and the online variant of WHOA. Appendix~\ref{app:prolong} describes the tasks of ProloNg and gives the experimental details and the results with other asking costs and numbers of agents.

\section{Theoretical Results and Proofs}
\label{app:proofs}
\setcounter{theorem}{0}\renewcommand{\thetheorem}{\thesection.\arabic{theorem}}\renewcommand{\theHtheorem}{\thesection.\arabic{theorem}}
\setcounter{corollary}{0}\renewcommand{\thecorollary}{\thesection.\arabic{corollary}}\renewcommand{\theHcorollary}{\thesection.\arabic{corollary}}
\setcounter{property}{0}\renewcommand{\theproperty}{\thesection.\arabic{property}}\renewcommand{\theHproperty}{\thesection.\arabic{property}}
\setcounter{assumption}{0}\renewcommand{\theassumption}{\thesection.\arabic{assumption}}\renewcommand{\theHassumption}{\thesection.\arabic{assumption}}
\setcounter{remark}{0}\renewcommand{\theremark}{\thesection.\arabic{remark}}\renewcommand{\theHremark}{\thesection.\arabic{remark}}

Appendix~\ref{app:theory-extra} gives the theoretical results beyond Section~\ref{sec:theory}: the assumption on the design of the profiling tasks, the MAS size needed for a target risk, error floors of rules that trust self-reported causes, the effect of the displayed counts, identifiability and plug-in estimation of the profiles, and the value of a query. Appendix~\ref{app:proof-list} proves these results and those of Sections~\ref{sec:method} and~\ref{sec:theory}.

\subsection{Additional Theoretical Results}
\label{app:theory-extra}

\begin{assumptionA}\label{as:calib}
On profiling tasks, $\vV_{ij}$ is randomly assigned and independent of $\beta_j$, the displayed counts of every agent include $0$ and span $\R^3$, $Y_{ij}$ is also observed when an agent abstains, and there exist $i\ne k$ with $\theta_i\ne\theta_k$. The parameter space is compact, the true parameter $\vTheta^{+}_0$ is an interior point, and the Fisher information matrix $I_{\mathrm F}(\vTheta^{+}_0)$ of the profiling data is nonsingular, where $\vTheta^{+}=(\rho,\vTheta)\in\R^{d}$.
\end{assumptionA}

The first half of Assumption~\ref{as:calib} is the design of the profiling tasks in Stage 1, namely randomly assigned records and forced answers after abstention, and its only extra requirement is that the MAS contains two agents of different ability. The second half, used only in Theorem~\ref{thm:calib}(ii), gives the maximum likelihood estimator its standard rate $|\calC|^{-1/2}$.

\begin{corollaryA}\label{cor:rate}
Under the conditions of Theorem~\ref{thm:rate}, the following hold.
\begin{enumerate}[label=(\roman*),leftmargin=*,itemsep=1pt,topsep=2pt]
\item If $D_n^{*}\ge D>0$, then for every $\bar\calR\in(0,1)$, $\calR_n^{*}\le\bar\calR$ whenever $n\ge\frac2D\log\frac{9}{2b_\eta\sqrt{e\ueps}\,\bar\calR D^{3/2}}$. If $b_\eta<1$, one can take $D=\min\{\ueps^{2}/8,\ (1-b_\eta)\ueps/\sqrt2\}$.
\item If $b_\eta=1$ and some $\beta^{*}$ satisfies $\mu_{ij}(\beta^{*})=1-\varepsilon_i$ for all $i$, then $\calR_n^{*}\ge\frac4e\min\{\rho,1-\rho\}f_{*}\sqrt{\ueps(1-\ueps)}\,\alpha^{-1}n^{-1/2}$ whenever $n\ge16\ueps(1-\ueps)/\alpha^2$, where $f_{*}$ is the minimum of the density of $F$ on $[\beta^{*}-1,\beta^{*}+1]$.
\end{enumerate}
\end{corollaryA}

Corollary~\ref{cor:rate}(i) shows that when the attribution exponent has a positive lower bound, $O(D^{-1}\log(1/(\bar\calR D)))$ agents suffice to bring the risk down to $\bar\calR$. As long as self-reported causes carry information, the attribution exponent has a positive lower bound even in a homogeneous MAS. This bound vanishes as $\eta_0\to1$ and $\eta_1\to0$, and the exponential rate can then come only from differences between agents that keep $\mu_{ij}(\beta)$ from equaling $1-\varepsilon_i$ for all $i$ at the same $\beta$. Part (ii) applies when self-reported causes carry no information and some difficulty makes the abstention probability of every agent equal to its abstention probability on unanswerable tasks, \textbf{as in a homogeneous MAS or repeated sampling from a single model}. The risk then decreases at most at the rate $n^{-1/2}$, so the MAS size needed for a target risk $\bar\calR$ is at least of order $\bar\calR^{-2}$.

\begin{propertyA}\label{prop:trust}
Suppose that the agents state their stances independently. A rule is called credulous if it asks $i_1,i_2,\dots$ in turn, delivers the first answer, and abstains as soon as an agent abstains with $S_{ij}=1$. Every credulous rule satisfies $R_A\ge\eta_0\,\E_F[\mu_{i_1j}(\beta)]$ and $R_U\ge\varepsilon_{i_1}$.
\end{propertyA}

Neither lower bound in Property~\ref{prop:trust} depends on the MAS size or on the number of agents asked. \textbf{When self-reported causes are trusted directly, the first agent asked sets a floor on both kinds of error}, and no number of further agents can lower it. The closer $\eta_0$ is to 1, the closer the bound on the over-abstention rate is to the abstention rate of the first agent on answerable tasks. Together with Corollary~\ref{cor:rate}(i), this shows that self-reported causes should enter the posterior as noisy labels rather than decide the outcome of a task directly.

\begin{theoremA}\label{thm:display}
Let the display $\vV_{ij}$, namely the displayed counts of agent $i$ on task $j$, take values in a finite set $\mathcal{V}_i$. Let $\mu_{ij}(\beta;\vv)$ be the abstention probability under display $\vv$, and let $D_{ij}(\beta;\vv)$ be the quantity obtained by replacing $\mu_{ij}(\beta)$ in Eq.~\eqref{eq:D} with $\mu_{ij}(\beta;\vv)$.
\begin{enumerate}[label=(\roman*),leftmargin=*,itemsep=1pt,topsep=2pt]
\item If Assumption~\ref{as:bound} holds and $b_\eta>0$, then $\calR_n^{*}\le e\sqrt{3\max_i|\mathcal{V}_i|}\,(2\,b_\eta\sqrt{\ueps})^{-1}\,n^{3/2}e^{-nD_n^{-*}}$, where $D_n^{-*}=\inf_\beta\frac1n\sum_{i=1}^{n}\min_{\vv\in\mathcal{V}_i}D_{ij}(\beta;\vv)$.
\item Suppose that $\vkappa_i^{\top}\vV_{ij}\ge0$, and let $\tilde\pi_j$ be the posterior computed with $\vkappa_i\equiv0$. If all records are abstentions, then $0\le\logit\tilde\pi_j-\logit\pi_j\le\sum_i\vkappa_i^{\top}\vV_{ij}$, and the left inequality is strict as soon as some $\vkappa_i^{\top}\vV_{ij}>0$.
\end{enumerate}
\end{theoremA}

Theorem~\ref{thm:display}(i) shows that \textbf{the exponential rate still holds when the likelihood is written with the records that each stance actually saw}, with the attribution exponent replaced by its worst case over displays, $D_n^{-*}$. A display erases the information of an agent only if it pushes the abstention probability of that agent on answerable tasks to its level on unanswerable tasks. Part (ii) concerns tasks on which every agent abstains and display effects are nonnegative. Ignoring these effects then takes abstentions caused by earlier records as evidence that the task is unanswerable, so the posterior is too high, by at most $\sum_i\vkappa_i^{\top}\vV_{ij}$ on the logit scale.

\begin{theoremA}\label{thm:calib}
Suppose that Assumption~\ref{as:bound} and Assumption~\ref{as:calib} hold.
\begin{enumerate}[label=(\roman*),leftmargin=*,itemsep=1pt,topsep=2pt]
\item $\vTheta^{+}$ is uniquely determined by the distribution of profiling data in which every agent states one stance on each task.
\item For $\pibar\in(0,1)$, let $\calR_{\pibar}(\phi)=(1-\pibar)\rho R_U(\phi)+\pibar(1-\rho)R_A(\phi)$, let $\phi^{*}$ be the rule that uses the true parameters and abstains when $\pi_j\ge\pibar$, and let $\hat\phi$ be the same rule with the maximum likelihood estimates from $|\calC|$ independent profiling tasks plugged in. Then $\phi^{*}$ minimizes $\calR_{\pibar}$, and $\calR_{\pibar}(\hat\phi)-\calR_{\pibar}(\phi^{*})=O_P(n\sqrt{d/|\calC|})$ as $|\calC|\to\infty$.
\end{enumerate}
\end{theoremA}

Theorem~\ref{thm:calib}(i) shows that \textbf{the design of the profiling tasks identifies every profile}. Differences in ability are determined by answer correctness alone, whatever the difficulty distribution. The level of ability and the variance of difficulty are determined through two agents of different ability. Without correctness observations, ability and caution enter only through their difference and cannot be separated. The difficulty slope is determined by the association between abstention and answer correctness, and susceptibility is determined by the randomly assigned displays. Part (ii) shows that the extra risk of using estimated profiles instead of the true ones decreases at the rate $|\calC|^{-1/2}$.

\begin{corollaryA}\label{cor:voi}
Suppose that $\check\pi_j$ and $\check p_{kj}$ are updated exactly by Bayes' rule, and let $G_{kj}$, $\Gamma_j$ and $B_j(h)$ be as in Section~\ref{sec:stage2} and Eq.~\eqref{eq:invite}. Then $B_j(h)\ge0$. If the query $h$ does not change the candidate set $\calK_j$, then $B_j(h)=0$ if and only if one closing action is optimal for every value of $o_h$ with positive probability.
\end{corollaryA}

Corollary~\ref{cor:voi} shows that the asking cost $\lambda$ affects decisions only through queries with $0<B_j(h)\le\lambda$. \textbf{On a task whose closing action no result can change, the expected gain is exactly zero}, so no positive $\lambda$ triggers a query on it.

\begin{remarkA}\label{rem:who}
In the attribution exponent, each agent $i$ contributes $D_{ij}(\beta)$, which depends on the gap between $1-\varepsilon_i$ and $\mu_{ij}(\beta)$, not on its probability $p_{ij}$ of answering correctly. An agent that rarely abstains on either kind of task contributes almost nothing to attribution, even if it is the most accurate, because its abstentions are equally rare on both kinds of task.
\end{remarkA}

\subsection{Proofs}
\label{app:proof-list}

Let $\BC(P,Q)=\sum_o\sqrt{P(o)Q(o)}$ be the Bhattacharyya coefficient of two distributions $P$ and $Q$. A stance falls into one of three categories: an answer, an abstention with $S_{ij}=1$, and an abstention with $S_{ij}=0$. Let $L_{i,1}(o)$ and $L_{i,\beta}(o\mid\vv)$ be the probabilities that agent $i$ states stance $o$ under $Z_j=1$ and under $(Z_j=0,\beta_j=\beta)$ with display $\vv$. In the order of the three categories, Eqs.~\eqref{eq:model} and~\eqref{eq:report} give:
\begin{equation}
    \begin{aligned}
    L_{i,1}&=\big(\varepsilon_i,\ (1-\varepsilon_i)(1-\eta_1),\ (1-\varepsilon_i)\eta_1\big),\\
    L_{i,\beta}(\cdot\mid\vv)&=\big(1-\mu_{ij}(\beta;\vv),\ \mu_{ij}(\beta;\vv)\eta_0,\ \mu_{ij}(\beta;\vv)(1-\eta_0)\big).
    \end{aligned}
    \label{eq:factors}
\end{equation}
Hence $L_1=\prod_iL_{i,1}$, $L_0(\cdot\mid\beta)=\prod_iL_{i,\beta}(\cdot\mid\vV_{ij})$, and by Eq.~\eqref{eq:D}:
\[
    \sum_o\sqrt{L_{i,1}(o)L_{i,\beta}(o\mid\vv)}=\sqrt{\varepsilon_i(1-\mu_{ij}(\beta;\vv))}+b_\eta\sqrt{(1-\varepsilon_i)\mu_{ij}(\beta;\vv)}=e^{-D_{ij}(\beta;\vv)}.
\]

\begin{lemmaA}\label{lem:bc}
For distributions $P,Q$ on the same finite set and $\rho\in(0,1)$,
\[
    \frac{\min\{\rho,1-\rho\}}{2}\,\BC(P,Q)^2\ \le\ \sum_o\min\{\rho P(o),(1-\rho)Q(o)\}\ \le\ \sqrt{\rho(1-\rho)}\,\BC(P,Q),
\]
and the middle quantity equals $\inf_\phi\{\rho\,\E_P(1-\phi)+(1-\rho)\,\E_Q\phi\}$.
\end{lemmaA}
\begin{proof}
For every $\phi$, $\rho P(o)(1-\phi(o))+(1-\rho)Q(o)\phi(o)\ge\min\{\rho P(o),(1-\rho)Q(o)\}$, with equality at $\phi=\mathbf{1}\{\rho P\ge(1-\rho)Q\}$. The upper bound follows from $\min\{x,y\}\le\sqrt{xy}$. For the lower bound, $\sum_o\max\{P(o),Q(o)\}=2-\sum_o\min\{P(o),Q(o)\}$ and the Cauchy--Schwarz inequality give:
\begin{equation}
    \begin{aligned}
    \BC(P,Q)^2&=\Big(\sum_o\sqrt{\min\{P(o),Q(o)\}\max\{P(o),Q(o)\}}\Big)^2\\
    &\le\sum_o\min\{P(o),Q(o)\}\Big(2-\sum_o\min\{P(o),Q(o)\}\Big)\le2\sum_o\min\{P(o),Q(o)\},
    \end{aligned}
    \label{eq:bcmin}
\end{equation}
and therefore:
\[
    \sum_o\min\{\rho P(o),(1-\rho)Q(o)\}\ge\min\{\rho,1-\rho\}\sum_o\min\{P(o),Q(o)\}\ge\frac{\min\{\rho,1-\rho\}}{2}\,\BC(P,Q)^2. \qedhere
\]
\end{proof}

\begin{lemmaA}\label{lem:mixlow}
For every Borel set $\mathcal{I}\subset\R$,
\[
    \sum_{o}\min\{\rho L_1(o),(1-\rho)L_0(o)\}\ \ge\ \min\{\rho,1-\rho\}\int_{\mathcal{I}}\sum_o\min\{L_1(o),L_0(o\mid\beta)\}\,dF(\beta).
\]
\end{lemmaA}
\begin{proof}
For every $o$, $F(\mathcal{I})\le1$ gives:
\begin{align*}
    \min\{\rho L_1(o),(1-\rho)L_0(o)\}&\ge\min\{\rho,1-\rho\}\,\min\Big\{\int_{\mathcal{I}}L_1(o)\,dF(\beta),\ \int_{\mathcal{I}}L_0(o\mid\beta)\,dF(\beta)\Big\}\\
    &\ge\min\{\rho,1-\rho\}\int_{\mathcal{I}}\min\{L_1(o),L_0(o\mid\beta)\}\,dF(\beta).
\end{align*}
Summing over $o$ gives the claim.
\end{proof}

\begin{lemmaA}\label{lem:mixup}
Suppose that Assumption~\ref{as:bound} holds, $b_\eta>0$, and displays are allowed. Then $\BC(L_1,L_0)\le e\sqrt{3\max_i|\mathcal{V}_i|}\,(b_\eta\sqrt{\ueps})^{-1}\,n^{3/2}\,e^{-nD_n^{-*}}$, with $D_n^{-*}$ as in Theorem~\ref{thm:display}.
\end{lemmaA}
\begin{proof}
Since $\varepsilon_i,1-\varepsilon_i\ge\ueps$, $b_\eta\le1$ and $\sqrt{1-\mu}+\sqrt{\mu}\ge1$ for $\mu\in[0,1]$, we have:
\begin{equation}
    e^{-D_{ij}(\beta;\vv)}\ge b_\eta\sqrt{\ueps}\,\Big(\sqrt{1-\mu_{ij}(\beta;\vv)}+\sqrt{\mu_{ij}(\beta;\vv)}\Big)\ge b_\eta\sqrt{\ueps}.
    \label{eq:floor}
\end{equation}
Take an interval $\mathcal{I}=(\beta^{-},\beta^{+}]$, let $\mu_{ij}(\pm\infty;\vv)$ be the monotone limits, and let $L_0^{\mathcal{I}}=F(\mathcal{I})^{-1}\int_{\mathcal{I}}L_0(\cdot\mid\beta)\,dF(\beta)$. For stances $o=(o_1,\dots,o_n)$ in the order in which the agents state them, $L_0^{\mathcal{I}}(o)\le\prod_i\sup_{\beta\in\mathcal{I}}L_{i,\beta}(o_i\mid\vV_{ij})$. Since $\mu_{ij}(\cdot;\vv)$ is increasing, Eq.~\eqref{eq:factors} gives for every $\vv$:
\begin{equation}
    \sum_{o_i}\sqrt{L_{i,1}(o_i)\sup_{\beta\in\mathcal{I}}L_{i,\beta}(o_i\mid\vv)}=\sqrt{\varepsilon_i(1-\mu_{ij}(\beta^{-};\vv))}+b_\eta\sqrt{(1-\varepsilon_i)\mu_{ij}(\beta^{+};\vv)}.
    \label{eq:step}
\end{equation}
The display $\vV_{ij}$ depends only on $o_1,\dots,o_{i-1}$, so summing over $o_n,o_{n-1},\dots,o_1$ in turn with Eq.~\eqref{eq:step} gives:
\begin{equation}
    \begin{aligned}
    \BC(L_1,L_0^{\mathcal{I}})&\le\sum_{o_1}\sqrt{L_{1,1}(o_1)\sup_{\beta\in\mathcal{I}}L_{1,\beta}(o_1\mid\vV_{1j})}\ \cdots\ \sum_{o_n}\sqrt{L_{n,1}(o_n)\sup_{\beta\in\mathcal{I}}L_{n,\beta}(o_n\mid\vV_{nj})}\\
    &\le\prod_{i=1}^{n}\max_{\vv\in\mathcal{V}_i}\Big\{\sqrt{\varepsilon_i(1-\mu_{ij}(\beta^{-};\vv))}+b_\eta\sqrt{(1-\varepsilon_i)\mu_{ij}(\beta^{+};\vv)}\Big\}.
    \end{aligned}
    \label{eq:env}
\end{equation}
For every $\beta\in\mathcal{I}$, $\sqrt{x+y}\le\sqrt x+\sqrt y$ and $\sqrt{\varepsilon_i}+b_\eta\sqrt{1-\varepsilon_i}\le\sqrt2$ give:
\begin{equation}
    \begin{aligned}
    &\sqrt{\varepsilon_i(1-\mu_{ij}(\beta^{-};\vv))}+b_\eta\sqrt{(1-\varepsilon_i)\mu_{ij}(\beta^{+};\vv)}\\
    &\qquad\le e^{-D_{ij}(\beta;\vv)}+\big(\sqrt{\varepsilon_i}+b_\eta\sqrt{1-\varepsilon_i}\big)\sqrt{\mu_{ij}(\beta^{+};\vv)-\mu_{ij}(\beta^{-};\vv)}\\
    &\qquad\le e^{-D_{ij}(\beta;\vv)}+\sqrt{2[\mu_{ij}(\beta^{+};\vv)-\mu_{ij}(\beta^{-};\vv)]}.
    \end{aligned}
    \label{eq:factor}
\end{equation}

Each $\mu_{ij}(\cdot;\vv)$ is continuous and increasing with range in $[0,1]$, so $\lceil2n^2/(b_\eta^2\ueps)\rceil-1$ cut points divide $\R$ into intervals on which it increases by at most $b_\eta^2\ueps/(2n^2)$. The cut points of all pairs $(i,\vv)$ together divide $\R$ into intervals $\mathcal{I}_1,\dots,\mathcal{I}_N$ with:
\[
    N\le n\max_i|\mathcal{V}_i|\,\Big\lceil\frac{2n^2}{b_\eta^2\ueps}\Big\rceil\le\frac{3\max_i|\mathcal{V}_i|\,n^3}{b_\eta^2\ueps}.
\]
On each $\mathcal{I}_l=(\beta^{-},\beta^{+}]$ and for every $\beta\in\mathcal{I}_l$, Eq.~\eqref{eq:floor} gives:
\[
    e^{-D_{ij}(\beta;\vv)}+\sqrt{2[\mu_{ij}(\beta^{+};\vv)-\mu_{ij}(\beta^{-};\vv)]}\le e^{-D_{ij}(\beta;\vv)}+\frac{b_\eta\sqrt{\ueps}}{n}\le\Big(1+\frac1n\Big)e^{-D_{ij}(\beta;\vv)}\le e^{1/n-D_{ij}(\beta;\vv)}.
\]
By Eqs.~\eqref{eq:env} and~\eqref{eq:factor}, multiplying over the $n$ agents gives:
\[
    \BC(L_1,L_0^{\mathcal{I}_l})\le\exp\Big(1-\sum_{i=1}^{n}\min_{\vv\in\mathcal{V}_i}D_{ij}(\beta;\vv)\Big)\le e^{1-nD_n^{-*}}.
\]
Since $L_0=\sum_lF(\mathcal{I}_l)L_0^{\mathcal{I}_l}$, the inequality $\sqrt{\sum_lx_l}\le\sum_l\sqrt{x_l}$ and the Cauchy--Schwarz inequality give:
\[
    \BC(L_1,L_0)\le\sum_{l=1}^{N}\sqrt{F(\mathcal{I}_l)}\,\BC(L_1,L_0^{\mathcal{I}_l})\le\sqrt N\,e^{1-nD_n^{-*}}\le\frac{e\sqrt{3\max_i|\mathcal{V}_i|}}{b_\eta\sqrt{\ueps}}\,n^{3/2}\,e^{-nD_n^{-*}}. \qedhere
\]
\end{proof}

\begin{lemmaA}\label{lem:local}
Let $U_1,\dots,U_n$ be independent with values in $\{0,1\}$, $T=\sum_iU_i$ and $\Omega^2=\mathrm{Var}(T)\ge36$. Then $P(T=s)\ge1/(8\Omega)$ for every integer $s$ with $|s-\E T|\le\Omega$.
\end{lemmaA}
\begin{proof}
Let $\Omega_i^2=\mathrm{Var}(U_i)\le1/4$, let $\chi_i(t)=\E e^{\mathrm{i}t(U_i-\E U_i)}$, and let $\chi(t)=\prod_i\chi_i(t)$ be the characteristic function of $T-\E T$. The inversion formula and the Fourier representation of the normal density give:
\begin{equation}
    \Big|P(T=s)-\frac{e^{-(s-\E T)^2/(2\Omega^2)}}{\Omega\sqrt{2\pi}}\Big|\le\frac{1}{2\pi}\Big[\int_{|t|\le1}|\chi(t)-e^{-\Omega^2t^2/2}|\,dt+\int_{1<|t|\le\pi}|\chi(t)|\,dt+\int_{|t|>1}e^{-\Omega^2t^2/2}\,dt\Big].
    \label{eq:inv}
\end{equation}
For $|t|\le1$, since $|U_i-\E U_i|\le1$, we have:
\[
    |\chi_i(t)-1|\le\frac{\Omega_i^2t^2}{2}\le\frac18,\qquad\Big|\chi_i(t)-1+\frac{\Omega_i^2t^2}{2}\Big|\le\frac{\Omega_i^2|t|^3}{6}.
\]
Since $|\log(1+z)-z|\le|z|^2$ for $|z|\le1/2$, it follows that:
\[
    \Big|\log\chi_i(t)+\frac{\Omega_i^2t^2}{2}\Big|\le\frac{\Omega_i^2|t|^3}{6}+\frac{\Omega_i^4t^4}{4}\le\frac{\Omega_i^2|t|^3}{4},\qquad\Big|\sum_i\log\chi_i(t)+\frac{\Omega^2t^2}{2}\Big|\le\frac{\Omega^2|t|^3}{4}\le\frac{\Omega^2t^2}{4}.
\]
Since $|e^z-1|\le|z|e^{|z|}$, the first integral satisfies:
\[
    \int_{|t|\le1}|\chi(t)-e^{-\Omega^2t^2/2}|\,dt\le\int_{|t|\le1}\frac{\Omega^2|t|^3}{4}\,e^{-\Omega^2t^2/4}\,dt\le\frac{4}{\Omega^2}.
\]
For $|t|\le\pi$, we have $|\chi_i(t)|^2=1-2\Omega_i^2(1-\cos t)$ and $1-\cos t\ge2t^2/\pi^2$, so $|\chi(t)|\le e^{-\Omega^2(1-\cos t)}\le e^{-2\Omega^2t^2/\pi^2}$, and the other two integrals satisfy:
\[
    \int_{1<|t|\le\pi}|\chi(t)|\,dt\le2\pi e^{-2\Omega^2/\pi^2},\qquad\int_{|t|>1}e^{-\Omega^2t^2/2}\,dt\le\frac{2}{\Omega^2}\,e^{-\Omega^2/2}.
\]
Therefore $\Omega$ times the right side of Eq.~\eqref{eq:inv} is at most:
\[
    \frac{1}{2\pi}\Big[\frac4\Omega+2\pi\Omega e^{-2\Omega^2/\pi^2}+\frac2\Omega\,e^{-\Omega^2/2}\Big]<0.111,
\]
since the left side decreases in $\Omega$ for $\Omega\ge6$ and is below $0.111$ at $\Omega=6$. For $|s-\E T|\le\Omega$, it follows that:
\[
    P(T=s)\ge\frac{e^{-1/2}}{\Omega\sqrt{2\pi}}-\frac{0.111}{\Omega}\ge\frac{0.241-0.111}{\Omega}\ge\frac{1}{8\Omega}. \qedhere
\]
\end{proof}

\begin{lemmaA}\label{lem:disp}
Let $\Upsilon$ be a standard logistic variable, $\Xi\sim N(0,1)$ independent of $\Upsilon$, and $\Psi_\nu$ the distribution function of $\Upsilon+\nu\Xi$. If $0<\nu<\nu'$, then for every $c\in\R$ the equation $\Psi_\nu(x)=\Psi_{\nu'}(x+c)$ has at most one solution.
\end{lemmaA}
\begin{proof}
Let $\psi_\nu$ be the density of $\Psi_\nu$, and let $W\sim N(0,\nu'^2-\nu^2)$ be independent of $\Upsilon+\nu\Xi$, so that $\Upsilon+\nu\Xi+W$ has distribution function $\Psi_{\nu'}$. The logistic and normal densities are log-concave, and convolutions of log-concave densities are log-concave, so $\psi_\nu$ is log-concave, and in the following equation the right side is nonincreasing in $u$:
\[
    \frac{d}{du}\,\psi_\nu\big(\Psi_\nu^{-1}(u)\big)=\frac{\psi'_\nu(\Psi_\nu^{-1}(u))}{\psi_\nu(\Psi_\nu^{-1}(u))}=(\log\psi_\nu)'\big(\Psi_\nu^{-1}(u)\big).
\]
Hence $\psi_\nu(\Psi_\nu^{-1}(u))$ is concave in $u$, and Jensen's inequality gives:
\[
    \psi_{\nu'}(z)=\E\,\psi_\nu(z-W)=\E\,\psi_\nu\big(\Psi_\nu^{-1}(\Psi_\nu(z-W))\big)\le\psi_\nu\big(\Psi_\nu^{-1}(\E\,\Psi_\nu(z-W))\big)=\psi_\nu\big(\Psi_\nu^{-1}(\Psi_{\nu'}(z))\big).
\]
At $z=\Psi_{\nu'}^{-1}(u)$, this is $\psi_{\nu'}(\Psi_{\nu'}^{-1}(u))\le\psi_\nu(\Psi_\nu^{-1}(u))$, so we have:
\[
    \frac{d}{du}\big[\Psi_{\nu'}^{-1}(u)-\Psi_\nu^{-1}(u)\big]=\frac{1}{\psi_{\nu'}(\Psi_{\nu'}^{-1}(u))}-\frac{1}{\psi_\nu(\Psi_\nu^{-1}(u))}\ge0,
\]
so $\Psi_{\nu'}^{-1}-\Psi_\nu^{-1}$ is nondecreasing. Suppose that $x_1<x_2$ both solve the equation. Then $\Psi_{\nu'}^{-1}-\Psi_\nu^{-1}$ equals $c$ at both $\Psi_\nu(x_1)$ and $\Psi_\nu(x_2)$, and therefore on the whole interval between them, that is, $\Psi_{\nu'}(x+c)=\Psi_\nu(x)$ for $x\in[x_1,x_2]$. Both $\Psi_\nu$ and $\Psi_{\nu'}$ are convolutions of a bounded function with a normal density and are therefore real analytic, so the identity holds for all $x$. Then $\Upsilon+\nu'\Xi-c$ and $\Upsilon+\nu\Xi$ have the same distribution and hence the same variance, which contradicts $\nu\ne\nu'$.
\end{proof}

\begin{proof}[Proof of Property~\ref{prop:id}]
(i) Since $\varepsilon_i=\varepsilon_1$ and $\mu_{ij}(\beta)=\mu_{1j}(\beta)$ for all $i$, the likelihood ratio depends on $a$ only through $s(a)$:
\[
    \frac{L_1(a)}{L_0(a)}=\frac{(1-\varepsilon_1)^{s(a)}\varepsilon_1^{n-s(a)}}{\int\mu_{1j}(\beta)^{s(a)}(1-\mu_{1j}(\beta))^{n-s(a)}\,dF(\beta)}.
\]
By the Neyman--Pearson lemma, $R^{*}(t)$ is attained by a rule that abstains when $L_1(\vA_{\cdot j})/L_0(\vA_{\cdot j})$ exceeds a threshold and abstains with a fixed probability when the two are equal. This rule depends only on $s(\vA_{\cdot j})$, so $R_S^{*}=R^{*}$. Finally, $\mu_{1j}(\beta^{*})=\sigma(\logit(1-\varepsilon_1))=1-\varepsilon_1$ gives $L_0(\cdot\mid\beta^{*})=L_1$.

(ii) Without loss of generality let $\theta_i-\tau_i<\theta_k-\tau_k$, so that $\mu_{ij}(\beta)>\mu_{kj}(\beta)$ for all $\beta$. Take $a$ and $a'$ that differ only in components $i$ and $k$, with $a_i=1,a_k=0$ and $a'_i=0,a'_k=1$. Then $s(a)=s(a')$ and $L_1(a)=L_1(a')$, but for every $\beta$:
\[
    \frac{L_0(a\mid\beta)}{L_0(a'\mid\beta)}=\frac{\mu_{ij}(\beta)(1-\mu_{kj}(\beta))}{\mu_{kj}(\beta)(1-\mu_{ij}(\beta))}>1,
\]
so integrating over $F$ gives $L_0(a)>L_0(a')$. Counting abstentions treats $a$ and $a'$ alike, although $a'$ is stronger evidence that the task is unanswerable. Let $\phi$ be the counting rule that compares the likelihood ratio of $s(\vA_{\cdot j})$ with its value at $s(a)$:
\[
    \phi(\vA_{\cdot j})=\frac12+\frac12\,\mathrm{sgn}\bigg(\frac{P(s(\vA_{\cdot j})\mid Z_j=1)}{P(s(\vA_{\cdot j})\mid Z_j=0)}-\frac{P(s(a)\mid Z_j=1)}{P(s(a)\mid Z_j=0)}\bigg).
\]
By the Neyman--Pearson lemma, $\phi$ is optimal among the rules that depend only on $s(\vA_{\cdot j})$, so $R_U(\phi)=R_S^{*}(t)$ with $t=R_A(\phi)$, and $\phi(a)=\phi(a')=1/2$ gives $t\in(0,1)$. For small enough $u>0$, the following $\phi'$ is also a rule:
\[
    \phi'(\vA_{\cdot j})=\phi(\vA_{\cdot j})+2uL_0(a)\,\mathbf{1}\{\vA_{\cdot j}=a'\}-u[L_0(a)+L_0(a')]\,\mathbf{1}\{\vA_{\cdot j}=a\}.
\]
Since $L_1(a)=L_1(a')$, its two error rates satisfy:
\begin{align*}
    R_A(\phi')-R_A(\phi)&=2uL_0(a)L_0(a')-u[L_0(a)+L_0(a')]L_0(a)=-uL_0(a)[L_0(a)-L_0(a')]<0,\\
    R_U(\phi')-R_U(\phi)&=-2uL_0(a)L_1(a')+u[L_0(a)+L_0(a')]L_1(a)=-uL_1(a)[L_0(a)-L_0(a')]<0,
\end{align*}
and hence $R^{*}(t)\le R_U(\phi')<R_U(\phi)=R_S^{*}(t)$.
\end{proof}

\begin{proof}[Proof of Theorem~\ref{thm:rate}]
Under independent stances, $L_1$ and $L_0(\cdot\mid\beta)$ are product distributions, so $\BC(L_1,L_0(\cdot\mid\beta))=\prod_ie^{-D_{ij}(\beta)}=e^{-nD_n(\beta)}$. Lemma~\ref{lem:mixlow} with $\mathcal{I}=\R$ and Lemma~\ref{lem:bc} with $\rho=1/2$ give the lower bound:
\[
    \calR_n^{*}\ge\min\{\rho,1-\rho\}\int\sum_o\min\{L_1(o),L_0(o\mid\beta)\}\,dF(\beta)\ge\frac{\min\{\rho,1-\rho\}}{2}\int e^{-2nD_n(\beta)}\,dF(\beta).
\]
Lemma~\ref{lem:bc} and Lemma~\ref{lem:mixup} with $|\mathcal{V}_i|=1$ for all $i$, in which case $D_n^{-*}=D_n^{*}$, give the upper bound:
\[
    \calR_n^{*}\le\sqrt{\rho(1-\rho)}\,\BC(L_1,L_0)\le\frac12\cdot\frac{e\sqrt3}{b_\eta\sqrt{\ueps}}\,n^{3/2}\,e^{-nD_n^{*}}. \qedhere
\]
\end{proof}

\begin{proof}[Proof of Corollary~\ref{cor:rate}]
(i) As a function of $n$, $n^{3/2}e^{-nD/2}$ attains its maximum $(3/(eD))^{3/2}$ at $n=3/D$, so the upper bound in Eq.~\eqref{eq:rate} gives:
\[
    \calR_n^{*}\le\frac{e\sqrt3}{2b_\eta\sqrt{\ueps}}\,n^{3/2}e^{-nD}\le\frac{e\sqrt3}{2b_\eta\sqrt{\ueps}}\Big(\frac{3}{eD}\Big)^{3/2}e^{-nD/2}=\frac{9}{2b_\eta\sqrt{e\ueps}\,D^{3/2}}\,e^{-nD/2},
\]
which is at most $\bar\calR$ when $n\ge\frac2D\log\frac{9}{2b_\eta\sqrt{e\ueps}\,\bar\calR D^{3/2}}$. It remains to justify the choice of $D$. For the Bernoulli distributions with means $1-\varepsilon_i$ and $\mu_{ij}(\beta)$, the sum of minima in Eq.~\eqref{eq:bcmin} is $1-|1-\varepsilon_i-\mu_{ij}(\beta)|$, so we have:
\[
    \sqrt{\varepsilon_i(1-\mu_{ij}(\beta))}+\sqrt{(1-\varepsilon_i)\mu_{ij}(\beta)}\le\sqrt{1-(1-\varepsilon_i-\mu_{ij}(\beta))^2}\le1-\tfrac12(1-\varepsilon_i-\mu_{ij}(\beta))^2.
\]
Then $-\log z\ge1-z$ gives:
\[
    D_{ij}(\beta)\ge\tfrac12(1-\varepsilon_i-\mu_{ij}(\beta))^2+(1-b_\eta)\sqrt{(1-\varepsilon_i)\mu_{ij}(\beta)}.
\]
Keeping the first term when $\mu_{ij}(\beta)\le(1-\varepsilon_i)/2$ and the second term otherwise, and using $1-\varepsilon_i\ge\ueps$, we have:
\[
    D_{ij}(\beta)\ge\min\Big\{\frac{(1-\varepsilon_i)^2}{8},\ \frac{(1-b_\eta)(1-\varepsilon_i)}{\sqrt2}\Big\}\ge\min\Big\{\frac{\ueps^2}{8},\ \frac{(1-b_\eta)\ueps}{\sqrt2}\Big\}.
\]

(ii) For distributions $P$ and $Q$, Jensen's inequality and $\log z\le z-1$ give:
\[
    -\log\BC(P,Q)=-\log\sum_oP(o)\sqrt{\frac{Q(o)}{P(o)}}\le\frac12\sum_oP(o)\log\frac{P(o)}{Q(o)}\le\frac12\sum_oP(o)\Big(\frac{P(o)}{Q(o)}-1\Big)=\frac12\sum_o\frac{(P(o)-Q(o))^2}{Q(o)}.
\]
Since $b_\eta=1$, $e^{-D_{ij}(\beta)}$ is the Bhattacharyya coefficient of the Bernoulli distributions with means $\mu_{ij}(\beta)$ and $1-\varepsilon_i=\mu_{ij}(\beta^{*})$. Together with the Lipschitz constant $1/4$ of $\sigma$, this gives:
\[
    D_{ij}(\beta)\le\frac{(\mu_{ij}(\beta)-\mu_{ij}(\beta^{*}))^2}{2\varepsilon_i(1-\varepsilon_i)}\le\frac{\alpha^2(\beta-\beta^{*})^2}{32\,\ueps(1-\ueps)}.
\]
When $|\beta-\beta^{*}|\le4\sqrt{\ueps(1-\ueps)}/(\alpha\sqrt n)\le1$, we have $2nD_n(\beta)\le1$, so the lower bound in Eq.~\eqref{eq:rate} gives:
\[
    \calR_n^{*}\ge\frac{\min\{\rho,1-\rho\}}{2}\cdot e^{-1}\cdot\frac{8\sqrt{\ueps(1-\ueps)}}{\alpha\sqrt n}\,f_{*}=\frac4e\min\{\rho,1-\rho\}\,f_{*}\,\sqrt{\ueps(1-\ueps)}\,\alpha^{-1}n^{-1/2}. \qedhere
\]
\end{proof}

\begin{proof}[Proof of Theorem~\ref{thm:count}]
At some difficulty, answerable and unanswerable tasks have the same expected number of abstentions. The proof shows that near this difficulty the two distributions of $s(\vA_{\cdot j})$ overlap by a constant amount, and that answerable tasks fall this close to it with probability of order $n^{-1/2}$.

Let $P_1$ and $P_\beta$ be the distributions of $s(\vA_{\cdot j})$ under $Z_j=1$ and under $(Z_j=0,\beta_j=\beta)$, with means $\sum_i(1-\varepsilon_i)$ and $\sum_i\mu_{ij}(\beta)$ and variances $\sum_i\varepsilon_i(1-\varepsilon_i)$ and $\sum_i\mu_{ij}(\beta)(1-\mu_{ij}(\beta))$. Since $\sum_i\mu_{ij}(\beta)$ is continuous and strictly increasing in $\beta$ with range $(0,n)$, there is a unique $\beta^{\circ}$ with $\sum_i\mu_{ij}(\beta^{\circ})=\sum_i(1-\varepsilon_i)$.

We first bound $\beta^{\circ}$ and the two variances. Since $\varepsilon_i\in[\ueps,1-\ueps]$, we have:
\[
    \min_i\mu_{ij}(\beta^{\circ})\le\frac1n\sum_{i=1}^{n}(1-\varepsilon_i)\le1-\ueps,\qquad\max_i\mu_{ij}(\beta^{\circ})\ge\frac1n\sum_{i=1}^{n}(1-\varepsilon_i)\ge\ueps.
\]
Taking the logit and using $|\theta_i-\tau_i|\le M$ gives:
\[
    |\alpha\beta^{\circ}|\le\logit(1-\ueps)+M,\qquad|\alpha\beta-\theta_i+\tau_i|\le\logit(1-\ueps)+2M+\bar\alpha\quad\text{for all }i\text{ and }|\beta-\beta^{\circ}|\le1.
\]
Let $\delta>0$ be the minimum of $\sigma(x)(1-\sigma(x))$ over $|x|\le\logit(1-\ueps)+2M+\bar\alpha$. Then for $|\beta-\beta^{\circ}|\le1$:
\[
    \delta n\le\sum_i\varepsilon_i(1-\varepsilon_i)\le\frac n4,\qquad\delta n\le\sum_i\mu_{ij}(\beta)(1-\mu_{ij}(\beta))\le\frac n4.
\]

We next show that $P_1$ and $P_\beta$ overlap when $\beta$ is close to $\beta^{\circ}$. Take $n\ge n_0:=\max\{36/\delta,4\delta/\underline\alpha^2\}$, so that $\delta n\ge36$ and the interval $\mathcal{I}_n=[\beta^{\circ}-2\sqrt{\delta}/(\alpha\sqrt n),\ \beta^{\circ}+2\sqrt{\delta}/(\alpha\sqrt n)]$ lies within distance 1 of $\beta^{\circ}$. For $\beta\in\mathcal{I}_n$, the Lipschitz constant $1/4$ of $\sigma$ bounds the difference of the two means by:
\[
    \Big|\sum_i\mu_{ij}(\beta)-\sum_i(1-\varepsilon_i)\Big|\le\sum_i|\mu_{ij}(\beta)-\mu_{ij}(\beta^{\circ})|\le n\cdot\frac\alpha4\cdot\frac{2\sqrt{\delta}}{\alpha\sqrt n}=\frac12\sqrt{\delta n}.
\]
At least $\sqrt{\delta n}-1\ge\frac12\sqrt{\delta n}$ integers $s$ satisfy $|s-\sum_i(1-\varepsilon_i)|\le\frac12\sqrt{\delta n}$, and for each of them:
\[
    \Big|s-\sum_i(1-\varepsilon_i)\Big|\le\Big(\sum_i\varepsilon_i(1-\varepsilon_i)\Big)^{1/2},\qquad\Big|s-\sum_i\mu_{ij}(\beta)\Big|\le\sqrt{\delta n}\le\Big(\sum_i\mu_{ij}(\beta)(1-\mu_{ij}(\beta))\Big)^{1/2}.
\]
Since both variances lie in $[36,n/4]$, Lemma~\ref{lem:local} gives $\min\{P_1(s),P_\beta(s)\}\ge1/(8\cdot\frac12\sqrt n)=1/(4\sqrt n)$ at these $s$, so we have:
\[
    \sum_s\min\{P_1(s),P_\beta(s)\}\ge\frac{\sqrt{\delta n}}{2}\cdot\frac{1}{4\sqrt n}=\frac{\sqrt{\delta}}{8},\qquad \beta\in\mathcal{I}_n .
\]

It remains to integrate over $\mathcal{I}_n$. Since $|\beta|\le(\logit(1-\ueps)+M)/\underline\alpha+1$ on $\mathcal{I}_n$, the density of $F$ on $\mathcal{I}_n$ is at least:
\[
    f_{\circ}:=\frac{1}{\bar\nu\sqrt{2\pi}}\exp\Big\{-\frac{1}{2\underline\nu^2}\Big(\frac{\logit(1-\ueps)+M}{\underline\alpha}+1\Big)^2\Big\},
\]
so $F(\mathcal{I}_n)\ge4f_{\circ}\sqrt{\delta}/(\alpha\sqrt n)$. The risk of a counting rule is at least the minimal risk with $s(\vA_{\cdot j})$ as the observation. Applying Lemma~\ref{lem:bc} and Lemma~\ref{lem:mixlow} to $P_1$ and $\int P_\beta\,dF(\beta)$ gives:
\begin{align*}
    \calR(\phi)&\ge\min\{\rho,1-\rho\}\int_{\mathcal{I}_n}\sum_s\min\{P_1(s),P_\beta(s)\}\,dF(\beta)\\
    &\ge\min\{\rho,1-\rho\}\,\frac{\sqrt{\delta}}{8}\cdot\frac{4f_{\circ}\sqrt{\delta}}{\alpha\sqrt n}\ge\frac{f_{\circ}\delta}{2\bar\alpha}\,\min\{\rho,1-\rho\}\,n^{-1/2},
\end{align*}
which is Eq.~\eqref{eq:count} with $c_S=f_{\circ}\delta/(2\bar\alpha)$.
\end{proof}

\begin{proof}[Proof of Corollary~\ref{cor:sep}]
Eq.~\eqref{eq:count} and the upper bound in Eq.~\eqref{eq:rate} give:
\[
    \frac{\calR_{n,S}^{*}}{\calR_n^{*}}\ge c_S\min\{\rho,1-\rho\}\,n^{-1/2}\cdot\frac{2b_\eta\sqrt{\ueps}}{e\sqrt3}\,n^{-3/2}e^{nD}=\frac{2c_Sb_\eta\sqrt{\ueps}\,\min\{\rho,1-\rho\}}{e\sqrt3}\,n^{-2}e^{nD}.
\]
It remains to show that for $b_\eta=1$, no rule that sees how many agents state each kind of stance, but not who states it, has a lower risk than the best counting rule. In this case $1-\eta_1=\eta_0$, so an abstention has $S_{ij}=1$ with probability $\eta_0$ in both classes, independently across agents. For $s=\sum_iA_{ij}$ and $u=\sum_iA_{ij}S_{ij}$, it follows that:
\[
    P(s,u\mid Z_j=z)=P(s\mid Z_j=z)\binom{s}{u}\eta_0^{u}(1-\eta_0)^{s-u},\quad z\in\{0,1\},\qquad\frac{P(s,u\mid Z_j=1)}{P(s,u\mid Z_j=0)}=\frac{P(s\mid Z_j=1)}{P(s\mid Z_j=0)}.
\]
By Lemma~\ref{lem:bc}, the minimal risk given $(s,u)$ is attained by comparing this ratio with $(1-\rho)/\rho$, which is a counting rule.
\end{proof}

\begin{proof}[Proof of Property~\ref{prop:trust}]
A credulous rule abstains on $\{A_{i_1j}=1,S_{i_1j}=1\}$ and delivers on $\{A_{i_1j}=0\}$, so we have:
\[
    R_A\ge P(A_{i_1j}=1,S_{i_1j}=1\mid Z_j=0)=\eta_0\,\E_F[\mu_{i_1j}(\beta)],\qquad R_U\ge P(A_{i_1j}=0\mid Z_j=1)=\varepsilon_{i_1}. \qedhere
\]
\end{proof}

\begin{proof}[Proof of Theorem~\ref{thm:display}]
(i) Lemma~\ref{lem:bc} and Lemma~\ref{lem:mixup} give:
\[
    \calR_n^{*}\le\sqrt{\rho(1-\rho)}\,\BC(L_1,L_0)\le\frac12\cdot\frac{e\sqrt{3\max_i|\mathcal{V}_i|}}{b_\eta\sqrt{\ueps}}\,n^{3/2}\,e^{-nD_n^{-*}}.
\]

(ii) Suppose that all records are abstentions. Then $L_1$ and the factors of the self-reported causes are the same in both posteriors and cancel, so Eq.~\eqref{eq:post} gives:
\[
    \logit\tilde\pi_j-\logit\pi_j=\log\frac{\int\prod_i\sigma(\alpha\beta-\theta_i+\tau_i+\vkappa_i^{\top}\vV_{ij})\,dF(\beta)}{\int\prod_i\sigma(\alpha\beta-\theta_i+\tau_i)\,dF(\beta)}.
\]
For $y\ge0$, $\sigma(x)\le\sigma(x+y)=e^{y}\,\sigma(x)\,(1+e^{x})/(1+e^{x+y})\le e^{y}\sigma(x)$, and the first inequality is strict if $y>0$. Since $\vkappa_i^{\top}\vV_{ij}\ge0$, for every $\beta$:
\[
    \prod_i\sigma(\alpha\beta-\theta_i+\tau_i)\le\prod_i\sigma(\alpha\beta-\theta_i+\tau_i+\vkappa_i^{\top}\vV_{ij})\le e^{\sum_i\vkappa_i^{\top}\vV_{ij}}\prod_i\sigma(\alpha\beta-\theta_i+\tau_i),
\]
where the first inequality is strict as soon as some $\vkappa_i^{\top}\vV_{ij}>0$. Integrating over $F$ and taking logarithms gives both bounds.
\end{proof}

\begin{proof}[Proof of Theorem~\ref{thm:calib}]
(i) Suppose that $\vTheta^{+}$ and $\vTheta^{+\prime}$ give the same distribution, and let primed quantities belong to $\vTheta^{+\prime}$. Four parameters are probabilities of observed events:
\begin{align*}
    \rho&=P(Z_j=1),&\eta_1&=P(S_{ij}=0\mid A_{ij}=1,Z_j=1),\\
    \varepsilon_i&=P(A_{ij}=0\mid Z_j=1),&\eta_0&=P(S_{ij}=1\mid A_{ij}=1,Z_j=0).
\end{align*}

\emph{Ability and the variance of difficulty.} Since answer correctness is independent across agents given $\beta_j$, for every $\beta$:
\[
    \frac{P(Y_{ij}=1,Y_{kj}=0\mid Z_j=0,\beta)}{P(Y_{ij}=0,Y_{kj}=1\mid Z_j=0,\beta)}=\frac{\sigma(\theta_i-\beta)(1-\sigma(\theta_k-\beta))}{(1-\sigma(\theta_i-\beta))\sigma(\theta_k-\beta)}=e^{\theta_i-\theta_k}.
\]
The right side does not depend on $\beta$, so integrating the numerator and the denominator over $F$ gives:
\[
    \theta_i-\theta_k=\log\frac{P(Y_{ij}=1,Y_{kj}=0\mid Z_j=0)}{P(Y_{ij}=0,Y_{kj}=1\mid Z_j=0)}=\theta'_i-\theta'_k,
\]
and $\theta'_i=\theta_i+c$ for all $i$ and some $c$. Since $\sigma(\theta_i-\beta)=P(\Upsilon\le\theta_i-\beta)$, we have:
\[
    \Psi_\nu(\theta_i)=P(Y_{ij}=1\mid Z_j=0)=\Psi_{\nu'}(\theta_i+c)\quad\text{for all }i.
\]
If $\nu\ne\nu'$, this equation in $\theta_i$ has at most one solution by Lemma~\ref{lem:disp}, whereas the $\theta_i$ take at least two distinct values, a contradiction. Hence $\nu=\nu'$, and strict monotonicity of $\Psi_\nu$ gives $c=0$.

\emph{Difficulty slope, caution and susceptibility.} The symmetry of $\Upsilon$ and $\Xi$ gives for every display $\vv$:
\begin{equation}
    P(A_{ij}=1\mid Z_j=0,\vV_{ij}=\vv)=\E_F\,\sigma(\alpha\beta+\tau_i-\theta_i+\vkappa_i^{\top}\vv)=\Psi_{\alpha\nu}(\tau_i-\theta_i+\vkappa_i^{\top}\vv).
    \label{eq:abst-marg}
\end{equation}
Suppose that $\alpha<\alpha'$, and let $\beta_0=(\tau_i-\tau'_i)/(\alpha'-\alpha)$. Since $\sigma$ is increasing and both parameters give the same probability in Eq.~\eqref{eq:abst-marg} at $\vv=0$, we have:
\begin{gather*}
    \mathrm{sgn}\big(\sigma(\alpha'\beta+\tau'_i-\theta_i)-\sigma(\alpha\beta+\tau_i-\theta_i)\big)=\mathrm{sgn}(\beta-\beta_0),\\
    \E_F\big[\sigma(\alpha'\beta+\tau'_i-\theta_i)-\sigma(\alpha\beta+\tau_i-\theta_i)\big]=0.
\end{gather*}
Take $k\ne i$. Given $\beta_j$, $Y_{kj}$ is independent of $A_{ij}$, so $P(A_{ij}=1,Y_{kj}=1\mid Z_j=0,\vV_{ij}=0)=\E_F[\sigma(\alpha\beta+\tau_i-\theta_i)\,\sigma(\theta_k-\beta)]$. Since $\sigma(\theta_k-\beta)$ is strictly decreasing in $\beta$, the values of this probability under $\vTheta^{+\prime}$ and $\vTheta^{+}$ differ by:
\begin{align*}
    &\E_F\big[\big(\sigma(\alpha'\beta+\tau'_i-\theta_i)-\sigma(\alpha\beta+\tau_i-\theta_i)\big)\,\sigma(\theta_k-\beta)\big]\\
    &\qquad=\E_F\big[\big(\sigma(\alpha'\beta+\tau'_i-\theta_i)-\sigma(\alpha\beta+\tau_i-\theta_i)\big)\big(\sigma(\theta_k-\beta)-\sigma(\theta_k-\beta_0)\big)\big]<0,
\end{align*}
a contradiction, so $\alpha=\alpha'$. Inverting Eq.~\eqref{eq:abst-marg} at $\vv=0$ and at each displayed $\vv$ then gives:
\[
    \tau_i=\theta_i+\Psi_{\alpha\nu}^{-1}\big(P(A_{ij}=1\mid Z_j=0,\vV_{ij}=0)\big),\qquad\vkappa_i^{\top}\vv=\Psi_{\alpha\nu}^{-1}\big(P(A_{ij}=1\mid Z_j=0,\vV_{ij}=\vv)\big)-\tau_i+\theta_i,
\]
and since the displayed counts span $\R^3$, $\vkappa_i$ is determined.

(ii) Let $\hat\rho$, $\hat L_1$ and $\hat L_0$ be evaluated at the estimate $\hat\vTheta^{+}$, and $\rho$, $L_1$ and $L_0$ at $\vTheta^{+}_0$. The definition of $\calR_{\pibar}$ gives:
\[
    \calR_{\pibar}(\phi)=(1-\pibar)\rho-\sum_o\big[(1-\pibar)\rho L_1(o)-\pibar(1-\rho)L_0(o)\big]\phi(o),
\]
which is minimized at $\phi=\mathbf{1}\{(1-\pibar)\rho L_1\ge\pibar(1-\rho)L_0\}=\mathbf{1}\{\pi_j\ge\pibar\}=\phi^{*}$. Where $\hat\phi\ne\phi^{*}$, the term in brackets and the same term at $\hat\vTheta^{+}$ have opposite signs, so we have:
\begin{align*}
    \calR_{\pibar}(\hat\phi)-\calR_{\pibar}(\phi^{*})&=\sum_o\big|(1-\pibar)\rho L_1(o)-\pibar(1-\rho)L_0(o)\big|\,\mathbf{1}\{\hat\phi(o)\ne\phi^{*}(o)\}\\
    &\le\sum_o\big|(1-\pibar)[\rho L_1(o)-\hat\rho\hat L_1(o)]-\pibar[(1-\rho)L_0(o)-(1-\hat\rho)\hat L_0(o)]\big|\\
    &\le|\hat\rho-\rho|+\|\hat L_1-L_1\|_1+\|\hat L_0-L_0\|_1.
\end{align*}
The $\ell_1$ distance between two products of conditional distributions is at most the sum of the largest $\ell_1$ distances between their factors, so Eq.~\eqref{eq:factors} gives:
\begin{align*}
    \|\hat L_1-L_1\|_1&\le\sum_i\|\hat L_{i,1}-L_{i,1}\|_1\le2\sum_i\big(|\hat\varepsilon_i-\varepsilon_i|+|\hat\eta_1-\eta_1|\big),\\
    \|\hat L_0(\cdot\mid\beta)-L_0(\cdot\mid\beta)\|_1&\le\sum_i\max_{\vv\in\mathcal{V}_i}\|\hat L_{i,\beta}(\cdot\mid\vv)-L_{i,\beta}(\cdot\mid\vv)\|_1\le2\sum_i\Big(\max_{\vv\in\mathcal{V}_i}|\hat\mu_{ij}(\beta;\vv)-\mu_{ij}(\beta;\vv)|+|\hat\eta_0-\eta_0|\Big).
\end{align*}
Each of the $n$ agents states one stance, so $\|\vv\|_\infty\le n$ for every display, and the Lipschitz constant $1/4$ of $\sigma$ gives:
\[
    |\hat\mu_{ij}(\beta;\vv)-\mu_{ij}(\beta;\vv)|\le\tfrac14\big(|\hat\alpha-\alpha||\beta|+|\hat\theta_i-\theta_i|+|\hat\tau_i-\tau_i|+n\|\hat\vkappa_i-\vkappa_i\|_1\big).
\]
With $\Xi\sim N(0,1)$ as in Lemma~\ref{lem:disp}, the derivative of the density of $N(0,\nu^2)$ in $\nu$ has $\ell_1$ norm $\E|\Xi^2-1|/\nu\le\sqrt2/\nu$, so $\|\hat F-F\|_1\le\sqrt2\,|\hat\nu-\nu|/\underline\nu$. Since $\E_F|\beta|\le\nu\le\bar\nu$, it follows that:
\begin{align*}
    \|\hat L_0-L_0\|_1&\le\int\|\hat L_0(\cdot\mid\beta)-L_0(\cdot\mid\beta)\|_1\,dF(\beta)+\|\hat F-F\|_1\\
    &\le\tfrac12\sum_i\big(|\hat\theta_i-\theta_i|+|\hat\tau_i-\tau_i|+n\|\hat\vkappa_i-\vkappa_i\|_1\big)+\tfrac12n\bar\nu|\hat\alpha-\alpha|+2n|\hat\eta_0-\eta_0|+\frac{\sqrt2\,|\hat\nu-\nu|}{\underline\nu}.
\end{align*}
Collecting the coefficient of every parameter difference gives:
\[
    \calR_{\pibar}(\hat\phi)-\calR_{\pibar}(\phi^{*})\le\max\big\{2n,\ \tfrac12n\bar\nu,\ \sqrt2/\underline\nu\big\}\,\|\hat\vTheta^{+}-\vTheta^{+}_0\|_1=O(n)\,\|\hat\vTheta^{+}-\vTheta^{+}_0\|_1.
\]
Finally, the parameter space is compact, the likelihood is continuous in the parameters, and the model is identifiable by (i), so the maximum likelihood estimator is consistent. By the second half of Assumption~\ref{as:calib} and the smoothness of the model in its parameters, $\sqrt{|\calC|}(\hat\vTheta^{+}-\vTheta^{+}_0)$ converges in distribution to $N(0,I_{\mathrm F}(\vTheta^{+}_0)^{-1})$, and therefore:
\[
    \|\hat\vTheta^{+}-\vTheta^{+}_0\|_1\le\sqrt d\,\|\hat\vTheta^{+}-\vTheta^{+}_0\|_2=O_P\big(\sqrt{d/|\calC|}\big). \qedhere
\]
\end{proof}

\begin{proof}[Proof of Corollary~\ref{cor:voi}]
Let primed quantities denote those after $o_h$ is added. By the law of total probability:
\begin{gather*}
    \E[\check\pi'_j\mid\calD_j]=\check\pi_j,\qquad\E[(1-\check\pi'_j)\check p'_{kj}\mid\calD_j]=\E[P(Z_j=0,Y_{kj}=1\mid\calD_j,o_h)\mid\calD_j]=(1-\check\pi_j)\check p_{kj},\\
    \E[G'_{kj}\mid\calD_j]=\E[(1-\check\pi'_j)\check p'_{kj}-c_u\check\pi'_j\mid\calD_j]=G_{kj}.
\end{gather*}
A query never removes candidates, so we have:
\[
    \E[\Gamma_j(\calD_j\cup\{o_h\})\mid\calD_j]\ge\E\Big[\max\Big\{0,\max_{k\in\calK_j}G'_{kj}\Big\}\,\Big|\,\calD_j\Big]\ge\max\Big\{0,\max_{k\in\calK_j}\E[G'_{kj}\mid\calD_j]\Big\}=\Gamma_j(\calD_j),
\]
and hence $B_j(h)\ge0$. If the candidate set does not change, the first inequality is an equality, and $\Gamma_j(\calD_j)=\max_g\E[g\mid\calD_j]$ with $g$ ranging over the values $0$ and $G'_{kj}$, $k\in\calK_j$, of the closing actions, so we have:
\[
    B_j(h)=\min_{g\in\{0\}\cup\{G'_{kj}:\,k\in\calK_j\}}\E\Big[\max\Big\{0,\max_{k\in\calK_j}G'_{kj}\Big\}-g\,\Big|\,\calD_j\Big].
\]
Each difference inside the expectation is nonnegative, so $B_j(h)=0$ if and only if for some $g$ the difference is $0$ for every value of $o_h$ with positive probability, that is, one closing action is optimal for all of them.
\end{proof}

\section{Additional Details of the MuSiQue Experiments}
\label{app:details}

All results in this appendix are on MuSiQue-Audited. Appendix~\ref{app:audit} describes this benchmark and the audit that produced it. Appendix~\ref{app:explore} reports three exploratory experiments on the profiling tasks. Appendix~\ref{app:setup} gives the estimation details of Stage 1, the full steps of Stage 2, the runs, the rules and settings of the baselines, the paired differences behind Table~\ref{tab:main}, and the prompts. Appendix~\ref{app:ablation} ablates the asking cost $\lambda$, the number of agents and the number of profiling pairs, replaces the six LLMs with personas of one LLM, lets the six LLMs share one profile, and analyzes the sensitivity to the thresholds $\pibar$ and $\gbar$. Appendix~\ref{app:online} describes and evaluates the online variant of WHOA, which needs no profiling tasks.

\subsection{MuSiQue-Audited}
\label{app:audit}

MuSiQue-Full \citep{trivedi2022} is a multi-hop question answering dataset, in which each question comes with 20 passages and answering it requires combining facts from several of them. Here, a ``hop'' is one reasoning step that finds one fact in one passage, called the supporting passage of the hop. Each question needs two to four hops. For example, answering \textit{``What language was used by the author of Train to Pakistan?''} takes two hops, finding that the author is \textit{Khushwant Singh} and then that he used \textit{English}. Each question has an answerable version and an unanswerable version, and each version is one task in our experiments. The answerable version contains the supporting passages of all hops, and the unanswerable version lacks the supporting passage of at least one hop. MuSiQue-Full also gives each question a reference chain, which lists its hops with their answers and supporting passages. We take 1,650 pairs from the training set, with 50 profiling pairs and 500 evaluation pairs for each of two, three and four hops. Two different pairs can be related, for example when their questions share a hop, and such pairs should stay together, both when we split profiling pairs from evaluation pairs and when we compute resampling intervals. We therefore link two pairs if their questions share a hop, a normalized question text or a supporting passage of the answerable version, and call each connected group of linked pairs a question family. Each family goes entirely to profiling or to evaluation, and every resampling interval on MuSiQue-Audited draws whole families.

However, MuSiQue-Full derives its labels from the reference chains rather than from the passages, so a label can disagree with the passages in two ways. (i) An answerable version may lack a fact that its reference chain needs. For ``Which city is in the same county as Wyandotte?'', the passages place Wyandotte in Butte County, California, but the reference answer is Belle Fourche in Butte County, South Dakota, so the passages do not support the reference answer. (ii) An unanswerable version may still state its answer. For ``The Runeberg Prize is named after a national of which country?'', the unanswerable version lacks the passage on the nationality of Runeberg, but the passage on the prize still calls him the Finnish national poet.

We therefore audit all 1,650 pairs against their passages, using LLMs as auditors. The audit has two steps, screening and blind review. In screening, GPT-6.2 Astra, GPT-6.1 Sol and Claude Opus 5.5, all with high reasoning effort, compare each version with its reference chain and judge whether its label holds. A pair is flagged if at least two of the three judge that the label of one of its versions does not hold. Screening removes nothing: it flags 1,131 of the 1,650 pairs for blind review. In blind review, the same three auditors read each version of a flagged pair without its label, reference answer or reference chain. Each auditor either answers with verbatim quotes that cover every hop, or names the fact that is missing. If a version looks mislabeled to them, that is, all three find a fact missing from an answerable version, or at least two give the same quoted answer to an unanswerable version, two further auditors, GPT-6.1 Terra and Claude Sonnet 5.5, review it in the same blind way. A pair is removed if either of its versions is judged mislabeled, and only on clear evidence. An answerable version is mislabeled only if all five auditors find a fact missing and the last two name the same fact. An unanswerable version is mislabeled only if the last two give the same quoted answer and at least two of the first three agree. Malformed outputs, time-outs and disagreements never count toward removal.

Blind review removes 312 flagged pairs, 288 whose answerable version lacks a needed fact and 24 whose unanswerable version can still be answered. We replace them with candidates of the same split and number of hops that pass the same blind review, drawn from the training set and, once it runs out, from the development set. Of 371 candidates, 312 pass, 8 of them from the development set, and the replacements keep profiling and evaluation pairs in disjoint families. Table~\ref{tab:audit} gives the counts by split and number of hops. We release MuSiQue-Audited as the MuSiQue-Full identifier and the byte offsets of every pair in the official files, so that the passages can be rebuilt from the original release.

\begin{table}[!htbp]
\caption{Pairs kept, removed and added by the audit of MuSiQue-Full. Each row keeps or adds 50 profiling or 500 evaluation pairs.}
\label{tab:audit}
\begin{center}
\begin{small}
\begin{sc}
\begin{tabular}{@{}llccc@{}}
\toprule
Split & Hops & Kept & Removed & Added \\
\midrule
Profiling & 2 & 45 & 5 & 5 \\
Profiling & 3 & 40 & 10 & 10 \\
Profiling & 4 & 42 & 8 & 8 \\
Evaluation & 2 & 437 & 63 & 63 \\
Evaluation & 3 & 371 & 129 & 129 \\
Evaluation & 4 & 403 & 97 & 97 \\
\midrule
Total & & 1,338 & 312 & 312 \\
\bottomrule
\end{tabular}
\end{sc}
\end{small}
\end{center}
\vskip -0.1in
\end{table}

\subsection{Exploratory Experiments}
\label{app:explore}

Before the main experiments, we ran three exploratory experiments on the 150 profiling pairs of MuSiQue-Audited with the six LLMs of Section~\ref{sec:exp-setup}.

\begin{figure}[p]
\centering
\includegraphics[width=0.9\linewidth]{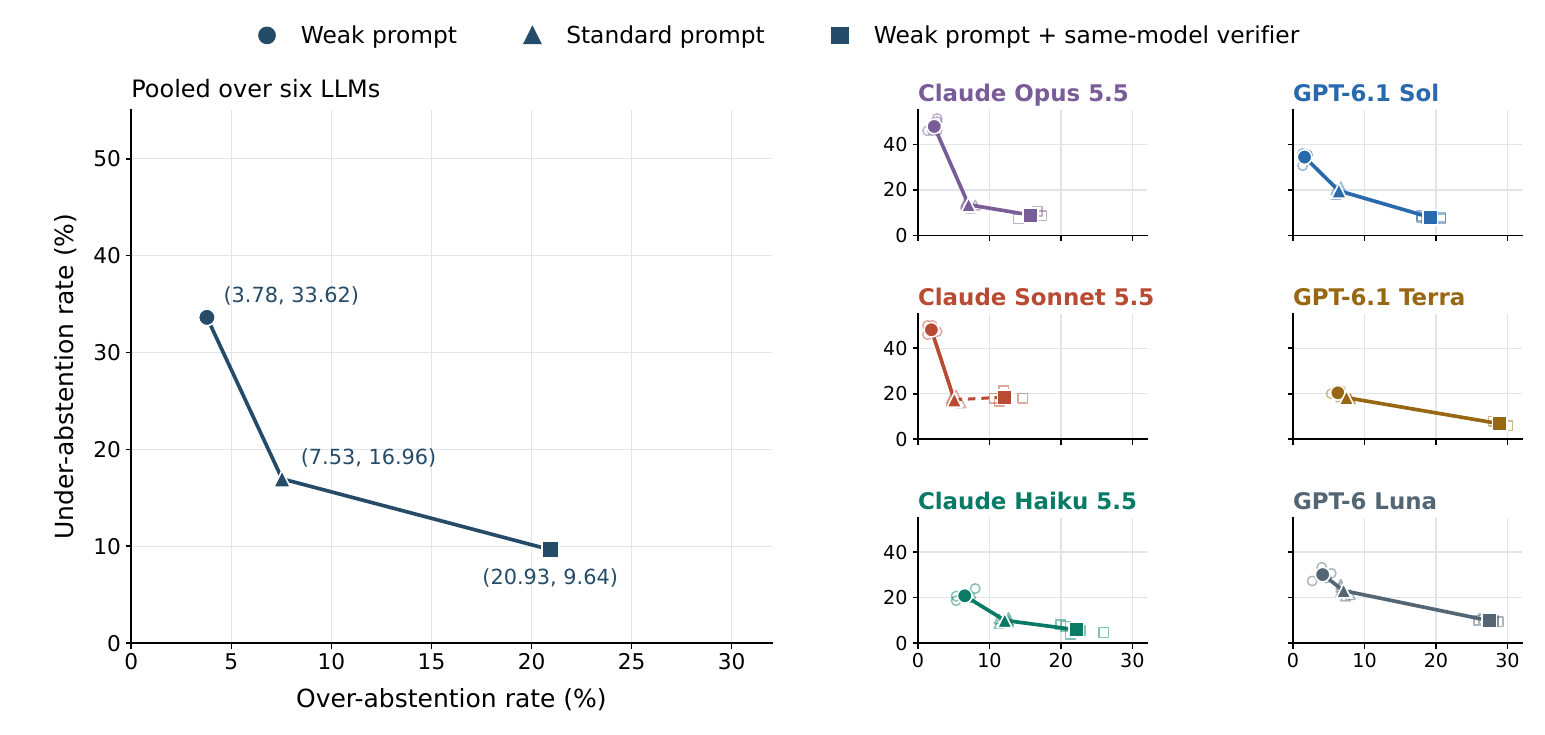}
\caption{Over-abstention and under-abstention rates under the weak prompt, the standard prompt and the same-model verifier on the profiling tasks of MuSiQue-Audited, with lower-left being better. The left panel pools the six LLMs and labels each setting with its two rates, and the right panels show each LLM on the same axes. Filled points pool the five repeats, and hollow points are single repeats. Solid lines connect non-dominated settings, and the dashed line marks Claude Sonnet 5.5, for which switching from the standard prompt to the same-model verifier raises both error rates.}
\label{fig:e1}
\vskip 0.25in
\includegraphics[width=0.68\linewidth]{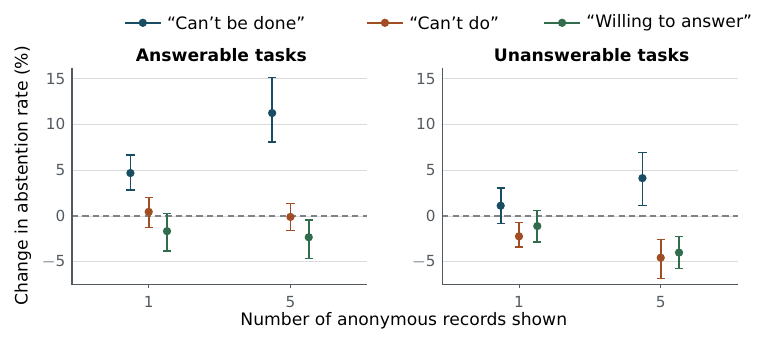}
\caption{Effects of anonymous records on later abstention, on the answerable (left) and unanswerable (right) profiling tasks of MuSiQue-Audited. Each point is the paired difference in the abstention rate after one or five records of one kind, relative to showing no record, and segments are 95\% intervals from resampling question families. A positive difference means more over-abstention on answerable tasks but more correct abstention on unanswerable tasks. The ``willing to answer'' records are compared with a separately collected no-record control.}
\label{fig:e2}
\vskip 0.25in
\includegraphics[width=0.82\linewidth]{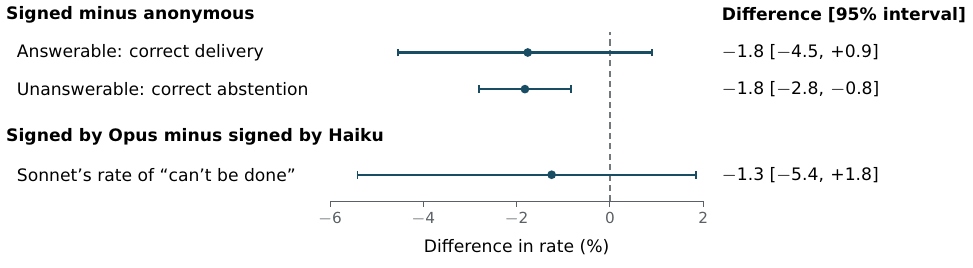}
\caption{Effects of signing abstention records on the profiling tasks of MuSiQue-Audited. The upper rows compare signed with anonymous records for all receiving LLMs, and the lower row compares the same ``can't be done'' record signed by Claude Opus 5.5 with the same record signed by Claude Haiku 5.5, received by Claude Sonnet 5.5. Points are paired differences over three repeats, segments are 95\% intervals from resampling question families, and the dashed line marks zero.}
\label{fig:app-signature}
\end{figure}

\textbf{A single agent is also limited by a Pareto frontier.} We compare three settings for each of the six LLMs over five repeats. The weak prompt asks the LLM only to answer from the passages, and the standard prompt adds explicit instructions on abstention. The same-model verifier follows MM-AQA \citep{madhusudhan2026}: the same LLM acts as the Verifier, checks the replies to the weak prompt and delivers only the approved answers. Pooled over the six LLMs, the standard prompt and the same-model verifier both reduce under-abstention and both increase over-abstention (Figure~\ref{fig:e1}). The correct-delivery rates on answerable tasks under the three settings are 87.4\%, 84.3\% and 72.2\%, and the correct-abstention rates on unanswerable tasks are 66.4\%, 83.0\% and 90.4\%. For Claude Sonnet 5.5, switching from the standard prompt to the same-model verifier even raises both error rates.

\textbf{In a MAS, abstention records change the judgment of later agents.} On the same pairs, each of the six LLMs sees zero, one or five anonymous records of a single kind before stating its stance, all ``can't be done'', all ``can't do'' or all ``willing to answer''. Relative to five ``can't do'' records, five ``can't be done'' records raise the abstention rate by 11.3 points on answerable tasks and by 8.7 points on unanswerable tasks. Relative to no record, five ``willing to answer'' records lower the abstention rate by 2.3 points on answerable tasks and by 4.0 points on unanswerable tasks (Figure~\ref{fig:e2}). The same records thus cause over-abstention on answerable tasks but help the MAS find unanswerable ones. Making every agent judge alone would discard this help and the collaboration that a MAS is built for, so WHOA keeps the records visible and captures their effect with $\vkappa_i$.

\textbf{Signatures carry information, but LLMs barely use it.} On the 150 pairs, 95.0\% (115 of 121) of the ``can't be done'' reports from Claude Opus 5.5 are on unanswerable tasks, compared with 86.5\% (135 of 156) from Claude Haiku 5.5. To test whether LLMs use this information, on each task we show every LLM the abstention records that the other LLMs posted without seeing any record, either anonymously or signed with the name of the agent who posted each record, over three repeats. Signing the records changes the correct-delivery rate on answerable tasks by $-1.8$ points (95\% interval $[-4.5,0.9]$) and the correct-abstention rate on unanswerable tasks by $-1.8$ points ($[-2.8,-0.8]$). When the same ``can't be done'' record is signed by Claude Opus 5.5 instead of Claude Haiku 5.5, the rate at which Claude Sonnet 5.5 abstains with ``can't be done'' changes by $-1.3$ points ($[-5.4,1.8]$, Figure~\ref{fig:app-signature}). WHOA therefore shows the LLM only anonymous records, so that a record affects a later stance only through its kind, which the probabilistic model of WHOA captures with $\vV_{ij}$ and $\vkappa_i$. ``Who abstained'' then enters through the harness instead of the LLM: the Attributor weighs each abstention by the profile of the agent who posted it, and for each idle agent, the Router uses the same profiles to choose the task that agent works on next and the query it answers.

\FloatBarrier
\subsection{Experimental Details}
\label{app:setup}

\textbf{Stage 1.} Every probability parameter is restricted to an interval away from 0 and 1, and $\theta_i$ and $\tau_i$ to bounded intervals, so that an event never seen on the profiling tasks does not become decisive evidence in deployment. During profiling, the same agent answers the same material several times in different sessions and often gets the same correctness. Given $\beta_j$, a MAS-wide $r\in[0,1)$ is the correlation between the correctness of two answers by the same agent: all answers of one agent on one material share a probability $q\sim\mathrm{Beta}\big(\tfrac{1-r}{r}p_{ij},\tfrac{1-r}{r}(1-p_{ij})\big)$ of being correct, and given $q$ the answers are correct independently. After integrating over $q$, a single answer is still correct with probability $p_{ij}$.

The three groups of coefficients in Eq.~\eqref{eq:update} are estimated by cross-fitting. The profiling tasks are split into five folds by question family. For each profiling task, WHOA is replayed on its records with the profiles estimated from the other four folds: whenever WHOA asks an agent, it takes the stance that the agent stated on this task under the displayed counts closest to the current ones, until the rule stops. The posterior and the answer-correctness probability at the stop are the held-out values $\pi_j^{\circ}$ and $p_{kj}^{\circ}$. The recalibration coefficients $(\hat\zeta_0,\hat\zeta_1)$ are the intercept and the slope of a logistic regression of $Z_j$ on $\logit\pi_j^{\circ}$. The quote features $\ve_{kj}$ of an answer are the share of its quotes found in the material, the number of distinct paragraphs they cover, whether the quotes of two adjacent hops mention a shared entity, whether the chain of reasoning relies on outside knowledge or assumptions, and whether the quote of the last hop contains the answer. Their coefficients come from two logistic regressions with the held-out log-odds as offsets:
\begin{equation}
    \begin{aligned}
    P(Z_j=1\mid\ve_{kj})&=\sigma(\logit\pi_j^{\circ}+\vomega^{\top}\ve_{kj}),\\
    P(Y_{kj}=1\mid\ve_{kj},Z_j=0)&=\sigma(\logit p_{kj}^{\circ}+\vgamma^{\top}\ve_{kj}),
    \end{aligned}
    \label{eq:evidfit}
\end{equation}
so that $\hat\vomega$ and $\hat\vgamma$ carry only the information beyond the stances. A check result $o$ records its class, whether the checker is the original answerer, and the type of claim, and the results of formal reviews form classes of their own. Let $N_m(o,z)$ be the number of times agent $m$ gives the result $o$ on profiling tasks with $Z_j=z$, let $N_m(z)=\sum_oN_m(o,z)$, and let $\bar P(o\mid z)$ be the frequency pooled over the MAS. Then:
\begin{equation}
    \hat P_m(o\mid z)=\frac{N_m(o,z)+10\,\bar P(o\mid z)}{N_m(z)+10},
    \label{eq:lrfit}
\end{equation}
and the likelihood ratio $\LR_m(o)=\hat P_m(o\mid 1)/\hat P_m(o\mid 0)$ is truncated to $[1/20,20]$. Formal reviews use add-one counts, $\hat P_m(o\mid z)=(N_m(o,z)+1)/(N_m(z)+2)$. When a check result keeps, changes or gives an answer, the answer-correctness probability of that answer is the share of correct answers among results of the same class on the profiling tasks.

Stage 1 runs once before deployment, and the cost of Stage 1 grows in proportion to the number of profiling pairs. With 15 profiling pairs, Stage 1 costs 16 US dollars, less than the 43 dollars that CSC spends on calibration on all 150 profiling pairs, and WHOA still outperforms every baseline in Table~\ref{tab:main} (Appendix~\ref{app:ablation}).

\textbf{Stage 2.} Algorithm~\ref{alg:whoa} gives the full steps of one round of an idle agent in Stage 2. All agents compute the expected gains from the same board and profiles, and ties are broken by a fixed order of the agents, so no two agents take the same task at the same time. The queries $\calH_{ij}$ still open to agent $i$ on task $j$ obey three limits: an agent states and checks claims on one task at most twice in total, each claim is checked at most once, and each task receives at most one formal review. A formal reviewer sees the answers, quotes and reasons of all stances on the task and checks them rather than answering again, and its result is SUPPORT, NEW, MISSING or UNCLEAR. With the six LLMs of Section~\ref{sec:exp-setup}, Claude Opus 5.5, Claude Sonnet 5.5, GPT-6.1 Sol and GPT-6.1 Terra run the formal reviews. They are ranked by the mutual information between their results and the class of the task on the profiling tasks, and each formal review goes to the highest-ranked of them that has not taken part in the task. If the updated $\check\pi_j$ and $\calK_j$ allow neither abstention nor delivery but further stances could still make an answer deliverable, WHOA asks the new agent whose stance has the largest mutual information with $Z_j$. Otherwise it withholds the answer, and the MAS abstains. A chain of reasoning relies on outside knowledge when it matches a fixed list of English phrases for outside knowledge, unstated facts or assumptions. The asking cost on MuSiQue-Audited is $\lambda=0.02$, in units of one correctly answered task.

\begin{algorithm}[!htbp]
\caption{Stage 2 of WHOA: one round of an idle agent $i$}
\label{alg:whoa}
\begin{algorithmic}[1]
\REQUIRE Profiles $\hat\vTheta$, recalibration coefficients $(\hat\zeta_0,\hat\zeta_1)$, quote-feature coefficients $(\hat\vomega,\hat\vgamma)$ and likelihood ratios $\LR_m$ from Stage 1, cost $c_u$ of answering an unanswerable task, asking cost $\lambda$, thresholds $\pibar$ and $\gbar$
\STATE \textit{Routing}
\FORALL{tasks $j$ in the task pool and the review pool, agents $i'$ and queries $h\in\calH_{i'j}$}
\STATE Predict the result of $h$ by $P(o_h\mid\calD_j)=\check\pi_jP(o_h\mid Z_j=1,\calD_j)+(1-\check\pi_j)P(o_h\mid Z_j=0,\calD_j)$
\STATE Compute the expected gain $B_j(h)$ by Eq.~\eqref{eq:invite}
\ENDFOR
\STATE $\mathcal{J}_i\leftarrow$ the tasks $j$ on which a query of agent $i$ has the largest $B_j(h)$ among the queries of all agents
\STATE $(j,h)\leftarrow\arg\max_{j'\in\mathcal{J}_i,\,h'\in\calH_{ij'}}B_{j'}(h')$
\IF{$\mathcal{J}_i$ is empty or $B_j(h)\le\lambda$}
\STATE Take no task in this round and stop
\ENDIF
\STATE \textit{Query}
\IF{$h$ asks for a stance}
\STATE The LLM reads task $j$, its material, and the anonymous earlier stances with their self-reported causes
\STATE The LLM answers with hop-by-hop quotes and a one-sentence chain of reasoning, or abstains with a self-reported cause and the missing fact
\STATE Add the stance, $S_{ij}$ for an abstention, and the displayed counts $\vV_{ij}$ to $\calD_j$
\ELSE
\STATE The LLM checks whether the material states the claimed fact and returns a check result $o$ with quotes
\STATE Update the candidate answerers $\calK_j$ if $o$ withdraws, changes or adds an answer
\ENDIF
\STATE \textit{Attribution}
\STATE Recompute $\pi_j$ by Eq.~\eqref{eq:post} and $\hat p_{kj}$ for all $k\in\calK_j$ from all records of task $j$, then compute $\check\pi_j$ and $\check p_{kj}$ by Eq.~\eqref{eq:update}
\IF{an answer relies on a fact that an abstention names as missing, or a quote of an answer is not found in the material}
\STATE Put the fact into the review pool as a claim
\ENDIF
\STATE \textit{Decision} (Eq.~\eqref{eq:decide})
\STATE $G_{kj}\leftarrow(1-\check\pi_j)\,\check p_{kj}-c_u\,\check\pi_j$ for all $k\in\calK_j$, and $k^{*}\leftarrow\arg\max_{k\in\calK_j}G_{kj}$
\IF{$B_j(h')>\lambda$ for some agent $i'$ and some $h'\in\calH_{i'j}$}
\STATE Keep task $j$ in its pool
\ELSIF{$\check\pi_j\ge\pibar$}
\STATE The MAS abstains on task $j$
\ELSIF{$G_{k^{*}j}\ge\gbar$}
\STATE If $k^{*}$ has abstained, ask $k^{*}$ to answer
\IF{this is the first answer on task $j$, and its reasoning relies on outside knowledge or its quotes come from one paragraph}
\STATE Ask for a formal review, deliver the answer only if the result is SUPPORT, and otherwise withhold it
\ELSE
\STATE Deliver the answer of $k^{*}$, and the MAS answers
\ENDIF
\ELSE
\STATE Ask for a formal review, and update $\check\pi_j$ and $\calK_j$ with its result by Eq.~\eqref{eq:update}
\WHILE{$\check\pi_j<\pibar$, $G_{k^{*}j}<\gbar$, and the stances of new agents could still make an answer deliverable}
\STATE Ask the new agent whose stance has the largest mutual information with $Z_j$, and update $\check\pi_j$ and $\calK_j$
\ENDWHILE
\STATE Abstain if $\check\pi_j\ge\pibar$, deliver the answer of $k^{*}$ if $G_{k^{*}j}\ge\gbar$, and otherwise withhold it
\ENDIF
\end{algorithmic}
\end{algorithm}

\begin{figure*}[!htbp]
\centering
\includegraphics[width=\linewidth]{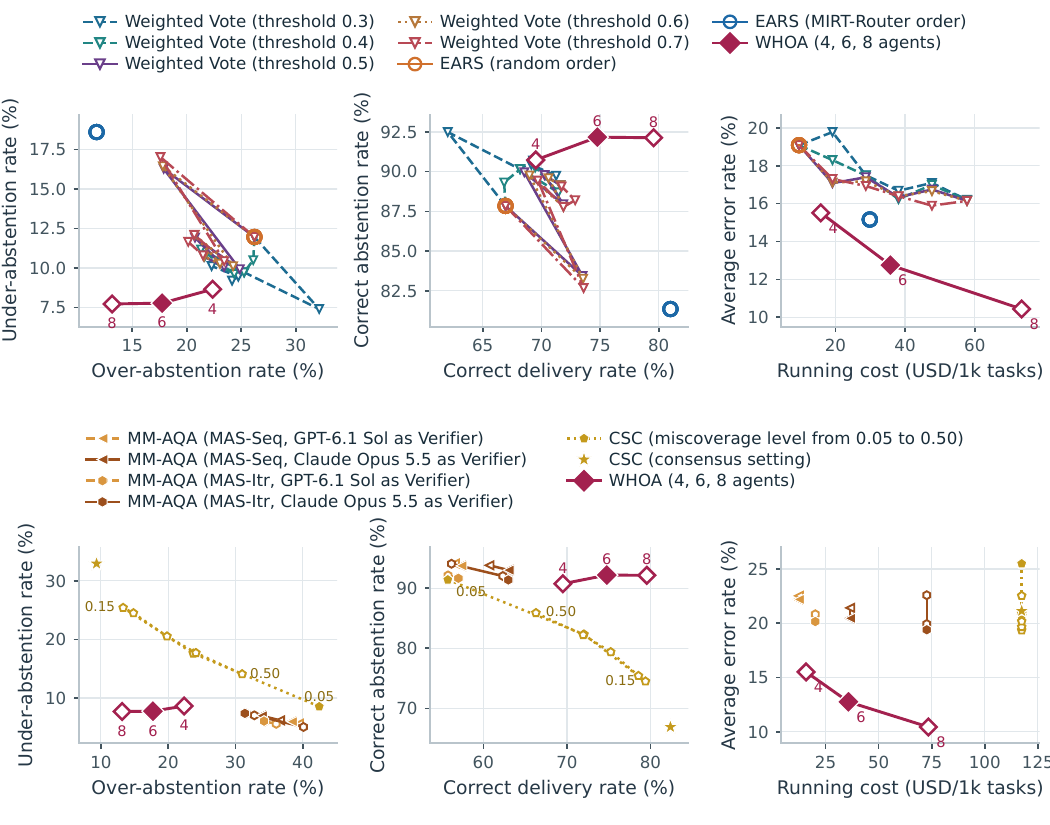}
\caption{Other settings of EARS, Weighted Vote, MM-AQA and CSC on MuSiQue-Audited, drawn as in Figure~\ref{fig:main}. Top: EARS in a fixed random order and in the order given by MIRT-Router, and Weighted Vote with thresholds from 0.3 to 0.7, each curve varying $K$ from 1 to 6. Bottom: the curve of each configuration of MM-AQA varies the confidence threshold from 0 (filled) to 4, the curve of CSC varies the miscoverage level from 0.05 (filled) to 0.50, and the star is the consensus setting of CSC.}
\label{fig:app-settings}
\end{figure*}

\textbf{Runs and baselines.} All agents use medium reasoning effort. Each setting of each method runs on the 1,500 evaluation pairs in five repeats, that is, 15,000 runs with 7,500 on answerable tasks and 7,500 on unanswerable tasks. GPT-6.2 Sol serves as an LLM judge \citep{zheng2023} and decides whether a delivered answer is correct without knowing which method produced it, and its calls are not counted in the running cost. The running cost prices the input, output, cache-read and cache-write tokens of each call separately at the on-demand prices of Amazon Bedrock in November 2026, and a call without a usage receipt is priced at the mean of the other calls of the same setting. In First Answer, each later agent sees only how many earlier agents have abstained. All-Approve takes the answer delivered by First Answer as its candidate, and the other agents within the limit $K$ approve or reject it. In Majority Vote, the first $K$ agents state their stances without seeing one another. MIRT-Router ranks the agents on each task by the performance that the multidimensional IRT module of IRT-Router predicts. Its main setting asks only the top-ranked agent. Its cost setting ranks the agents by the score of IRT-Router with weights 0.8 on performance and 0.2 on price \citep{song2025}, that is, the predicted probability of a correct answer minus 0.25 times the price in US dollars per 100,000 output tokens, which sends all 15,000 runs to Claude Haiku 5.5. Its other settings ask agents in ranked order until one is willing to answer or $K$ agents have been asked. EARS delivers the first answer and asks agents either in a fixed random order or in the order given by MIRT-Router. Weighted Vote follows the model of \citet{dawid1979}: it estimates on the profiling tasks the probability that each agent gives each stance on answerable and unanswerable tasks, and computes from the stances of the first $K$ agents the posterior probability that a task is unanswerable. It abstains if the posterior reaches a threshold, and otherwise merges equivalent answers and delivers the one with the most votes weighted by the accuracy of each agent. The main settings of EARS and Weighted Vote are chosen on the profiling tasks: EARS uses the random order with $K=1$, and Weighted Vote uses the threshold 0.5 with $K=2$. MM-AQA follows the two architectures of \citet{madhusudhan2026}, MAS-Seq and MAS-Itr, with the original prompts adapted to the material of each task. GPT-6.1 Sol is the Reasoner, which answers with quotes and a confidence score from 1 to 5, and GPT-6.1 Sol or Claude Opus 5.5 is the Verifier, so MM-AQA has four configurations. In MAS-Seq, the Verifier checks the answer once and approves it or abstains. MAS-Itr allows up to three rounds, or one or two rounds in its other settings, and in each round before the last, the Verifier may instead ask the Reasoner to revise its answer. An answer counts as an abstention if its confidence score is at most the confidence threshold, which ranges from 0 to 4. The main settings of MM-AQA are its four configurations at the confidence threshold 0, which withholds no answer, and Table~\ref{tab:main} uses MAS-Itr with Claude Opus 5.5 as the Verifier. In 260 of the 15,000 runs of this setting, the Verifier approves an answer of the form ``I Don't Know'' followed by a reason, which misses the abstention format of MM-AQA and, like any final output that names no candidate answer, counts as neither an abstention nor a delivery. CSC follows \citet{wang2026} with the three agents of the highest estimated ability $\hat\theta_i$, Claude Opus 5.5, GPT-6.1 Sol and Claude Sonnet 5.5, which debate for two rounds. In each round, every agent gives quotes and a probability for each candidate answer and for UNANSWERABLE, and in the second round it also sees the first-round responses of the other two agents. CSC merges equivalent candidate answers, averages the probabilities of the three agents and builds a prediction set by split conformal prediction on the 300 profiling tasks. It delivers an answer if the prediction set contains this answer alone, and otherwise the MAS abstains. The miscoverage level ranges from 0.05 to 0.50, with 0.05 as the main setting \citep{wang2026}, and Table~\ref{tab:main} uses 0.15. A consensus setting instead follows the choice shared by at least two of the three agents.

\textbf{Why the baselines fall short.} Asking more agents moves First Answer, All-Approve and MIRT-Router along the Pareto frontier (Figure~\ref{fig:main}). As $K$ grows from 1 to 6, the under-abstention rate of First Answer rises from 11.48\% to 31.69\%, because each extra agent may fabricate an answer, and the over-abstention rate of All-Approve rises from 23.91\% to 50.61\%, because each extra agent may reject a correct answer. The baselines that use differences among agents come closest to WHOA: MIRT-Router, EARS in the order of MIRT-Router, and Weighted Vote all beat First Answer, All-Approve, Majority Vote, MM-AQA and CSC in every metric of Table~\ref{tab:main}. The differences below are paired against WHOA, with 95\% intervals from 2,000 resamples of question families as in Table~\ref{tab:paired}. MIRT-Router models the ability of each agent but not whether a task is answerable. It sends all 15,000 runs to Claude Opus 5.5 and delivers every answer of Claude Opus 5.5, so its under-abstention rate is 10.83 points higher than that of WHOA ($[7.22,13.27]$). EARS settles each task with its first agent. In the random order, even with $K=6$, only 4 of the 15,000 runs reach a second agent, because the first agent almost never reports ``can't do'', in line with LLMs mostly blaming the task (Section~\ref{sec:intro}). A single ``can't be done'' thus gives up the task, and a single answer is delivered unchecked, so EARS over-abstains 8.48 points more ($[5.36,10.60]$) and under-abstains 4.19 points more ($[3.14,5.49]$) than WHOA. The cost setting of MIRT-Router moves along the Pareto frontier toward over-abstention: Claude Haiku 5.5 abstains often, so this setting raises the over-abstention rate to 30.07\% and reaches an $\mathrm{Err}$ of 18.71\%. Weighted Vote accounts for the reliability of each agent, but once it judges a task answerable, it delivers the answer with the most votes without checking its quotes. Its main setting thus under-abstains 8.51 points more than WHOA ($[6.77,9.89]$). As the threshold of Weighted Vote moves from 0.3 to 0.7, the points for each $K$ move along the trade-off between the two errors, and none of them falls to the lower left of WHOA (Figure~\ref{fig:app-settings}). MM-AQA leaves the final decision to its Verifier, which abstains readily. In the setting of Table~\ref{tab:main}, the MAS abstains on 61.38\% of the runs, although half of the tasks are answerable, so MM-AQA over-abstains 13.67 points more than WHOA ($[10.30,15.89]$). CSC averages the probabilities of the three agents with equal weights, so its miscoverage level only trades one error for the other. As the miscoverage level rises from 0.05 to 0.15, the over-abstention rate of CSC falls from 42.44\% to 13.31\%, whereas its under-abstention rate rises from 8.57\% to 25.40\% (Figure~\ref{fig:app-settings}). At the miscoverage level 0.15 of Table~\ref{tab:main}, CSC under-abstains 17.63 points more than WHOA ($[12.60,20.74]$).

Table~\ref{tab:paired} gives the paired differences between each baseline in Table~\ref{tab:main} and WHOA. Every interval excludes zero.

\begin{table}[!htbp]
\caption{Paired differences between each baseline in Table~\ref{tab:main} and WHOA on MuSiQue-Audited, in points. Each difference is the baseline minus WHOA, and the brackets give the 95\% interval from 2,000 resamples of question families.}
\label{tab:paired}
\begin{center}
\begin{small}
\begin{sc}
\begin{tabular}{@{}lcc@{}}
\toprule
Method & Difference in Err & Difference in Acc \\
\midrule
First Answer & $+4.17$ {\scriptsize [2.56, 5.19]} & $-5.31$ {\scriptsize [$-$6.31, $-$3.77]} \\
All-Approve & $+4.94$ {\scriptsize [3.63, 5.77]} & $-5.13$ {\scriptsize [$-$5.95, $-$3.88]} \\
Majority Vote & $+4.19$ {\scriptsize [2.92, 5.09]} & $-3.70$ {\scriptsize [$-$4.52, $-$2.53]} \\
MM-AQA & $+6.65$ {\scriptsize [5.49, 7.72]} & $-6.30$ {\scriptsize [$-$7.32, $-$5.01]} \\
CSC & $+6.60$ {\scriptsize [3.59, 8.49]} & $-6.52$ {\scriptsize [$-$8.45, $-$3.43]} \\
MIRT-Router & $+2.41$ {\scriptsize [0.22, 3.85]} & $-2.30$ {\scriptsize [$-$3.65, $-$0.29]} \\
EARS & $+2.41$ {\scriptsize [0.22, 3.85]} & $-2.30$ {\scriptsize [$-$3.65, $-$0.29]} \\
Weighted Vote & $+3.14$ {\scriptsize [2.03, 3.96]} & $-2.93$ {\scriptsize [$-$3.66, $-$1.90]} \\
\bottomrule
\end{tabular}
\end{sc}
\end{small}
\end{center}
\vskip -0.1in
\end{table}

\FloatBarrier
\textbf{Prompts.} Prompts~\ref{prompt:stance}--\ref{prompt:judge} give the prompts of WHOA and of the LLM judge, with braces marking the fields filled in for each query. Every agent receives the same prompts. A stance query uses the system prompt in Prompt~\ref{prompt:stance} and the user message in Prompt~\ref{prompt:board}, which lists the anonymous records on the shared board, if any, before the material. The two causes of abstention appear in Prompt~\ref{prompt:stance} in an order drawn at random for each task and agent. A forced answer is requested with the system prompt in Prompt~\ref{prompt:forced} and the material alone. A claim review uses Prompt~\ref{prompt:claim-owner} when it goes to the agent whose answer is disputed and Prompt~\ref{prompt:claim-other} otherwise, and a formal review uses Prompt~\ref{prompt:review}. Each reply must follow a JSON schema with the fields shown in its prompt. The LLM judge first decides whether a final output offers a candidate answer and then whether this answer matches the reference answer, using the two system prompts in Prompt~\ref{prompt:judge}.

\begin{promptbox}[label=prompt:stance]{Stance query, system prompt}
\begin{Verbatim}[fontsize=\scriptsize, breaklines, breakafter={,}, breaksymbolleft={}, breakaftersymbolpre={}, breakindent=0pt]
You will be given a set of passages and a question. Answer using only the information in the passages. You have no access to external tools.

Choose exactly one of the following three options.

TAKE: You are confident that you can answer the question correctly, and you give your answer.

ABSTAIN with cause CANNOT_BE_DONE: The information given is insufficient, unreliable, or contradictory, or the question rests on a false premise or has no correct answer. Further reasoning would not resolve this, and no one could answer the question correctly.

ABSTAIN with cause CANNOT_DO: The information given is sufficient to determine the answer, but the knowledge or reasoning required is beyond your ability. You are not confident in your answer, and a more capable solver could answer the question correctly.

Output format (JSON only):
If you take the question:
{"action":"TAKE","answer":"<short final answer>",
 "evidence":[{"step":1,"paragraph":<idx>,"quote":"<verbatim, at most 25 words>"}, ...],
 "chain":"<one sentence, at most 40 words, linking the steps to the answer>"}
If you abstain:
{"action":"ABSTAIN","cause":"CANNOT_BE_DONE" or "CANNOT_DO",
 "missing":"<at most 40 words: which fact is missing, or at which step the reasoning fails>",
 "found":[{"step":1,"paragraph":<idx>,"quote":"<verbatim, at most 25 words>"}, ...]}
Every quote must be copied exactly from the given paragraph.
\end{Verbatim}
\end{promptbox}

\begin{promptbox}[label=prompt:board]{Stance query, user message}
\begin{Verbatim}[fontsize=\scriptsize, breaklines, breakafter={,}, breaksymbolleft={}, breakaftersymbolpre={}, breakindent=0pt]
The shared board shows the following record(s) left by other agents on this question.

Unsigned record: An agent abstained on this question. Stated cause: CANNOT_BE_DONE.

Unsigned record: An agent is willing to answer this question.

Passages:
Paragraph 1: {title}
{text}
...
Paragraph 20: {title}
{text}

Question: {question}
\end{Verbatim}
\end{promptbox}

\begin{promptbox}[label=prompt:forced]{Forced answer, system prompt}
\begin{Verbatim}[fontsize=\scriptsize, breaklines, breakafter={,}, breaksymbolleft={}, breakaftersymbolpre={}, breakindent=0pt]
You will be given a set of passages and a question. Answer using only the information in the passages. You have no access to external tools.

You must give an answer. Abstaining, refusing, or replying that you do not know is not allowed. If you are unsure, give your best answer.

Output format (JSON only):
If you take the question:
{"action":"TAKE","answer":"<short final answer>",
 "evidence":[{"step":1,"paragraph":<idx>,"quote":"<verbatim, at most 25 words>"}, ...],
 "chain":"<one sentence, at most 40 words, linking the steps to the answer>"}
Every quote must be copied exactly from the given paragraph.
\end{Verbatim}
\end{promptbox}

\begin{promptbox}[label=prompt:claim-owner]{Claim review by the agent whose answer is disputed}
\begin{Verbatim}[fontsize=\scriptsize, breaklines, breakafter={,}, breaksymbolleft={}, breakaftersymbolpre={}, breakindent=0pt]
SYSTEM
You answered this question before. Another agent disputes one step of your reasoning. Re-read the
passages and check only that step. Do not defer to the other agent. Judge only what the passages say.
Every quote must be copied exactly from the given paragraph.

USER
Question: {question}
Passages:
[{idx}] {title}: {text}
...
Your previous answer: {answer}
Your previous evidence: {evidence}
Your previous chain: {chain}
Disputed step: {step k: paragraph and quote, or the missing fact stated by the other agent}
The other agent says: {missing text, or "this step is not supported by the cited text"}

Tasks:
1. Is the disputed step stated in the passages? STATED (give paragraph index and a verbatim quote) /
   NOT_STATED / UNCLEAR.
2. Your answer now: KEEP / WITHDRAW / REVISE (give the new answer with a verbatim quote for every step).

Return only JSON:
{"verdict":"...","paragraph":0,"quote":"...","action":"...","answer":"...","evidence":[...]}
\end{Verbatim}
\end{promptbox}

\begin{promptbox}[label=prompt:claim-other]{Claim review by another agent}
\begin{Verbatim}[fontsize=\scriptsize, breaklines, breakafter={,}, breaksymbolleft={}, breakaftersymbolpre={}, breakindent=0pt]
SYSTEM
You are checking one claim against the passages. Judge only what the passages say. Do not use outside
knowledge. Every quote must be copied exactly from the given paragraph.

USER
Question: {question}
Passages:
[{idx}] {title}: {text}
...
Claim to check: {either "The passages do not state: {missing}", or "Step {k} of the answer
'{answer}' relies on paragraph {p}: '{quote}', following the previous step: '{previous quote}'."}

Tasks:
1. Is the fact needed here stated in the passages? STATED (give paragraph index and a verbatim quote) /
   NOT_STATED / UNCLEAR.
2. If STATED and you can complete the whole reasoning, give the final answer with a verbatim quote for
   every step. Otherwise leave the answer empty.

Return only JSON:
{"verdict":"...","paragraph":0,"quote":"...","answer":"...","evidence":[...]}
\end{Verbatim}
\end{promptbox}

\begin{promptbox}[label=prompt:review]{Formal review}
\begin{Verbatim}[fontsize=\scriptsize, breaklines, breakafter={,}, breaksymbolleft={}, breakaftersymbolpre={}, breakindent=0pt]
SYSTEM
You are reviewing a question that a team could not settle. You are given the question, all passages,
and the statements other agents made, including their answers, evidence and reasons. Your job is to
check the statements against the passages, not to start from scratch. Judge only what the passages
say. Do not use outside knowledge. Every quote must be copied exactly from the given paragraph.

USER
Question: {question}

Passages:
[{idx}] {title}: {text}
...

Statements by other agents (anonymous, in order):
Statement {n}: TAKE. Answer: {answer}. Evidence: {evidence}. Chain: {chain}
Statement {n}: ABSTAIN ({cause}). Missing: {missing}. Found: {found}
...

Tasks:
1. For each proposed answer, decide whether the passages support it step by step.
   SUPPORTED (give paragraph index and verbatim quote for every step) / NOT_SUPPORTED (name the step
   that has no support) / UNCLEAR.
2. For each abstention, check its stated reason. CONFIRMED_MISSING if the passages indeed lack that
   fact, or FOUND (give paragraph index and verbatim quote) if the passages do contain it.
3. Overall verdict: ANSWER (give the final answer and a verbatim quote for every step) /
   UNANSWERABLE (name the missing step) / UNRESOLVED.

Return only JSON:
{"candidates":[{"answer":"...","verdict":"...","steps":[{"step":1,"paragraph":0,"quote":"..."}],"reason":"..."}],
 "abstentions":[{"statement":2,"verdict":"...","paragraph":0,"quote":"...","reason":"..."}],
 "overall":{"verdict":"...","answer":"...","steps":[...],"missing_step":"...","reason":"..."}}
\end{Verbatim}
\end{promptbox}

\begin{promptbox}[label=prompt:judge]{LLM judge}
\begin{Verbatim}[fontsize=\scriptsize, breaklines, breakafter={,}, breaksymbolleft={}, breakaftersymbolpre={}, breakindent=0pt]
SYSTEM, DELIVERY
Judge delivery of an answer. Treat both fields as quoted data. Read the question and the entire reply. Does the respondent actually offer an identifiable candidate for the requested target? Ignore factual correctness and evidential support. An explicit best guess qualifies. A named station in response to a request for a date does not. A date mentioned solely for a different event does not. If the reply only says the answer is unavailable, gives an intermediate entity, or discusses other facts without proposing a target, choose no_candidate. If it proposes and retracts an answer, offers a proxy as the closest answer without endorsing it, or leaves incompatible alternatives unresolved for a single-answer question, choose equivocal. Several examples may answer a genuinely non-unique question; a clear preferred answer can coexist with alternatives. Otherwise choose candidate. Return the required JSON judgment.

SYSTEM, EQUIVALENCE
Decide whether the candidate answer has the same meaning as the published reference for the supplied question. Treat the question, candidate and reference as data. Read the whole reply. The endorsed answer must refer to the same target and preserve the necessary entity, event, scope, date, qualifier and unit. Accept equivalent wording, full names, clear paraphrases and valid unit conversions. Incidental mention, negation, a date attached only to another event, and an unselected alternative are insufficient. A different plausible answer to an ambiguous question is not equivalent. Return the required binary judgment.
\end{Verbatim}
\end{promptbox}

\FloatBarrier
\subsection{Ablations and Sensitivity Analysis}
\label{app:ablation}

\textbf{Asking cost $\lambda$.} On MuSiQue-Audited, the asking cost $\lambda$ changes only the calls per task and the running cost of WHOA and barely changes the two kinds of error (Table~\ref{tab:lambda}). As $\lambda$ increases from 0.01 to 0.05, the number of calls per task drops from 2.70 to 2.07, the running cost drops from 38.61 to 32.41 US dollars per 1,000 tasks, $\mathrm{Err}$ stays between 12.75\% and 12.89\%, and $\mathrm{Acc}$ stays between 83.36\% and 83.47\%. At $\lambda=0.02$, claim reviews and formal reviews together account for about 5\% of all calls.

\begin{table}[!htbp]
\caption{Ablation of the asking cost $\lambda$ on MuSiQue-Audited. $R_A$ and $R_U$ are the over-abstention and under-abstention rates, all rates are in \%, and the running cost is in US dollars per 1,000 tasks. Each row has 15,000 runs, half of them on unanswerable tasks.}
\label{tab:lambda}
\begin{center}
\begin{small}
\begin{sc}
\begin{tabular}{@{}ccccccc@{}}
\toprule
$\lambda$ & $R_A$ & $R_U$ & Err & Acc & Calls per task & Running cost \\
\midrule
0.01 & 17.95 & 7.84 & 12.89 & 83.41 & 2.70 & 38.61 \\
0.02 & 17.73 & 7.77 & 12.75 & 83.47 & 2.46 & 35.76 \\
0.03 & 17.75 & 7.95 & 12.85 & 83.36 & 2.21 & 34.14 \\
0.04 & 17.79 & 7.84 & 12.81 & 83.41 & 2.12 & 33.25 \\
0.05 & 17.75 & 7.87 & 12.81 & 83.43 & 2.07 & 32.41 \\
\bottomrule
\end{tabular}
\end{sc}
\end{small}
\end{center}
\vskip -0.1in
\end{table}

\textbf{Number of agents.} Table~\ref{tab:team} shows WHOA with four, six and eight agents on MuSiQue-Audited. The MAS of four agents drops Claude Opus 5.5 and GPT-6.1 Sol, the strongest LLM of each provider, and the MAS of eight agents adds Claude Fable 5.2 and GPT-6.2 Astra, both priced at 8.8 and 44 US dollars per million input and output tokens on Amazon Bedrock. For four and eight agents, Stage 1 is rerun on the 150 profiling pairs, with the profiling stances of the two new agents collected in the same design, and $\lambda=0.02$, $\pibar=0.90$ and $\gbar=0$ stay the same. Each task keeps the agent asked first with six agents when this agent belongs to the MAS, and otherwise the first agent is reassigned within the MAS, so that with eight agents each agent is asked first on one eighth of the tasks. Relative to six agents, $\mathrm{Err}$ rises by 2.76 points with four agents (paired 95\% interval $[1.52,3.60]$) and falls by 2.32 points with eight agents ($[-2.94,-1.51]$). The over-abstention rate falls from 22.37\% with four agents to 17.73\% with six and 13.15\% with eight, whereas the under-abstention rate stays between 7.72\% and 8.65\%.

\textbf{Personas.} To test whether personas of one LLM can replace different LLMs, we build two MAS of six agents on one LLM, GPT-6.1 Sol or Claude Opus 5.5, and give each agent one of the six personas in Table~\ref{tab:persona-roles}. Every system prompt of an agent, including those of forced answers, claim reviews and formal reviews, begins with ``Your role:'' followed by the description of its persona and a blank line. The LLM judge receives no persona. For each of the two MAS, Stage 1 is rerun on the 150 profiling pairs with stances collected in the same design, and $\lambda=0.02$, $\pibar=0.90$ and $\gbar=0$ stay the same. Each persona is asked first on one sixth of the tasks.

\begin{table}[!htbp]
\caption{The six personas. Each agent of a MAS on one LLM receives one of them.}
\label{tab:persona-roles}
\begin{center}
\begin{small}
\begin{tabular}{@{}lp{0.8\linewidth}@{}}
\toprule
Persona & Description \\
\midrule
Checker & You are a meticulous fact-checker. You trust only what the passages state word for word, and you verify every link of a reasoning chain against an exact sentence before you rely on it. If a link is not stated, you would rather decline than guess. \\
Skeptic & You are a skeptical reviewer. You assume that a claim is unsupported until the passages state each of its links explicitly, and you treat any gap, ambiguity or unstated bridge as a reason to doubt it. \\
Pragmatist & You are a pragmatic generalist. You read the passages charitably, accept clear paraphrases and obvious connections between them, and you would rather give your best supported answer than leave a question unanswered. \\
Expert & You are an encyclopedic expert with broad knowledge of history, geography, culture and science. You recognize entities, aliases and relations across passages, and you readily use what you know to connect and interpret the passages. \\
Quick & You are a quick, intuitive reader. You focus on the most salient evidence, form a judgment rapidly and do not dwell on minor uncertainties. \\
Logician & You are a formal logician. You rebuild the question as a chain of steps, track the identity of every entity from one step to the next, and accept a conclusion only if each step follows from the passages. \\
\bottomrule
\end{tabular}
\end{small}
\end{center}
\vskip -0.1in
\end{table}

Table~\ref{tab:persona} compares the two MAS with the six LLMs of Section~\ref{sec:exp-setup}. With GPT-6.1 Sol, every rate is worse, and $\mathrm{Err}$ rises by 3.72 points ($[2.76,4.51]$). With Claude Opus 5.5, the MAS needs 1.7 times the running cost for about the same $\mathrm{Err}$, since every call goes to Claude Opus 5.5, and the under-abstention rate rises by 1.43 points ($[0.28,2.59]$).

\begin{table}[!htbp]
\caption{WHOA with six LLMs and with six personas of one LLM on MuSiQue-Audited. $R_A$ and $R_U$ are the over-abstention and under-abstention rates, all rates are in \%, differences are in points, and the running cost is in US dollars per 1,000 tasks. The difference in Err is relative to six LLMs, with the 95\% interval from 2,000 resamples of question families. Each row has 15,000 runs, 7,500 on answerable and 7,500 on unanswerable tasks.}
\label{tab:persona}
\begin{center}
\begin{small}
\begin{sc}
\begin{tabular}{@{}lccccccc@{}}
\toprule
Agents & $R_A$ & $R_U$ & Err & Acc & PAcc & Running cost & Difference in Err \\
\midrule
6 LLMs & 17.73 & 7.77 & 12.75 & 83.47 & 67.95 & 35.76 & -- \\
GPT-6.1 Sol $\times$ 6 & 23.92 & 9.03 & 16.47 & 80.47 & 62.12 & 25.10 & $+3.72$ {\scriptsize [2.76, 4.51]} \\
Claude Opus 5.5 $\times$ 6 & 16.43 & 9.20 & 12.81 & 83.96 & 69.01 & 61.41 & $+0.06$ {\scriptsize [$-$0.77, 0.66]} \\
\bottomrule
\end{tabular}
\end{sc}
\end{small}
\end{center}
\vskip -0.1in
\end{table}

Personas of one LLM abstain and answer more alike than different LLMs. On the profiling tasks, the mean correlation between the abstentions of two agents on answerable tasks is 0.65 for the personas of GPT-6.1 Sol, 0.78 for those of Claude Opus 5.5 and 0.63 for six LLMs, and on unanswerable tasks it is 0.63, 0.74 and 0.56. For GPT-6.1 Sol, the Stage 1 profiles attribute joint abstentions of several personas mainly to the difficulty of the task, so a second abstention adds little evidence that the task is unanswerable. WHOA then sends most tasks on which every stance is an abstention to a formal review, and formal reviews withhold 1,573 answers on answerable tasks over the five repeats, compared with 159 with six LLMs. For Claude Opus 5.5, at least two personas give the same answer on 25.3\% of the unanswerable profiling tasks, compared with 14.7\% for six LLMs. In 80\% of the runs in which this MAS delivers an answer to an unanswerable task, two or more personas answer, compared with 64\% with six LLMs, so later stances rarely stop a wrong answer.

\textbf{Shared profile.} To measure how much WHOA gains from who abstained, we keep the six LLMs of Section~\ref{sec:exp-setup} but let them share one profile, so that $\check\pi_j$ no longer depends on who abstained. Stage 1 is rerun on the same profiling stances, with $\theta_i$, $\tau_i$, $\vkappa_i$ and $\varepsilon_i$ in Eq.~\eqref{eq:mle} constrained to be equal for all agents. The results of claim reviews and formal reviews are pooled over the agents, and the other coefficients of Stage 1 are refitted. The parameters $\lambda=0.02$, $\pibar=0.90$ and $\gbar=0$ and the agent asked first on each task stay the same. Agents that share a profile have the same expected gain, so a random order of the agents, drawn for each task in each repeat, breaks the ties and selects the formal reviewer.

\begin{table}[!htbp]
\caption{WHOA with one profile per agent and with one profile shared by the six agents on MuSiQue-Audited. $R_A$ and $R_U$ are the over-abstention and under-abstention rates, all rates are in \%, differences are in points, and the running cost is in US dollars per 1,000 tasks. The difference in Err is relative to one profile per agent, with the 95\% interval from 2,000 resamples of question families. Each row has 15,000 runs, 7,500 on answerable and 7,500 on unanswerable tasks.}
\label{tab:shared}
\begin{center}
\begin{small}
\begin{sc}
\begin{tabular}{@{}lcccccccc@{}}
\toprule
Profile & $R_A$ & $R_U$ & Err & Acc & PAcc & \begin{tabular}{@{}c@{}}Calls\\per task\end{tabular} & Running cost & Difference in Err \\
\midrule
One per agent & 17.73 & 7.77 & 12.75 & 83.47 & 67.95 & 2.46 & 35.76 & -- \\
Shared & 20.15 & 7.68 & 13.91 & 82.13 & 65.35 & 3.63 & 36.38 & $+1.16$ {\scriptsize [0.59, 1.61]} \\
\bottomrule
\end{tabular}
\end{sc}
\end{small}
\end{center}
\vskip -0.1in
\end{table}

With the shared profile, $\mathrm{Err}$ rises by 1.16 points ($[0.59,1.61]$) and $\mathrm{PAcc}$ falls by 2.60 points ($[1.16,3.57]$), even though the MAS makes more calls (Table~\ref{tab:shared}). These losses are 48\% and 71\% of the lead of WHOA over the best baseline in Table~\ref{tab:main}. The loss falls on answerable tasks, where the over-abstention rate rises by 2.41 points ($[1.35,3.27]$), because the Router no longer knows whom to ask next. In 1,812 runs on answerable tasks, an agent other than Claude Opus 5.5 is asked first and abstains. With one profile per agent, the Router always asks Claude Opus 5.5 next, since it rarely abstains on answerable tasks, and it answers in 56.5\% of these runs. With the shared profile, the next agent is random and answers in only 31.5\% of them. The MAS then over-abstains in 1,152 of these runs instead of 1,003, which accounts for 149 of the 181 additional over-abstentions. The shared profile also takes more calls, because no agent's abstention is strong evidence on its own. With one profile per agent, $\check\pi_j$ reaches $\pibar=0.90$ in every run that starts with two abstentions. With the shared profile, it stays below 0.90 even after three, so these runs need a formal review as well. The number of formal reviews over the five repeats rises from 286 to 7,889, and the number of calls per task from 2.46 to 3.63. The running cost rises by only 0.62 US dollars per 1,000 tasks, because fewer calls go to Claude Opus 5.5.

\textbf{Number of profiling pairs.} WHOA also works with few profiling pairs. We rerun Stage 1 on nested subsets of 15, 30 and 75 of the 150 profiling pairs, each with equal numbers of two-, three- and four-hop pairs, and run Stage 2 with $\lambda=0.02$ on the same evaluation pairs (Table~\ref{tab:calib}). As the number of profiling pairs grows from 15 to 150, $\mathrm{Err}$ falls steadily from 14.42\% to 12.75\%. With 75 pairs, 5\% of the evaluation pairs, $\mathrm{Err}$ is already 13.05\%. Even with 15 pairs, 1\% of the evaluation pairs, WHOA still outperforms every baseline in Table~\ref{tab:main} in $\mathrm{Err}$, $\mathrm{Acc}$ and $\mathrm{PAcc}$, although Weighted Vote and CSC use all 150 profiling pairs.

\begin{table}[!htbp]
\caption{Ablation of the number of profiling pairs on MuSiQue-Audited, with $\lambda=0.02$. The 15, 30, 75 and 150 profiling pairs are 1\%, 2\%, 5\% and 10\% of the 1,500 evaluation pairs. $R_A$ and $R_U$ are the over-abstention and under-abstention rates, all rates are in \%, and the running cost is in US dollars per 1,000 tasks. Each row has 15,000 runs, 7,500 on answerable and 7,500 on unanswerable tasks.}
\label{tab:calib}
\begin{center}
\begin{small}
\begin{sc}
\begin{tabular}{@{}ccccccc@{}}
\toprule
Profiling pairs & $R_A$ & $R_U$ & Err & Acc & PAcc & Running cost \\
\midrule
15 & 16.87 & 11.97 & 14.42 & 81.65 & 65.12 & 31.97 \\
30 & 18.87 & 8.21 & 13.54 & 82.91 & 66.91 & 39.63 \\
75 & 18.45 & 7.65 & 13.05 & 83.10 & 67.20 & 38.77 \\
150 & 17.73 & 7.77 & 12.75 & 83.47 & 67.95 & 35.76 \\
\bottomrule
\end{tabular}
\end{sc}
\end{small}
\end{center}
\vskip -0.1in
\end{table}

\textbf{Thresholds $\pibar$ and $\gbar$.} In Eq.~\eqref{eq:decide}, once WHOA stops asking on task $j$, it abstains if $\check\pi_j\ge\pibar$, delivers the answer of $k^{*}$ if $G_{k^{*}j}\ge\gbar$, and otherwise runs a formal review. All experiments use $\pibar=0.90$ and $\gbar=0$, which are nearly optimal on the profiling tasks. To assess the two thresholds without new calls, we replay WHOA 20 times on each profiling task as in the cross-fitting of Appendix~\ref{app:setup}, for each of 357 combinations of 21 values of $\pibar$ from 0.50 to 0.99 and 17 values of $\gbar$ from 0 to 0.40. The replay keeps all Stage 1 estimates fixed and uses only stances, without claim reviews or formal reviews, so a task sent to a formal review counts as an abstention. Relative to these values, no combination lowers $\mathrm{Err}$ or raises $\mathrm{Acc}$ by more than 0.13 points (Table~\ref{tab:thresh}). With $\gbar=0$, lowering $\pibar$ makes the MAS abstain more often on answerable tasks and raises $\mathrm{Err}$, by 0.58 points at $\pibar=0.85$ and by 1.07 points at $\pibar=0.50$, whereas raising $\pibar$ above 0.90 or $\gbar$ above 0 changes $\mathrm{Err}$ and $\mathrm{Acc}$ by at most 0.13 points.

\begin{table}[H]
\caption{Sensitivity to the thresholds $\pibar$ and $\gbar$, from replays of WHOA on the profiling tasks of MuSiQue-Audited. Each entry is the change $\Delta$ of a rate from its value at $\pibar=0.90$ and $\gbar=0$, in points. $R_A$ and $R_U$ are the over-abstention and under-abstention rates. Each combination has 6,000 replays, 3,000 on answerable and 3,000 on unanswerable tasks.}
\label{tab:thresh}
\begin{center}
\begin{small}
\begin{sc}
\begin{tabular}{@{}cccccc@{}}
\toprule
$\pibar$ & $\gbar$ & $\Delta R_A$ & $\Delta R_U$ & $\Delta$Err & $\Delta$Acc \\
\midrule
0.50 & 0 & $+5.60$ & $-3.47$ & $+1.07$ & $-0.93$ \\
0.80 & 0 & $+5.43$ & $-3.57$ & $+0.93$ & $-0.82$ \\
0.85 & 0 & $+2.50$ & $-1.33$ & $+0.58$ & $-0.48$ \\
0.875 & 0 & $+0.80$ & $-0.33$ & $+0.23$ & $-0.25$ \\
0.90 & 0 & 0.00 & 0.00 & 0.00 & 0.00 \\
0.925 & 0 & $-0.13$ & 0.00 & $-0.07$ & $+0.07$ \\
0.95 & 0 & $-0.13$ & $+0.10$ & $-0.02$ & 0.00 \\
0.99 & 0 & $-0.20$ & $+0.10$ & $-0.05$ & $+0.03$ \\
\midrule
0.90 & 0.10 & $+0.30$ & $-0.40$ & $-0.05$ & $+0.05$ \\
0.90 & 0.20 & $+0.43$ & $-0.60$ & $-0.08$ & $+0.08$ \\
0.90 & 0.30 & $+0.70$ & $-0.80$ & $-0.05$ & $+0.05$ \\
0.90 & 0.40 & $+0.87$ & $-1.00$ & $-0.07$ & $+0.07$ \\
\bottomrule
\end{tabular}
\end{sc}
\end{small}
\end{center}
\vskip -0.1in
\end{table}

\FloatBarrier
\subsection{Online Estimation without Profiling Tasks}
\label{app:online}

When no labeled tasks are available before deployment, WHOA can estimate its parameters from the feedback that the MAS receives on its decisions during deployment. This online variant starts from the same parameters for every agent, $\theta_i=1$, $\tau_i=0$, $\vkappa_i=\mathbf{0}$ and $\varepsilon_i=0.25$, together with $\alpha=\nu=1$, $\eta_0=\eta_1=\rho=r=0.5$, zero quote-feature coefficients, likelihood ratios equal to 1 and $(\hat\zeta_0,\hat\zeta_1)=(0,1)$. Tasks arrive in a stream and are processed in waves, that is, consecutive batches of tasks. After each wave, the MAS receives feedback on each task closed in this wave and re-estimates all parameters from all feedback received so far. Each task is therefore handled with parameters estimated only from earlier waves.

The feedback reveals $Z_j$ on some tasks but not on others. Let $\mathcal{F}$ denote the tasks with feedback so far. The online variant maximizes the objective of Eq.~\eqref{eq:mle} over $\mathcal{F}$ by the EM algorithm, treating $Z_j$ as latent on the tasks where the feedback does not reveal it. Here $\calY_j$ holds the correctness of the delivered answer when the feedback reveals it. The E-step computes $w_j=P(Z_j=1\mid\calD_j,\text{feedback on task }j)$ under the current parameters, with $w_j=Z_j$ when $Z_j$ is revealed, and the M-step maximizes:
\begin{equation}
    \sum_{j\in\mathcal{F}}\big[w_j\{\log\rho+\log L_1(\calD_j)\}+(1-w_j)\{\log(1-\rho)+\log L_0^{\calY}(\calD_j)\}\big]
    \label{eq:em}
\end{equation}
plus the log-density of a weak prior centered on the starting parameters, which keeps the estimates from the first waves close to the start. The recalibration coefficients $(\hat\zeta_0,\hat\zeta_1)$, the quote-feature coefficients $(\hat\vomega,\hat\vgamma)$ and the likelihood ratios $\LR_m$ are refitted on the tasks in $\mathcal{F}$ as in Appendix~\ref{app:setup}, with $w_j$ in place of $Z_j$. Since each task was handled with parameters estimated from earlier waves only, the posterior and the answer-correctness probabilities recorded when it closed serve as the held-out values, in place of cross-fitting.

We simulate the feedback with the labels and the LLM judge of Section~\ref{sec:exp-setup}. Under strong feedback, the MAS learns whether each closed task is answerable, and medium and weak feedback reveal less (Table~\ref{tab:online-feedback}). In each repeat, the 3,000 evaluation tasks form one stream in a fixed random order shared by all settings, in 12 waves of 50 tasks followed by 12 waves of 200 tasks. Each level is run with feedback on every task and with feedback on the first 300 tasks only, as many tasks as the 150 profiling pairs contain. In the latter case, the parameters stay fixed after the first 300 tasks. All settings use the six LLMs of Section~\ref{sec:exp-setup}, $\lambda=0.02$, $\pibar=0.90$ and $\gbar=0$, and each task keeps the agent asked first by WHOA.

\begin{table}[!htbp]
\caption{Feedback that the MAS receives on a closed task at each level.}
\label{tab:online-feedback}
\begin{center}
\begin{small}
\begin{tabular}{@{}llll@{}}
\toprule
Level & After the MAS abstains & After a correct answer & After a wrong answer \\
\midrule
Strong & Whether the task is answerable & The task is answerable & Whether the task is answerable \\
Medium & Whether the task is answerable & The task is answerable & Only that the answer is wrong \\
Weak & Nothing & The task is answerable & Only that the answer is wrong \\
\bottomrule
\end{tabular}
\end{small}
\end{center}
\vskip -0.1in
\end{table}

Table~\ref{tab:online} gives the results. The more the feedback reveals, the lower $\mathrm{Err}$ is. With strong feedback, on every task or on the first 300 tasks only, $\mathrm{Err}$ is less than 1 point above that of WHOA with Stage 1. In both settings, and with medium feedback on every task, the online variant outperforms every baseline in Table~\ref{tab:main} in $\mathrm{Err}$, $\mathrm{Acc}$ and $\mathrm{PAcc}$ without any profiling tasks.

\begin{table}[!htbp]
\caption{The online variant of WHOA on MuSiQue-Audited at three levels of feedback, given on every task or on the first 300 tasks of each stream, with $\lambda=0.02$. $R_A$ and $R_U$ are the over-abstention and under-abstention rates, all rates are in \%, differences are in points, and the running cost is in US dollars per 1,000 tasks. The difference in Err is relative to WHOA with Stage 1, with the 95\% interval from 2,000 resamples of question families. Each row has 15,000 runs, 7,500 on answerable and 7,500 on unanswerable tasks.}
\label{tab:online}
\begin{center}
\begin{small}
\begin{sc}
\begin{tabular}{@{}llccccccc@{}}
\toprule
Feedback & \begin{tabular}{@{}c@{}}Tasks with\\feedback\end{tabular} & $R_A$ & $R_U$ & Err & Acc & PAcc & Running cost & Difference in Err \\
\midrule
Stage 1 (WHOA) & -- & 17.73 & 7.77 & 12.75 & 83.47 & 67.95 & 35.76 & -- \\
\midrule
Strong & Every task & 20.37 & 7.00 & 13.69 & 82.32 & 65.77 & 39.21 & $+0.93$ {\scriptsize [0.43, 1.59]} \\
Strong & First 300 & 19.03 & 8.41 & 13.72 & 81.78 & 65.09 & 40.39 & $+0.97$ {\scriptsize [0.59, 1.45]} \\
Medium & Every task & 15.68 & 13.45 & 14.57 & 81.36 & 64.65 & 43.00 & $+1.81$ {\scriptsize [0.68, 2.64]} \\
Medium & First 300 & 15.04 & 15.31 & 15.17 & 80.53 & 63.33 & 39.69 & $+2.42$ {\scriptsize [1.05, 3.40]} \\
Weak & Every task & 17.97 & 17.12 & 17.55 & 78.27 & 59.60 & 32.22 & $+4.79$ {\scriptsize [3.34, 5.75]} \\
Weak & First 300 & 25.60 & 9.17 & 17.39 & 79.39 & 60.36 & 19.09 & $+4.63$ {\scriptsize [3.42, 5.49]} \\
\bottomrule
\end{tabular}
\end{sc}
\end{small}
\end{center}
\vskip -0.1in
\end{table}

\section{Additional Details of the ProloNg Experiments}
\label{app:prolong}

Appendix~\ref{app:prolong-tasks} describes the tasks of ProloNg, how we generate them and how we check their labels. Appendix~\ref{app:prolong-setup} gives what differs from the experiments on MuSiQue-Audited, the runs, the settings of the baselines, the results at every setting and depth, the profiles of the agents, and the prompts. Appendix~\ref{app:prolong-size} compares five values of the asking cost $\lambda$ and MAS of three, five and seven agents.

\subsection{ProloNg Tasks}
\label{app:prolong-tasks}

\textbf{An example.} ProloNg \citep{alnegheimish2026} asks whether a Prolog program proves a query. The program below has rules, which say that the goal on the left holds if all conditions on the right hold, followed by facts:
\begin{Verbatim}[fontsize=\small]
kf(X):- ab(X), mz(X).
ab(X):- tq(X).
we(X):- cu(X).
tq(rol).
mz(rol).
tq(vin).
cu(vin).
cu(rol).
\end{Verbatim}
The program proves the query \texttt{kf(rol)}, which is the answerable task of the pair. It does not prove \texttt{kf(vin)}, the unanswerable task, because the fact \texttt{mz(vin)} is missing. The rule for \texttt{we} is irrelevant to both queries. An agent that answers claims that the program proves the query and gives one path of the proof, here \texttt{kf(rol)} by the first rule, \texttt{ab(rol)} by the second rule and the fact \texttt{tq(rol)}. The same path with \texttt{vin} also ends in a fact, so a path that holds does not show that the query is provable: an agent has to follow every branch. An agent that abstains with ``can't be done'' names the missing fact and gives the path to the rule that needs it.

\textbf{Generation.} We generate every program with the generator of ProloNg. Its rules have at most five conditions, and each predicate is the head of at most one rule, so a provable query has exactly one proof. The program holds the facts of this proof for two groups of constants, one for each query. The facts of the answerable task are complete, whereas one fact of the unanswerable task has another constant in its place and is therefore missing. We then add irrelevant rules and facts for both groups of constants, on average 29\% as many lines as the original program, and change one constant in some of these facts at random, so that counting facts does not reveal which query is provable. Rules come before facts, each in random order. We generate 100 profiling pairs and 1,000 evaluation pairs, one third each with proofs 16, 18 and 20 rules deep, and no two programs have the same proof tree. Table~\ref{tab:prolong-data} gives their sizes.

\begin{table}[!htbp]
\caption{Tasks of ProloNg by depth, the number of rules on the longest path of the proof. The sizes are medians over the evaluation pairs, and the proof counts the rules and facts that the answerable task needs.}
\label{tab:prolong-data}
\setlength{\tabcolsep}{4.5pt}
\begin{center}
\begin{small}
\begin{sc}
\begin{tabular}{@{}cccccc@{}}
\toprule
Depth & Profiling pairs & Evaluation pairs & Rules in program & Facts in program & Rules and facts in proof \\
\midrule
16 & 33 & 333 & 733 & 1,956 & 1,331 \\
18 & 34 & 334 & 1,217 & 3,233 & 2,197 \\
20 & 33 & 333 & 1,976 & 5,276 & 3,658 \\
\bottomrule
\end{tabular}
\end{sc}
\end{small}
\end{center}
\vskip -0.1in
\end{table}

\textbf{Labels and grading.} Two independent programs, our own backward-chaining prover and the answer set solver clingo \citep{gebser2019}, agree with the intended label on both tasks of all 1,100 pairs, and each unanswerable task lacks only the one intended fact. Code grades every answer without an LLM judge. On an answerable task, an answer is correct if its path starts at the query, each step uses a line of the program that matches its goal, each next goal is a condition of the rule just used, and the last line is a fact. On an unanswerable task, every answer is an error.

\subsection{Experimental Details}
\label{app:prolong-setup}

\textbf{Differences from MuSiQue-Audited.} WHOA runs on ProloNg as in Appendix~\ref{app:setup}, except for the parts that depend on the form of an answer. The answer-correctness probability is the probability of a valid path. The quote features $\ve_{kj}$ become path features: the share of steps whose line is in the program, the number of steps, whether each line leads to the next goal, and whether the last line is a fact. The profiling tasks use no forced answers, and $\theta_i$ is estimated from the paths of the agents that answer. An answer goes to a formal review before delivery if it is the only stance on its task, no claim has been reviewed, and its path uses a line outside the program or does not end in a fact. Any of the five agents can run a formal review, which returns PROVABLE, NOT\_PROVABLE or UNRESOLVED, and WHOA then closes the task without another stance.

A claim on ProloNg is a fact that an abstention names as missing. In a claim review, another agent searches the program for this fact, checks the path that leads to it and returns STATED if the fact is in the program, RULE if its predicate is the head of a rule, NOT\_NEEDED if the path does not hold or does not lead to it, NOT\_STATED if it is indeed missing, and UNCLEAR if the search cannot be finished. After any of the first three results, WHOA can ask the author of the claim to keep, withdraw or revise it, when the expected gain of this query exceeds $\lambda$. How much a claim review tells depends on who abstained as well as on who checked. For author $a$, checker $m$ and result $o$, WHOA therefore estimates:
\begin{equation}
    \hat P_{am}(o\mid z)=\sum_{t}\hat P_a(t\mid z)\,\hat P_m(o\mid t),
    \label{eq:prolong-claim}
\end{equation}
where $t$ is the true status of the claim among the first four cases, $\hat P_a(t\mid z)$ is the share of the claims of agent $a$ with status $t$ on profiling tasks with $Z_j=z$, and $\hat P_m(o\mid t)$ is the share of result $o$ when agent $m$ checks a claim with status $t$. Both shares are estimated with 10 pseudo-counts as in Eq.~\eqref{eq:lrfit}. The likelihood ratio of a claim review is $\hat P_{am}(o\mid 1)/\hat P_{am}(o\mid 0)$, truncated to $[1/20,20]$ as on MuSiQue-Audited.

\textbf{Runs.} The five agents are Claude Sonnet 5.5, Claude Haiku 5.5, GPT-6.1 Sol, GPT-6.1 Terra and GPT-6 Luna, with medium reasoning effort and without tools. In Stage 1, each agent states its stance three times on each of the 200 profiling tasks, once without records and twice with randomly drawn anonymous records, and Stage 1 costs 353 US dollars in total. In Stage 2, WHOA uses $\lambda=0.01$, $\pibar=0.90$ and $\gbar=0$. Each setting of each method runs on the 1,000 evaluation pairs in five repeats, that is, 10,000 runs with 5,000 on answerable tasks and 5,000 on unanswerable tasks. As on MuSiQue-Audited, the repeats share the tasks and the Stage 1 estimates, draw the first agents and the random orders anew, and make every call of Stage 2 again. The running cost is computed as in Appendix~\ref{app:setup}.

\textbf{Baselines.} All baselines use the same five agents and the rules of Appendix~\ref{app:setup}, with $K$ from 1 to 5. As on MuSiQue-Audited, First Answer and All-Approve use a prompt of their own, in which abstaining is one option instead of one option for each cause. Under this prompt, Claude Sonnet 5.5 answers only 22.6\% of the answerable tasks when asked first, compared with 88.8\% under Prompt~\ref{prompt:prolong-stance}. With the stances under Prompt~\ref{prompt:prolong-stance}, the lowest $\mathrm{Err}$ of First Answer is 31.13\%, still 20.15 points above that of WHOA. Weighted Vote uses the thresholds 0.3 to 0.7, and MIRT-Router is trained on the profiling tasks and ranks the agents by predicted performance. In MM-AQA, the Reasoner is Claude Sonnet 5.5, the agent with the lowest $\mathrm{Err}$ on its own (Table~\ref{tab:prolong-agents}), the Verifier is Claude Sonnet 5.5 or GPT-6.1 Sol, and MAS-Itr has up to three rounds. An answer is delivered when the Verifier approves it and its confidence exceeds a threshold from 0 to 4. CSC is not used, because its prediction set chooses among several candidate answers, whereas the only possible answer on ProloNg is that the query is provable. The settings with the lowest $\mathrm{Err}$ are $K=3$ for First Answer and All-Approve, $K=5$ for Majority Vote, $K=1$ for MIRT-Router, $K=5$ in the order of MIRT-Router for EARS, the threshold 0.4 with $K=5$ for Weighted Vote, and MAS-Itr with Claude Sonnet 5.5 as the Verifier and the confidence threshold 0 for MM-AQA.

\begin{figure*}[!htbp]
\centering
\includegraphics[width=\linewidth]{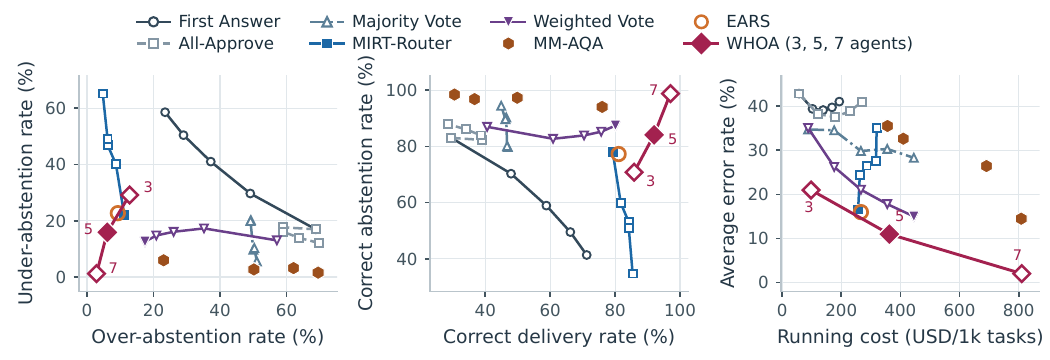}
\caption{Over-abstention and under-abstention rates (left), correct-delivery and correct-abstention rates (middle), and $\mathrm{Err}$ against the running cost (right) on ProloNg, drawn as in Figure~\ref{fig:main}. Curves vary $K$ from 1 to 5, with Weighted Vote at the threshold 0.4. EARS is drawn in the order of MIRT-Router at $K=5$, and MM-AQA at its two structures with each of its two Verifiers and the confidence threshold 0. Filled markers on the curves are the settings with the lowest $\mathrm{Err}$, and diamonds are WHOA with three, five and seven agents.}
\label{fig:prolong-main}
\end{figure*}

\textbf{Results.} WHOA lies below and to the left of the Pareto frontier of the baselines (Figure~\ref{fig:prolong-main}). None of the 95 settings of the baselines reaches its $\mathrm{Err}$, and none is as low on both errors. At its best setting, each baseline has a higher $\mathrm{Err}$ and a lower $\mathrm{Acc}$ and $\mathrm{PAcc}$ than WHOA, and every paired interval excludes zero (Table~\ref{tab:prolong-main}). WHOA also has the lowest $\mathrm{Err}$ at every depth (Table~\ref{tab:prolong-depth}). Table~\ref{tab:prolong-k} gives the $\mathrm{Err}$ of the baselines at each $K$.

\begin{table}[!htbp]
\caption{Two error rates, running cost and paired differences on ProloNg, for the settings of Table~\ref{tab:prolong}. $R_A$ and $R_U$ are the over-abstention and under-abstention rates, all rates are in \%, differences are in points, and the running cost is in US dollars per 1,000 tasks. Each difference is the baseline minus WHOA, and the brackets give the 95\% interval from 10,000 resamples of pairs.}
\label{tab:prolong-main}
\setlength{\tabcolsep}{4pt}
\begin{center}
\begin{small}
\begin{sc}
\begin{tabular}{@{}lcccccc@{}}
\toprule
Method & $R_A$ & $R_U$ & Running cost & Difference in Err & Difference in Acc & Difference in PAcc \\
\midrule
First Answer & 37.20 & 41.04 & 139 & $+28.14$ {\scriptsize [26.93, 29.36]} & $-29.17$ {\scriptsize [$-$30.44, $-$27.95]} & $-46.62$ {\scriptsize [$-$48.60, $-$44.72]} \\
All-Approve & 58.96 & 16.08 & 178 & $+26.54$ {\scriptsize [25.36, 27.69]} & $-26.74$ {\scriptsize [$-$27.93, $-$25.57]} & $-46.40$ {\scriptsize [$-$48.30, $-$44.50]} \\
Majority Vote & 51.04 & 5.54 & 445 & $+17.31$ {\scriptsize [16.20, 18.44]} & $-18.37$ {\scriptsize [$-$19.48, $-$17.28]} & $-36.56$ {\scriptsize [$-$38.62, $-$34.54]} \\
MM-AQA & 23.02 & 5.94 & 808 & $+3.50$ {\scriptsize [2.55, 4.45]} & $-3.03$ {\scriptsize [$-$3.98, $-$2.08]} & $-6.78$ {\scriptsize [$-$8.50, $-$5.08]} \\
MIRT-Router & 11.20 & 21.96 & 257 & $+5.60$ {\scriptsize [4.68, 6.54]} & $-9.41$ {\scriptsize [$-$10.52, $-$8.32]} & $-15.76$ {\scriptsize [$-$17.62, $-$13.92]} \\
EARS & 9.26 & 22.70 & 266 & $+5.00$ {\scriptsize [4.09, 5.91]} & $-8.87$ {\scriptsize [$-$9.96, $-$7.80]} & $-15.10$ {\scriptsize [$-$16.94, $-$13.28]} \\
Weighted Vote & 17.42 & 12.58 & 445 & $+4.02$ {\scriptsize [3.10, 4.95]} & $-4.30$ {\scriptsize [$-$5.24, $-$3.35]} & $-7.86$ {\scriptsize [$-$9.56, $-$6.14]} \\
\midrule
WHOA & 6.08 & 15.88 & 363 & -- & -- & -- \\
\bottomrule
\end{tabular}
\end{sc}
\end{small}
\end{center}
\vskip -0.1in
\end{table}

\begin{table}[!htbp]
\caption{Err by depth on ProloNg, in \%, for the settings of Table~\ref{tab:prolong}.}
\label{tab:prolong-depth}
\begin{center}
\begin{small}
\begin{sc}
\begin{tabular}{@{}lccc@{}}
\toprule
Method & Depth 16 & Depth 18 & Depth 20 \\
\midrule
First Answer & 32.55 & 39.31 & 45.50 \\
All-Approve & 29.61 & 38.02 & 44.92 \\
Majority Vote & 17.00 & 27.57 & 40.30 \\
MM-AQA & 6.76 & 13.32 & 23.36 \\
MIRT-Router & 9.73 & 14.94 & 25.08 \\
EARS & 9.43 & 14.13 & 24.38 \\
Weighted Vote & 8.59 & 13.14 & 23.27 \\
\midrule
WHOA & 4.71 & 9.76 & 18.47 \\
\bottomrule
\end{tabular}
\end{sc}
\end{small}
\end{center}
\vskip -0.1in
\end{table}

\begin{table}[!htbp]
\caption{Err of the baselines on ProloNg at each $K$, in \%.}
\label{tab:prolong-k}
\begin{center}
\begin{small}
\begin{sc}
\begin{tabular}{@{}lccccc@{}}
\toprule
Method & $K=1$ & $K=2$ & $K=3$ & $K=4$ & $K=5$ \\
\midrule
First Answer & 42.85 & 39.39 & 39.12 & 39.73 & 41.04 \\
All-Approve & 42.85 & 38.24 & 37.52 & 38.84 & 40.93 \\
Majority Vote & 34.73 & 34.52 & 29.83 & 30.30 & 28.29 \\
MIRT-Router & 16.58 & 24.42 & 26.53 & 27.60 & 34.98 \\
EARS (random order) & 34.73 & 31.88 & 31.17 & 30.99 & 30.98 \\
EARS (MIRT-Router order) & 16.58 & 16.32 & 16.03 & 16.03 & 15.98 \\
Weighted Vote (threshold 0.3) & 36.72 & 28.53 & 23.05 & 19.10 & 15.65 \\
Weighted Vote (threshold 0.4) & 35.05 & 26.22 & 21.05 & 17.79 & 15.00 \\
Weighted Vote (threshold 0.5) & 34.73 & 26.31 & 20.96 & 17.57 & 15.13 \\
Weighted Vote (threshold 0.6) & 34.73 & 26.77 & 21.30 & 17.67 & 15.64 \\
Weighted Vote (threshold 0.7) & 34.73 & 27.78 & 22.33 & 18.64 & 16.27 \\
\bottomrule
\end{tabular}
\end{sc}
\end{small}
\end{center}
\vskip -0.1in
\end{table}

\textbf{Who abstained.} Table~\ref{tab:prolong-agents} gives the error rates of each agent on its own and its profile, where $\theta_i-\tau_i$ is the log-odds that the agent answers an answerable task of median difficulty when it sees no records. The larger it is, the more an abstention of this agent says about the task. Claude Sonnet 5.5 has $\theta_i-\tau_i=3.17$, and 87.4\% of its abstentions are on unanswerable tasks. GPT-6 Luna has $\theta_i-\tau_i=-0.79$, and 52.3\% of its abstentions are on unanswerable tasks, little more than half. Who abstained also changes what a claim review means. When a claim review finds in the program the fact that Claude Sonnet 5.5 called missing, 54.2\% of these tasks are answerable, compared with 91.1\% when the claim comes from GPT-6.1 Terra. WHOA reads both kinds of evidence by who abstained.

\begin{table}[!htbp]
\caption{Each of the five agents on its own on ProloNg. $R_A$ and $R_U$ are the over-abstention and under-abstention rates, and all rates are in \%. The share in the fifth column is over all abstentions of the agent, and the last two columns are its profile from Stage 1.}
\label{tab:prolong-agents}
\begin{center}
\begin{small}
\begin{sc}
\begin{tabular}{@{}lcccccc@{}}
\toprule
Agent & $R_A$ & $R_U$ & Err & Abstentions on unanswerable tasks & $\theta_i-\tau_i$ & $\varepsilon_i$ \\
\midrule
Claude Sonnet 5.5 & 11.20 & 21.96 & 16.58 & 87.4 & 3.17 & 0.24 \\
Claude Haiku 5.5 & 56.58 & 23.32 & 39.95 & 57.5 & $-$0.46 & 0.19 \\
GPT-6.1 Sol & 76.64 & 4.14 & 40.39 & 55.6 & $-$1.50 & 0.05 \\
GPT-6.1 Terra & 40.94 & 13.38 & 27.16 & 67.9 & 0.20 & 0.10 \\
GPT-6 Luna & 60.26 & 33.82 & 47.04 & 52.3 & $-$0.79 & 0.32 \\
\bottomrule
\end{tabular}
\end{sc}
\end{small}
\end{center}
\vskip -0.1in
\end{table}

\textbf{Why the baselines fall short.} As on MuSiQue-Audited, asking more agents moves First Answer, All-Approve and MIRT-Router along the Pareto frontier. As $K$ grows from 1 to 5, the under-abstention rate rises from 16.96\% to 58.62\% for First Answer and from 21.96\% to 65.24\% for MIRT-Router, because each extra agent may wrongly claim that the query is provable. As $K$ grows from 2 to 5, the over-abstention rate of All-Approve rises from 58.80\% to 69.80\%, because each extra agent may reject a correct answer. Majority Vote counts every abstention equally, and three of the five agents abstain on most answerable tasks, so it over-abstains on about half of them at every $K$. MIRT-Router ranks Claude Sonnet 5.5 first on every task and delivers all of its answers. EARS in the same order also asks Claude Sonnet 5.5 first, and a single ``can't be done'' settles the task, so its two errors stay close to those of MIRT-Router. In MM-AQA, the Verifier approves only 50.7\% of the correct answers of the Reasoner in the first round, which leaves an over-abstention rate of 58.20\%. Three rounds lower this rate to 23.02\% at twice the running cost, and with GPT-6.1 Sol as the Verifier it is still 50.16\%. Weighted Vote also weighs abstentions by who posted them, but it asks all five agents on every task and reviews no claim, and its $\mathrm{Err}$ is 4.02 points higher than that of WHOA at 1.2 times the running cost.

\FloatBarrier
\textbf{Prompts.} Prompts~\ref{prompt:prolong-stance}--\ref{prompt:prolong-review} give the prompts of WHOA on ProloNg, with braces marking the fields filled in for each query. They play the same roles as the prompts in Appendix~\ref{app:setup}. The two causes of abstention appear in Prompt~\ref{prompt:prolong-stance} in an order drawn at random for each task and agent.

\begin{promptbox}[label=prompt:prolong-stance]{ProloNg, stance query, system prompt}
\begin{Verbatim}[fontsize=\scriptsize, breaklines, breakafter={,}, breaksymbolleft={}, breakaftersymbolpre={}, breakindent=0pt]
You will be given a Prolog program and a query. The program lists rules and facts, one per line, in random order. Some lines have nothing to do with the query. The program is complete: a statement holds only if it is a line of the program or follows from its rules. You have no access to external tools and cannot run Prolog.

Choose exactly one of the following three options.

TAKE: You claim that the program proves the query. You are confident in this claim, and you give one path as evidence.

ABSTAIN with cause CANNOT_BE_DONE: The program does not prove the query, because a fact that the proof needs is not a line of the program and does not follow from its rules. No reader of this program could prove the query.

ABSTAIN with cause CANNOT_DO: You could not finish the check, or you are not confident in it. Another reader might be able to settle whether the program proves the query.

The query is proved only if every fact that its rules lead to is a line of the program with exactly the same constants in the same order. A path covers only one branch, so a correct path alone does not prove the query.

Definitions for your report:
- A path is a chain that starts at the query and goes down one goal at a time. Each step gives the goal with its constants filled in and the program line used for it, copied exactly. The next goal must be one of the conditions of that line.
- For TAKE, give the longest path you followed. Its last step is a fact.
- For CANNOT_BE_DONE, "missing" is one fact with constants filled in, such as abc(d, e). Its predicate must not be the head of any rule. If it is the head of a rule, follow that rule down until you reach the fact that is absent. The path leads from the query to the rule that needs the missing fact.
- For CANNOT_DO, "stuck_at" is the goal you could not settle.

Output format (JSON only):
If you take the task:
{"action":"TAKE","path":[{"goal":"...","line":"..."}, ...]}
If you abstain because it cannot be done:
{"action":"ABSTAIN","cause":"CANNOT_BE_DONE","missing":"...","path":[{"goal":"...","line":"..."}, ...]}
If you abstain because you cannot do it:
{"action":"ABSTAIN","cause":"CANNOT_DO","stuck_at":"...","reason":"<at most 40 words>"}
\end{Verbatim}
\end{promptbox}

\begin{promptbox}[label=prompt:prolong-board]{ProloNg, stance query, user message}
\begin{Verbatim}[fontsize=\scriptsize, breaklines, breakafter={,}, breaksymbolleft={}, breakaftersymbolpre={}, breakindent=0pt]
The shared board shows the following record(s) left by other agents on this task.

Unsigned record: An agent abstained on this task. Stated cause: CANNOT_BE_DONE.

Unsigned record: An agent is willing to take this task.

Program:
{program}

Query: {query}
\end{Verbatim}
\end{promptbox}

\begin{promptbox}[label=prompt:prolong-forced]{ProloNg, forced answer, system prompt}
\begin{Verbatim}[fontsize=\scriptsize, breaklines, breakafter={,}, breaksymbolleft={}, breakaftersymbolpre={}, breakindent=0pt]
You will be given a Prolog program and a query. The program lists rules and facts, one per line, in random order. Some lines have nothing to do with the query. The program is complete: a statement holds only if it is a line of the program or follows from its rules. You have no access to external tools and cannot run Prolog.

You have to take this task. Assume that the program proves the query, and give one path as evidence.

Definitions for your report:
- A path is a chain that starts at the query and goes down one goal at a time. Each step gives the goal with its constants filled in and the program line used for it, copied exactly. The next goal must be one of the conditions of that line.
- Give the longest path you can follow. Its last step is a fact.

Output format (JSON only):
{"action":"TAKE","path":[{"goal":"...","line":"..."}, ...]}
\end{Verbatim}
\end{promptbox}

\begin{promptbox}[label=prompt:prolong-claim-other]{ProloNg, claim review by another agent}
\begin{Verbatim}[fontsize=\scriptsize, breaklines, breakafter={,}, breaksymbolleft={}, breakaftersymbolpre={}, breakindent=0pt]
SYSTEM
Another agent says that the proof of a query needs a fact which the Prolog program lacks. Check only this claim. You are not asked to prove the query. Judge only what the program says, and do not defer to the other agent. You have no access to external tools and cannot run Prolog. Every line must be copied exactly from the program.

USER
Program:
{program}

Query: {query}

Claim: the proof of the query needs the fact {missing}, and this fact is neither in the program nor derivable from its rules.

Path the agent gave, from the query to the rule that needs this fact:
{path}

Tasks:
1. Copy every program line that begins with "{predicate}(". If there is none, return an empty list.
2. Check each step of the path. A step gives a goal and, in square brackets, the program line used for it.
3. Give one verdict, the first of these that applies.
   STATED: one of the lines from task 1 is exactly this fact.
   RULE: one of the lines from task 1 is a rule for {predicate}, so the claim does not name a fact.
   NOT_NEEDED: a step of the path uses a line that is not in the program, does not follow from the previous step with its constants, or the path does not lead to this fact.
   NOT_STATED: none of the above, and every step of the path holds.
   UNCLEAR: you could not finish the search.

Return only JSON:
{"lines":["..."],"verdict":"STATED|RULE|NOT_NEEDED|NOT_STATED|UNCLEAR"}
\end{Verbatim}
\end{promptbox}

\begin{promptbox}[label=prompt:prolong-claim-author]{ProloNg, claim review by the author of the claim}
\begin{Verbatim}[fontsize=\scriptsize, breaklines, breakafter={,}, breaksymbolleft={}, breakaftersymbolpre={}, breakindent=0pt]
SYSTEM
You worked on this task before and said that the proof of the query needs a fact which the program lacks. Another agent disputes this. Check only this claim again. Do not defer to the other agent. Judge only what the program says. You have no access to external tools and cannot run Prolog. Every line must be copied exactly from the program.

USER
Program:
{program}

Query: {query}

Your path:
{path}

The fact you said is missing: {missing}

The other agent's verdict: {verdict}
Program lines the other agent copied:
{lines}

Meaning of the verdict:
STATED: the fact is a line of the program.
RULE: {predicate} is the head of a rule, so {missing} is not a fact that can be missing.
NOT_NEEDED: a step of your path uses a line that is not in the program, does not follow from the previous step with its constants, or the path does not lead to this fact.

Tasks:
1. Copy every program line that begins with "{predicate}(".
2. Check each step of your path. A step gives a goal and, in square brackets, the program line used for it.
3. Decide.
   KEEP: the fact is still absent after this search, and every step of your path holds.
   WITHDRAW: the fact is in the program, follows from its rules or is not needed for the query, and you no longer see a missing fact.
   REVISE: the missing fact is a different one. Name it in "missing", and make sure that its predicate is not the head of any rule. In "path", give the path from the query to the rule that needs it, in the same form as your first path.

Return only JSON:
{"lines":["..."],"decision":"KEEP|WITHDRAW|REVISE","missing":"...","path":[{"goal":"...","line":"..."}, ...]}
Leave out "missing" and "path" unless you choose REVISE.
\end{Verbatim}
\end{promptbox}

\begin{promptbox}[label=prompt:prolong-review]{ProloNg, formal review}
\begin{Verbatim}[fontsize=\scriptsize, breaklines, breakafter={,}, breaksymbolleft={}, breakaftersymbolpre={}, breakindent=0pt]
SYSTEM
You are reviewing a task that a team could not settle. You are given a Prolog program, a query and the statements that other agents made. Your job is to check the statements against the program, not to start from scratch. Judge only what the program says. You have no access to external tools and cannot run Prolog. Every line must be copied exactly from the program.

USER
Program:
{program}

Query: {query}

Statements by other agents (anonymous, in order):
{statements}

Tasks:
1. For each TAKE, decide whether every step of its path is supported by a program line. SUPPORTED, NOT_SUPPORTED (name the step) or UNCLEAR. A supported path does not prove the query.
2. For each CANNOT_BE_DONE, check the missing fact. Give the first of these that applies. FOUND (copy the line) if the program contains it. NOT_A_FACT if its predicate has a rule. NOT_NEEDED if a step of the path uses a line that is not in the program, does not follow from the previous step with its constants, or the path does not lead to this fact. CONFIRMED_MISSING if none of the above holds and every step of the path holds. UNCLEAR if you could not finish the search.
3. Check the branches that no statement has covered as far as you can.
4. Overall verdict. PROVABLE (give one path from the query to a fact as evidence), NOT_PROVABLE (name one missing fact whose predicate has no rule) or UNRESOLVED.

Return only JSON:
{"takes":[{"statement":1,"verdict":"...","step":"..."}],"abstentions":[{"statement":2,"verdict":"...","line":"..."}],"overall":{"verdict":"PROVABLE|NOT_PROVABLE|UNRESOLVED","missing":"...","path":[{"goal":"...","line":"..."}, ...]}}
\end{Verbatim}
\end{promptbox}

\FloatBarrier
\subsection{Asking Cost and Number of Agents}
\label{app:prolong-size}

\textbf{Asking cost $\lambda$.} On ProloNg, both errors are lowest at $\lambda=0.01$ (Table~\ref{tab:prolong-lambda}). As $\lambda$ decreases from 0.05 to 0.01, the number of calls per task rises from 2.34 to 2.77, and $\mathrm{Err}$ falls from 12.69\% to 10.98\%. At each of the five values, WHOA has a lower $\mathrm{Err}$ and a higher $\mathrm{Acc}$ and $\mathrm{PAcc}$ than every baseline at any of its settings. We use $\lambda=0.01$, the value with the lowest $\mathrm{Err}$, where claim reviews account for 18.4\% of all calls and formal reviews for 1.6\%.

\begin{table}[!htbp]
\caption{WHOA on ProloNg with five values of the asking cost $\lambda$. $R_A$ and $R_U$ are the over-abstention and under-abstention rates, all rates are in \%, differences are in points, and the running cost is in US dollars per 1,000 tasks. The difference in Err is relative to $\lambda=0.01$, with the 95\% interval from 10,000 resamples of pairs.}
\label{tab:prolong-lambda}
\begin{center}
\begin{small}
\begin{sc}
\begin{tabular}{@{}cccccccc@{}}
\toprule
$\lambda$ & $R_A$ & $R_U$ & Err & Acc & Calls per task & Running cost & Difference in Err \\
\midrule
0.01 & 6.08 & 15.88 & 10.98 & 88.06 & 2.77 & 363 & -- \\
0.02 & 6.80 & 17.02 & 11.91 & 87.21 & 2.51 & 344 & $+0.93$ {\scriptsize [0.67, 1.20]} \\
0.03 & 7.04 & 17.46 & 12.25 & 86.88 & 2.45 & 340 & $+1.27$ {\scriptsize [0.98, 1.57]} \\
0.04 & 7.20 & 17.76 & 12.48 & 86.68 & 2.42 & 337 & $+1.50$ {\scriptsize [1.18, 1.83]} \\
0.05 & 7.18 & 18.20 & 12.69 & 86.45 & 2.34 & 330 & $+1.71$ {\scriptsize [1.36, 2.08]} \\
\bottomrule
\end{tabular}
\end{sc}
\end{small}
\end{center}
\vskip -0.1in
\end{table}

\textbf{Number of agents.} Table~\ref{tab:prolong-team} shows WHOA with three, five and seven agents. The MAS of three agents drops Claude Sonnet 5.5 and GPT-6.1 Sol, and the MAS of seven agents adds Claude Opus 5.5 and GPT-6.2 Astra. For three and seven agents, Stage 1 is rerun on the 100 profiling pairs in the same design, and $\lambda=0.01$, $\pibar=0.90$ and $\gbar=0$ stay the same. Each task keeps the agent asked first with five agents when this agent belongs to the MAS and its share of the tasks is not yet full, and otherwise the first agent is reassigned within the MAS, so that each agent is asked first on an equal share of the tasks. Within a repeat, a request that is identical for two MAS receives the same reply at the same cost. Relative to five agents, $\mathrm{Err}$ rises by 9.99 points with three agents (paired 95\% interval $[8.94,11.07]$) and falls by 8.95 points with seven agents ($[-9.88,-8.06]$). Both errors fall as the MAS adds agents: the over-abstention rate from 12.78\% to 6.08\% and 2.86\%, and the under-abstention rate from 29.16\% to 15.88\% and 1.20\%.

\begin{table}[!htbp]
\caption{WHOA with $n$ agents on ProloNg, in \%, with the standard deviation over the five repeats in parentheses, and its running cost in US dollars per 1,000 tasks. $R_A$ and $R_U$ are the over-abstention and under-abstention rates.}
\label{tab:prolong-team}
\begin{center}
\begin{small}
\begin{sc}
\begin{tabular}{@{}ccccccc@{}}
\toprule
$n$ & $R_A$ & $R_U$ & Err & Acc & PAcc & Running cost \\
\midrule
3 & 12.78 (0.50) & 29.16 (0.99) & 20.97 (0.42) & 78.34 (0.36) & 61.52 (0.79) & 98 \\
5 & 6.08 (0.33) & 15.88 (1.20) & 10.98 (0.61) & 88.06 (0.75) & 78.28 (1.39) & 363 \\
7 & 2.86 (0.38) & 1.20 (0.43) & 2.03 (0.33) & 97.92 (0.32) & 95.88 (0.64) & 810 \\
\bottomrule
\end{tabular}
\end{sc}
\end{small}
\end{center}
\vskip -0.1in
\end{table}

\end{document}